\pdfoutput=1
\documentclass[twocolumn]{autart}    
\usepackage{Macros/macros_packages}
\usepackage{Macros/colordefn}
\usepackage{Macros/macros_fundamental}
\usepackage{Macros/macros_coverage}
\usepackage{Macros/macros_environments}
\counterwithin{thm}{section}
\numberwithin{equation}{section}
\AtBeginDocument{
\setlength{\abovedisplayskip}{1.5pt plus 2pt minus 3pt}
\setlength{\belowdisplayskip}{1.5pt plus 2pt minus 3pt}
\setlength{\abovedisplayshortskip}{2pt plus 2pt minus 3pt}
\setlength{\belowdisplayshortskip}{1.5pt plus 1.5pt minus 3pt}
\setlength{\parskip}{1pt plus 1pt minus 1pt}
}
\begin{document}
\begin{frontmatter}
\title{Higher Order Coverage Control for Generalized Heterogeneous Teams of Mixed Order\thanksref{footnoteinfo}} 
\thanks[footnoteinfo]{This paper was not presented at any IFAC 
meeting. Corresponding author A.~Jindal.}

\author[P]{Ashutosh Jindal}\ead{a.jindal@rug.nl},    
\author[P]{Ming Cao}\ead{m.cao@rug.nl},               
\author[B]{Yuri Kapitanyuk}\ead{i.kapitaniuk@fugro.com}  
\address[P]{Engineering and Technology Institute Groningen, University of Groningen, 9747 AG Groningen, The Netherlands}  
\address[B]{Fugro Innovation \& Technology B.V., 2631 RT Nootdorp, The Netherlands}        
\begin{abstract}
Coverage control aims to deploy mobile sensing agents over a region of interest optimally and has applications in environmental monitoring, surveillance, and search and rescue. Existing approaches largely assume that each point is serviced by a single sensing agent or by uniformly cooperating homogeneous teams. This paper introduces a generalized heterogeneous team coverage framework in which arbitrary groups of agents collectively form sensing units. The proposed formulation unifies classical Voronoi-based coverage and higher-order homogeneous coverage as special cases. We generalize the definition of Voronoi Partition, and show that under quadratic sensing, the \blue{locally optimal configurations are characterized by generalized centroids and the corresponding centroidal Voronoi tessellations}. A ranking function-based approximation is then proposed, which overcomes the limitations of Voronoi-based methods in zero-information regions. Based on this approximation, decentralized continuous- and discrete-time control laws are developed, and convergence to locally optimal coverage configurations is established. Numerical simulations illustrate the proposed framework.
\end{abstract}

\end{frontmatter}
\section{Introduction}
Recent developments in communication and network technologies have enabled multi-agent systems to be used in various areas such as surveillance \cite{pavon2007development,chen2006multi}, formation control \cite{chen2019control}, search and rescue operations \cite{drew2021multi,erdelj2017help,carmel1999exploration}, etc. In a large-scale environment, a team of coordinated robots that can share information often performs better than individual robots working separately. One such area where such cooperation among agents is crucial is the coverage control problem \cite{cortes2004coverage}. 
In a typical coverage control problem, a set of interconnected agents capable of sensing their local environment and communicating with one another \blue{is} used to monitor a given area of interest.
The agents cooperate to optimize coverage quality through coordination, making such systems particularly valuable in survey and rescue applications \cite{dornhege2013coverage}. Such teams are useful in remote sensing of large areas and in scenarios such as disaster rescue operations \cite{nazarova2020application,domnori2011multi}, pollution prevention and control \cite{deng2018optimizing,xu2024multi}, territory and area exploration \cite{ohradzansky2022multi}. In difficult-to-reach areas, these mobile sensing units can also monitor physical quantities such as temperature, humidity,  pressure, etc. For instance, the Oceanographic Sampling Network \cite{curtin1993autonomous} utilizes these robots to monitor the temperature, currents, and other distributed oceanographic signals. These robots then communicate with each other via an acoustic local area network and coordinate their motion in response to the available global data.

While we shall formally introduce the problem in Section \ref{sec_gen_het_cov}, a coverage control problem consists of a closed and bounded domain $\domain\subset\R[d]$, where $d\in\N$ is the dimension of the underlying space\footnote{Typical coverage control problems involve sensing over a planar domain $d=2$ or in 3-dimensional space $d=3$}, a density function $\inform:\domain\times\Rpos\lra\Rpos$, and a collection of $N\in\N$ agents. The density function, for each $q\in\domain$ and a time $t$, $\inform(q,t)\geq0$ describes the relative importance of a point $q$ at time $t$. The choice of $\inform$ is application-dependent and may be time-invariant or time-dependent. For instance, in a search-and-rescue environment, $\inform(q,t)$ may represent the probability of finding a survivor at location $q$ at time $t$, with this probability evolving as new information becomes available \cite{ewers2025predictive,andersson2020real}. 
A sensing cost is then associated with each agent as a function of its position and the point being observed. This cost, together with the density function, can be used to define a performance metric as a function of the agents’ positions.
The goal of the coverage control problem is to design a control algorithm that drives the agents toward a configuration that minimizes the given performance metric, resulting in optimal coverage.

Coverage control has been extensively studied over the past two decades. The seminal work of Cortés et al. \cite{cortes2004coverage} introduced a Voronoi partition-based framework for mobile sensing, where each agent is equipped with a radially symmetric sensing model whose performance deteriorates with distance. Under this assumption, every point in the domain is assigned to its nearest sensing agent, resulting in a Voronoi partition of the environment. The sensing performance is shown to be locally optimized when each agent is located at the centroid of its corresponding Voronoi cell, giving rise to the notion of a Centroidal Voronoi Tessellation (CVT) \cite{du1999centroidal}. Lloyd's algorithm \cite{lloyd1982least} provides a distributed gradient-based method that asymptotically drives the agents toward such configurations.

Building upon this framework, numerous extensions have been proposed. Coverage under time-varying density functions has been investigated in \cite{miah2016non,miah2017generalized,lee2015multirobot,santos2019decentralized}, while heterogeneous sensing teams have been considered in \cite{sadeghi2019coverage}. Other works incorporate communication and connectivity constraints \cite{cassandras2005sensor,li2005distributed}, adaptive sensing strategies based on agent reputation \cite{coffey2024assessing}, and Voronoi-based coverage for three-dimensional environments \cite{arranz2024voronoi}. More recently, ranking function-based approaches have been proposed to overcome the limitations of Voronoi partitions in environments containing large zero-information regions, where using conventional methods, agents may get trapped in regions that contribute little or no information, resulting in poor coverage \cite{faghihi2025distributed}.

\begin{figure}
    \centering        \includegraphics[width=0.3\linewidth]{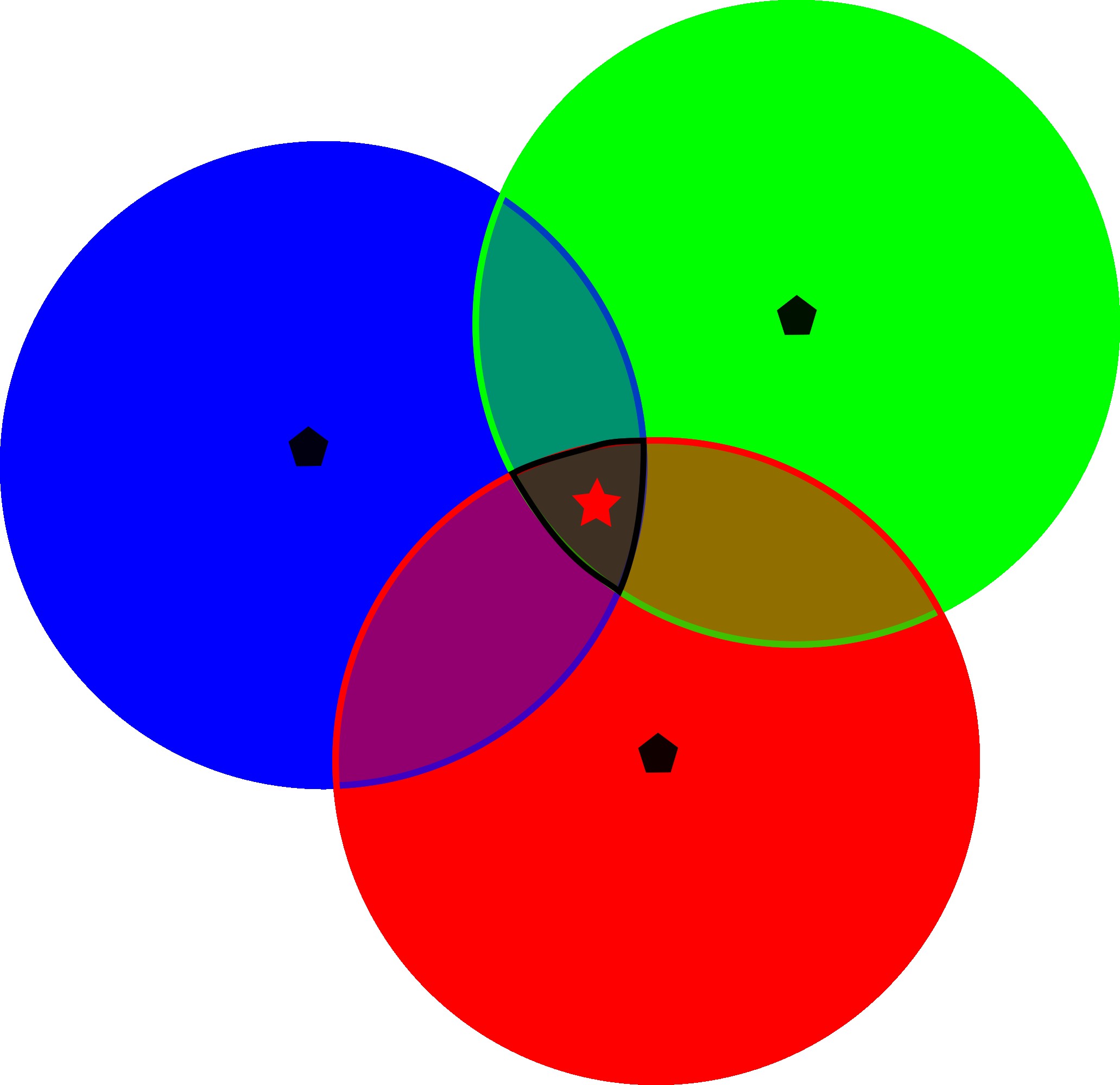}
    \caption{Three mobile sensing units (pentagon) triangulating at a heat source (star) using radial observations}
    \label{fig:triangulation}
\end{figure}

Despite these advances, almost all existing formulations implicitly assume that every point in the environment is sensed by at most one agent. While this assumption is appropriate for many applications, it overlooks scenarios in which the information can only be reliably extracted through cooperation among multiple sensing units. In addition, simultaneous observations improve robustness against sensor failures, enhance localization accuracy, and enable sensing modalities that cannot be realized by individual robots alone. For example, while a single mobile robot equipped with a thermal sensor can detect a heat source within its sensing radius, multiple robots observing the same target can accurately estimate its location via triangulation (see Figure \ref{fig:triangulation}). Similar cooperative sensing requirements naturally arise in target localization, distributed perception, stereo vision, and multi-view reconstruction \cite{liu2025high}.

These considerations motivate the study of coverage control problems in which sensing is performed cooperatively by groups of agents rather than by individual robots. Such problems naturally induce higher-order interactions among the agents and are therefore more appropriately modeled using higher-order network structures. Recently, Li et al. \cite{li2024higher} proposed a $k$-order coverage \blue{formulation} framework under time-varying density functions, in which exactly $k$ sensing agents simultaneously cover every point in the domain. A similar order-$k$ coverage for static density functions was also considered in \cite{jiang2015higher,jiang2019higher}. The idea is extended to nonconvex environments in \cite{wu2023multi} and a self-triggering control mechanism is considered in \cite{tabatabai2021self}. Although these formulations extend the classical coverage problem beyond pairwise interactions, they assume uniform cooperation among all agents. They therefore cannot represent heterogeneous sensing tasks in which different subsets of robots collaborate to acquire different sensing modalities.

In this paper, we present a generalized coverage control framework in which sensing is performed by distributed teams of robots rather than individual agents. The proposed framework accommodates teams of varying order and heterogeneous agents, thereby encompassing a broad class of multi-agent sensing configurations. It further generalizes the $k$-order sensing framework considered in \cite{li2024higher,jiang2015higher}. In particular, the standard coverage control problem \cite{cortes2004coverage} and the higher-order coverage control problem \cite{li2024higher,jiang2015higher} are recovered as special cases of the proposed generalized framework.
\subsection{Contribution} The key contributions of this paper are summarized as follows:
\begin{enumerate}[label=\textup{(\roman*)},leftmargin=*, widest=b, align=left]
    \item We present a generalized formulation of the coverage control problem that accommodates teams of mixed order and heterogeneous agents. The standard coverage control problem in \cite{cortes2004coverage} and the $k$-order uniform coverage formulations in \cite{li2024higher,jiang2015higher} can be recovered as special cases of the proposed framework.
    \item Voronoi-based coverage schemes can perform poorly in the presence of large zero-information regions, i.e., subsets of the workspace over which the information density vanishes. This issue was addressed for a single-agent coverage model in \cite{faghihi2025distributed} using a ranking function. We extend this approach to the proposed generalized coverage framework by incorporating the ranking function to handle zero-information regions in the presence of heterogeneous teams of mixed order.
\item Following the time-varying control approach proposed in \cite{lin2025disentangled}, we develop a distributed control law based on time-varying control barrier functions (CBFs) that enables the agents to asymptotically track the desired time-varying configuration in the generalized coverage framework.
\end{enumerate}
\subsection{Notation} 
We utilize standard notation throughout the article. The set of positive integers is denoted by $\N$, and $\R$ denotes the set of all real numbers. The set of nonnegative real numbers is denoted by $\Rpos\coloneqq[0,\infty[$, and the set of strictly positive real numbers is denoted by $\Rspos\coloneqq ]0,\infty[$. For a given $d\in\N$, $\R[d]$ denotes the vector space of dimension $d$ over the reals. 

For any two given real numbers $a,b\in\R$, with $a<b$, $[a,b]$ denotes the closed interval containing $a$ and $b$; half-open and open intervals are denoted by replacing closed rectangular brackets with open rectangular brackets $][$. We also overload the same notation to denote intervals over $\N$, i.e., for a given $n,m\in\N$, $[n,m] \coloneqq\ \{k\in\N\mid n\leq k\leq m\}$, if $n=1$ we may write $[m]\coloneqq \{1,\ldots,m\}$. 

For any given set $A$, $\intr{A}$ denotes the interior of the set $A$, and $\bnd{A} \coloneqq A\setminus\intr{A}$ denotes its boundary. The closure of the set is denoted by $\cl{A}$. We also define the indicator function, or membership function, for any given set $A\subset\R[d]$; $\indic{A}:\R[d]\lra\{0,1\}$ is the indicator function of $A$ defined as 
\begin{equation*}
    \indic{A}(x) = \begin{cases}
        1, ~&\quad x\in A,\\
        0, ~&\quad x\notin A. 
    \end{cases}
\end{equation*}
Further, for any given set $A$, $A^k \coloneqq\ A\times A\times\ldots \times A$ denotes the Cartesian product of $k$ copies of $A$.  

For any differentiable map $f$, its Jacobian is denoted by $\mathrm{D} f$, and its partial derivatives with respect to components are denoted by $\pdv{f}{p}$; if $f$ and $p$ are multidimensional objects, then $\pdv{f}{p}$ is the appropriate matrix of differentials. For any time varying quantity $\psi$, its time derivative is denoted by $\dot{\psi} = \odv{\psi}{t}$, and double derivative is denoted by $\ddot{\psi} = \odv[2]{\psi}{t}$. Finally, for a given $N\in\N$, $\eye{N}$ denotes an identity matrix of size $N\times N$. Unless otherwise mentioned, by measure of a set, we shall always mean the standard Lebesgue measure on the ambient Euclidean space.
\subsection{Organization:}
The remainder of this paper is organized as follows: In Section \ref{sec_gen_het_cov}, we introduce the notions of distributed sensing units and generalized coverage. Using generalized Voronoi partitioning, we formulate the Generalized Coverage Problem (Problem~\ref{gcov_tv_vor}) as an optimization problem over the set of agent configurations. Since Voronoi partition based methods perform poorly in scenarios with large areas of zero information, we introduce the notion of a ranking function and also propose an alternative time dependent coverage metric based on the ranking function. The time-invariant coverage problem is studied in Section \ref{sec:tiv_scen}, where we first highlight the limitations of the Voronoi-based coverage formulation and then propose the modified coverage control problem based on the ranking function. We also establish the asymptotic equivalence of the two coverage formulations and present a Lloyd's descent-based control algorithm \cite{cortes2004coverage} for achieving a locally optimal coverage configuration.

Section \ref{sec_time_var} considers the general time-varying coverage problem. Building on the control barrier function-based approach of \cite{lin2025disentangled}, we develop a disentangled control algorithm for asymptotically tracking a locally optimal time-varying coverage configuration. In Section \ref{sec5}, we specialize the proposed coverage framework to quadratic sensing models, where agent collaboration is represented through an underlying hypergraph. For completeness, Section \ref{sec6} briefly discusses the incorporation of obstacle avoidance and inter-agent collision avoidance into the coverage control framework. Numerical case studies and simulation results are presented in Section \ref{sec7}, followed by concluding remarks in Section \ref{sec8}.
\section{Generalized Heterogeneous Team Coverage}
\label{sec_gen_het_cov}
In this section, we formulate a generalized heterogeneous team coverage control problem in which agents cooperate as members of multiple sensing teams to acquire information over a bounded convex domain. Let $\domain\subset\R[d]$ be a nonempty, closed, bounded, and convex subset of $\R[d]$. For a fixed $N\in\N$, consider a team of $N$ mobile agents indexed by $\vertset\coloneqq\{1,2,\ldots,N\}$. The position of agent $i\in\vertset$ at time $t$ is denoted by $p_i(t)\in\domain$. When the time dependence is clear from the context, we suppress the argument $t$ and simply write $p_i$. To characterize the spatial distribution of information to be acquired by the team, let $\inform:\domain\times\Rpos\rightarrow\Rpos$ be a possibly time-varying density function, where $\inform(q,t)$ quantifies the relative importance of a point $q\in\domain$ at time $t$.

To model how the agents acquire information from the environment, we next introduce the sensing domains associated with the agents and their participating sensing teams.

\begin{defn}[Sensing Unit]
\label{sensingunit}
For a given $k\in[N]$, consider an ordered collection of $k$ agents $(i_1,\ldots,i_k)\eqqcolon\multi{i}$. Such a collection cooperatively acquires information from a point $q\in\domain$ and is referred to as a sensing unit. Let $\edgeset$ denote the collection of all sensing units, indexed by $\multi{i}$, and let $M=|\edgeset|$. Associated with each sensing unit $\multi{i}$ is a sensing-performance function
$$
f_{\multi{i}}:\domain^{k}\times\domain\lra\Rpos,
$$
where $f_{\multi{i}}(p_{i_1},\ldots,p_{i_k},q)$ quantifies the sensing performance of the $\multi{i}^{\text{th}}$ sensing unit at the point $q\in\domain$.    
\end{defn}
\begin{rmk}
Definition \ref{sensingunit} generalizes the notion of an individual sensing agent by allowing arbitrary teams of agents to jointly act as a sensing unit. The standard coverage control problem of \cite{cortes2004coverage} is recovered by setting $\multi{i}=i$ and $f_{\multi{i}}(p_i,q) = \norm{q-p_i}^2$. Similarly, choosing $\edgeset = \{(i_1,\ldots,i_k)\mid i_1,\ldots,i_k\in\vertset,i_1>i_2>\ldots>i_k\}$ and setting $f_\multi{i}(p_{i_1},\ldots,p_{i_k},q) = \alpha\exp(-\beta\sum_{i_k\in\multi{i}}\norm{p_{i_k}-q}^2)$ for each team \blue{give} us the $k$-level homogeneous coverage discussed in \cite{li2024higher}\footnote{\cite{li2024higher} formulates the problem as a maximization problem instead therefore the negative sign.}.    
\end{rmk} 

Since a sensing unit is completely characterized by its index $\multi{i} \coloneqq (i_1,\ldots,i_k)$, we shall often collect the arguments $p_{i_1},\ldots,p_{i_k}$ into a single argument $p$ and write $f_{\multi{i}}(p,q)$. It is important to note, however, that for a given sensing unit $\multi{i}$, the function $f_{\multi{i}}(p,q)$ depends only on the positions $(p_{i_1},\ldots,p_{i_k})\in\domain^k$ of the agents comprising that sensing unit, and not on the entire agent configuration $p\coloneqq(p_1,\ldots,p_N)\in\domain^N$.

For a given agent configuration $p\in\domain^N$ and point $q\in\domain$, a smaller value of $f_{\multi{i}}(p,q)$ indicates better sensing performance. Accordingly, a sensing unit $\multi{i}$ is said to outperform another sensing unit $\multi{j}$ at $q$ if
$$
f_{\multi{i}}(p,q)\leq f_{\multi{j}}(p,q).
$$
This ordering is consistent with the ordering induced by conventional Voronoi-based coverage schemes.

\begin{defn}[Region of Dominance]
\label{regdom_1}
For each sensing unit $\multi{i}$, let $W_{\multi{i}}\subset\domain$ denote its region of dominance, namely the region over which the $\multi{i}^{\text{th}}$ sensing unit acquires information. The overall sensing performance is then defined as
\begin{equation}
(p,W;t)\mapsto H(p,W;t)= \sum_{\multi{i}\in\edgeset} \int_{W_\multi{i}}f_\multi{i}(p,q)\inform(q,t)\d q,   
\end{equation}
where $p\coloneqq(p_1,\ldots,p_N)\in\domain^{N}$ and $W= (W_\multi{i}\mid \multi{i}\in\edgeset)$ is a partition of $\domain$ such that $\bigcup_{\multi{i}\in\edgeset} W_{\multi{i}} =\domain$.    
\end{defn}

With Definitions \ref{sensingunit} and \ref{regdom_1} in place, the generalized coverage control problem can be formulated as follows.

\begin{problem}
For each $t$, compute, if \blue{they} exist $p^*(t)\in\domain^{N},~\text{and}~W^*(t)$ such that for each $t$ \blue{they} solve 
\begin{equation*}
\begin{cases}
\minimize   &H(p,W;t)\coloneqq\sum_{\multi{i}\in\edgeset}\int_{W_\multi{i}} f_\multi{i}(p,q)\inform(q,t)\d q,\\ 
\text{subject to} & p=(p_1,\ldots,p_N)\in\domain^N,\text{ and } \bigcup\limits_{\multi{i}\in\edgeset}W_\multi{i}= \domain.
\end{cases}
\end{equation*}
\label{gcov_prob}
\end{problem}

\begin{assumption}
\label{ass1}
Before proceeding further, we place some assumptions to make Problem \ref{gcov_prob} well defined:
\begin{enumerate}[label=\textup{(A.\roman*)},leftmargin=*, widest=b, align=left]
    \item $\domain \subset\R[n]$ is convex and compact.
    \item For each $t$, $\inform(\cdot,t):\domain\lra \Rpos$ is measurable, nonnegative, bounded above and is integrable over $\domain$. 
    \item For each $\multi{i}\in\edgeset$, $f_\multi{i}:\domain^N\times\domain\lra\Rpos$, is at least twice continuously differentiable. 
    \item For each $\multi{i}\in\edgeset$ and each  fixed $p\in\domain^N$,  $f_\multi{i}(p_{i_1},\ldots,p_{i_k},q)>0$ for all $p$, such that there exist a $p_{i_l}\neq q$.
    \item For each fixed $q\in\domain$, $f_\multi{i}(\cdot,q)$ is strictly convex in its components $\{p_i\mid i\in\multi{i}\}$.
    \item For any given $\multi{i},\multi{j}\in\edgeset$, and for each $p\in\domain^N$ satisfying $p_i\neq p_j$ for all $i,j\in[N]$, the set $\{q\in\domain^N\mid f_\multi{i}(p,q)= f_\multi{j}(p,q)\}$ is a measure zero set.
    \item For each $t>0$, there exists a (possibly time dependent) set $\domain'(t)\subset\domain$ of nonzero Lebesgue measure, such that $\inform(q,t)>0$ on $\domain'(t)$. This is to ensure that $H(p,t)$ is strictly positive for all $t>0$.
\end{enumerate}    
\end{assumption}
\subsection{Generalized Voronoi Partition}
To solve Problem \ref{gcov_prob}, one must determine both the optimal agent configuration $p^*(t)$ and the corresponding optimal partition $W^*(t)$. For a fixed agent configuration $p$, the corresponding optimal partition is given by the following generalized Voronoi partition.
\begin{defn}[Generalized Voronoi Partition]
\label{gpr}
Let $p\coloneqq(p_1,\ldots,p_N)\in\domain^N$ be a given arbitrary agent configuration, such that $p_i\neq p_j$ for each $i\neq j\in[N]$. For each sensing unit $\multi{i}\in\edgeset$, define its generalized Voronoi cell as
\begin{equation}
V_{\multi{i}}(p)
\coloneqq
\left\{q\in\domain\mid
f_{\multi{i}}(p,q)\leq f_{\multi{j}}(p,q),~\forall \multi{j}\in\edgeset\setminus\{\multi{i}\}
\right\}.
\end{equation}
The collection $V(p)\coloneqq\big(V_{\multi{i}}(p)\mid \multi{i}\in\edgeset\big)$ is referred to as the generalized Voronoi partition of $\domain$ induced by the agent configuration $p$.
\end{defn}
\begin{rmk}
Definition \ref{gpr} generalizes the standard Voronoi partitions as given in \cite{cortes2004coverage}, which can be recovered by setting $\multi{i} =i$, and $f_i(p,q) = \norm{q-p_i}^2$ in Definition \ref{gpr}. 
\end{rmk}

We then have the following Proposition proving the optimality of Voronoi Partitioning.
\begin{prop}[Optimal Partitioning]
\label{thm_opt_par}
For a given agent configuration $p\in\domain^N$, such that $p_i\neq p_j$ for all $i\neq j$, $i,j\in[N]$, let $V(p)$ denote the generalized Voronoi partition as defined in  Definition \ref{gpr}. Then, for any other partition $W$ of $\domain$,
$$H(p,V(p);t)\leq H(p,W;t).$$
\end{prop}
\begin{proof}
Let $W=(W_{\multi{i}}\mid \multi{i}\in\edgeset)$ be an arbitrary partition of $\domain$. For each point $q\in\domain$, let $\multi{i}_V$ denote the sensing unit satisfying $q\in V_{\multi{i}_V}$ and let $\multi{i}_W$ denote the sensing unit satisfying $q\in W_{\multi{i}_W}$. Since $V(p)$ is the generalized Voronoi partition, by Definition \ref{gpr}, $f_{\multi{i}_V}(p,q)\leq f_\multi{j}(p,q)$, for all $\multi{j}\in\edgeset$, and hence for all $q\in\domain$, we have $f_{\multi{i}_V}(p,q)\leq f_{\multi{i}_W}(p,q).$ Consequently, we get
\begin{equation*}
    \int_{\domain}
    f_{\multi{i}_V}(p,q)\inform(q,t)\d q
    \leq
    \int_{\domain}
    f_{\multi{i}_W}(p,q)\inform(q,t)\d q.
\end{equation*}
Since every point (\blue{except for the} measure-zero boundaries of \blue{the} Voronoi cells) of $\domain$ belongs to exactly one cell of the partition $V(p)$ and exactly one cell of the partition $W$, the above inequality is equivalent to
\begin{equation*}
\begin{split}
\sum_{\multi{i}\in\edgeset}\int_{V_\multi{i}}f_\multi{i}(p,q)\inform(q,t)\d q\leq \sum_{\multi{i}\in\edgeset}\int_{V_\multi{i}}f_\multi{j}(p,q)\inform(q,t)\d q,
\end{split}   
\end{equation*}
which results in $H(p,V(p);t)\leq H(p,W;t)$ for any given partition $W$.
\end{proof}

Using Proposition \ref{thm_opt_par}, Problem \ref{gcov_prob} reduces to determining the optimal agent positions $p^*(t)$, while the corresponding optimal partition is given by $V(p^*(t))$.

Although this reduces the optimization problem to finding an optimal $p^*\in\domain^N$, even for convex $f_\multi{i}$s, the objective function $H(p,V(p);t)$ remains highly nonconvex. Consequently, multiple local minima and saddle points may exist, making the computation of globally optimal solutions computationally intractable in general. As a result, most of the existing literature focuses on computing locally optimal configurations. In this paper, we similarly restrict our attention to the following local optimization problem (and its associated variants).
\begin{problem}
\label{gcov_tv_vor}
Compute, if it exists, a configuration $p^*(t)\in\domain^N$ that (locally) minimizes
\begin{equation}
\label{h_vor}
\begin{split}
    H(p,V(p);t) &= \sum_{\multi{i}\in\edgeset}\int_{V_\multi{i}(p)}f_\multi{i}(p,q)\inform(q,t)\d q,\\ 
    &\eqqcolon H(p;t)
\end{split}
\end{equation}
over $p\in\domain^N$,
where, for brevity, we suppress the explicit dependence of $H$ on the partition $V(p)$.
\end{problem}
\subsection{Ranking Function}
One key limitation of the Voronoi-based coverage metric is that the resultant schemes often provide poor performance (as illustrated later in Section \ref{sec7} using a simulated example) in environments containing large regions with zero information density. 

In \cite{faghihi2025distributed}, the authors proposed an alternate scheme that overcomes the limitation of Voronoi Partition Schemes in single-agent coverage. In this article, we extend the idea to generalized coverage control. In this direction, we put forward some definitions which shall be useful in the subsequent sections.

\begin{defn}[Zero information area]
A region $\Omega\subset\domain$ with nonzero Lebesgue measure is called a zero information area if $\inform(q)=0$ for all $q\in\Omega$.
\end{defn}

\begin{defn}[Ranking Function]
\label{rankingfunction}
Let $p\in\domain^{N}$ be a given sensor configuration and $\edgeset$ be the set of sensing units; then for each sensing unit $\multi{i}\in\edgeset$, the ranking function $R_\multi{i}:\domain^N\times\domain\lra\Rpos$ is a map defined as
\begin{equation*}
    R_\multi{i}(p,q)=\sum_{\multi{j}\in\edgeset}\kappa(f_\multi{i}(p,q)-f_\multi{j}(p,q)),
\end{equation*}
where $\kappa$ is the Heaviside function given by 
\begin{equation}
 x\mapsto\kappa(x) = 
 \begin{cases}
     0,\quad &x\leq0,\\
     1,\quad &x>0.
 \end{cases}
\end{equation}
\end{defn}
For a given sensing unit $\multi{i}$, $R_\multi{i}$ takes values in $\{0,1,\ldots,M-1\}$, and ranks points in space $q\in\domain$ for sensing unit $i$. For points for which agent $\multi{i}$ outperforms all other sensing units in $\edgeset$, one has $R_\multi{i}(p,q)=0$, and for points for which it has the second-best performance, one has $R_\multi{i}(p,q)=1$, and so forth. Furthermore, one can see that $$R_\multi{i}(p,q)=0~\iff~q\in V_\multi{i}(p).$$

Using the ranking function, an alternate coverage metric $\hat{H}:\domain\times\Rpos\lra\Rpos$ can be defined as follows:
\begin{equation}
\label{h_rf}
    \hat{H}(p,t) = \sum_{\multi{j}\in\edgeset}\int_{\domain}h(R_\multi{j}(p,q),t)f_\multi{j}(p,q)\inform(q)\d q,
\end{equation}
where $(x,t)\mapsto h(x,t) = \exp\left(-\frac{x}{\lambda(t)}\right)$, and $\Rpos\ni t\mapsto\lambda(t)\in\Rpos$ is continuous, monotonically decreasing, and satisfies $\lim_{t\lra\infty}\lambda(t)\lra0$. In addition, $\lambda$ is such that $\pdv{\lambda}{t}$ and $\pdv[2]{\lambda}{t}$ be bounded.
\begin{rmk}
The metric $\hat{H}$ differs from $H$ in the following sense: unlike $H$, a sensing unit is not limited to its Voronoi partition and obtains information throughout the domain and with weights dependent on the value of the ranking function. 
\end{rmk}
\subsection{Some Useful Results}
Before we address Problem \ref{gcov_tv_vor} for time-invariant and time-varying settings, we shall prove a few lemmas and propositions regarding $H$ and $\hat{H}$ which shall be used in the subsequent sections.
\begin{prop} 
\label{lem3.2}
Consider the Generalized Coverage Control Problem \ref{gcov_tv_vor} with its associated data and Assumption \ref{ass1} in place. For a given agent configuration $p\in\domain^N$ and for each $\multi{i}\in\edgeset$, let $V_\multi{i}(p)$ be the Voronoi Partition as given by Definition \ref{gpr} and $R_\multi{i}$ be the ranking function as in Definition \ref{rankingfunction}. 

Consider the following maps: $H' :(s,p)\in\domain^N\times\domain^N\lra\Rpos $ defined by 
\begin{equation}
    (s,p)\mapsto H'(s,p)  = \sum_{\multi{i}\in\edgeset}\int_{V_\multi{i}(p)}f_{\multi{i}}(s,q)\inform(q,t)\d q,
\end{equation}
and $\tilde H : \domain^N\times\domain^N\times\Rpos\lra\Rpos$ defined by
\begin{multline}
    (s,p,t)\mapsto \tilde{H}(s,p;t)  = \\\sum_{\multi{i}\in\edgeset}\int_{\domain}h(R_\multi{i}(p,q),t)f_{\multi{i}}(s,q)\inform(q,t)\d q.
\end{multline}
Then we have the following result: $\tilde{H}(\cdot,\cdot;t)$ converges uniformly to $\bar{H}$ as $t\lra\infty$. 

Moreover, we have 
\begin{equation*}
    \pdv{\bar H}{s}(s,p) =  \sum_{\multi{i}\in\edgeset}\int_{V_\multi{i}(p)}\pdv{f_{\multi{i}}}{s}(s,q)\inform(q,t)\d q,
\end{equation*}
\begin{equation*}
    \pdv{\tilde H}{s}(s,p;t) = \sum_{\multi{i}\in\edgeset}\int_{\domain}h(R_\multi{i}(p,q),t)\pdv{f_{\multi{i}}}{s}(s,q)\inform(q,t)\d q.
\end{equation*}
and $\pdv{\tilde H}{s}(\cdot,\cdot;t)$ converges to $\pdv{\bar H}{s}$ as $t\lra\infty$.
\end{prop}
\begin{proof}
Note that for any $p\in\domain^N$, for each $\multi{i}\in\edgeset$, and for each $q\in\domain$, we have 
\begin{equation*}
    R_\multi{i}(p,q) = 0\iff q\in V_\multi{i}(p)~\forall q\in\domain,~ \multi{i}\in[M]. 
\end{equation*} 
Consequently, for any $t$ we have 
\begin{equation*}
\begin{split}
    &\tilde{H}(s,p;t) = \sum_{\multi{i}\in\edgeset}\int_{\domain}h(R_\multi{i}(p,q),t)f_{\multi{i}}(s,q)\inform(q,t)\d q, \\
    &= \sum_{\multi{i}\in\edgeset}\int_{V_\multi{i}(p)}f_{\multi{i}}(s,q)\inform(q,t)\d q,\\
    &~~+\sum_{\multi{i}\in\edgeset}\int_{\domain\setminus V_\multi{i}(p)}h(R_\multi{i}(p,q),t)f_{\multi{i}}(s,q)\inform(q,t)\d q,\\
    &= \bar{H} (s,p)+\sum_{\multi{i}\in\edgeset}\int_{\domain\setminus V_\multi{i}(p)}h(R_\multi{i}(p,q),t)f_{\multi{i}}(s,q)\inform(q,t)\d q.
\end{split}
\end{equation*}
For each $\multi{i}\in\edgeset$ define, 
$$\Gamma_\multi{i} = \max\{f_\multi{i}(p,q)\inform(q,t)\mid (p,q)\in\domain^{N}\times \domain,t\in\Rpos\},$$ 
and 
$$\Gamma = \max\{\Gamma_\multi{i}\mid\multi{i}\in\edgeset \}.$$ 
Then for all $(s,p)\in\domain^N\times\domain^N$ we have
\begin{equation*}
\begin{split}
    &\tilde H(s,p;t)-\bar H(s,p)\\
    &=\sum_{\multi{i}\in\edgeset}\int_{\domain\setminus V_\multi{i}(p)}h(R_\multi{i}(p,q),t)f_{\multi{i}}(s,q)\inform(q,t)\d q,\\
    &\leq \sum_{\multi{i}\in\edgeset}\int_{\domain\setminus V_\multi{i}(p)} \exp\left(-\frac{R_\multi{i}(p,q)}{\lambda (t)}\right)\Gamma_{\multi{i}}\d q,\\
    &\leq \Gamma\exp\left(-\frac{1}{\lambda(t)}\right)\sum_{\multi{i}\in\edgeset}\int_{\domain\setminus V_\multi{i}(p)}\d q,\\
    &\leq \Gamma|\edgeset|\mu(\domain)\exp\left(\frac{-1}{\lambda(t)}\right),\\
    &\leq \Gamma'\exp\left(-\frac{1}{\lambda(t)}\right),
\end{split}    
\end{equation*}
where $\mu(\domain) = \int_{\domain}\d q$ is the Lebesgue measure, and $\Gamma' = \Gamma M\mu(\domain)$. Now for any given $\epsilon>0$, fix a $t^*$ such that $\exp(\frac{-1}{\lambda(t^*)})\leq \epsilon/\Gamma'$, then for all $t>t^*$ one has
\begin{equation*}
    0\leq \tilde{H}(s,p;t)-\bar H(s,p)'\leq\epsilon 
\end{equation*} 
and hence $\tilde{H}(\cdot,\cdot;t)$ converges to $\bar{H}$ uniformly. Similarly we have 
\begin{equation*}
\begin{split}
&\norm{ \pdv{\tilde H}{s}(s,p;t)-\pdv{\bar H}{s}(s,p)}\\
&=\norm{\sum_{\multi{i}\in\edgeset}\int_{\domain\setminus V_\multi{i}(p)}h(R_\multi{i}(p,q),t)\pdv{f_{\multi{i}}}{s}(s,q)\inform(q,t)\d q},\\
&\leq\sum_{\multi{i}\in\edgeset}\int_{\domain\setminus V_\multi{i}(p)}h(R_\multi{i}(p,q),t)\norm{\pdv{f_{\multi{i}}}{s}(s,q)}\inform(q,t)\d q,
\end{split}    
\end{equation*}
Let 
$$\Lambda_\multi{i} \coloneqq \max\left\{\norm{\pdv{f_\multi{i}}{p_j}(p,q)\inform(q,t)}\mid (p,q)\in\domain^N\times\domain,t\in\Rpos\right\},$$ 
and 
$$\Lambda = \max\{\Lambda_\multi{i}\mid\multi{i}\in\edgeset \}.$$
Consequently we have
\begin{equation*}
 \norm{ \pdv{\tilde H}{s}(s,p;t)-\pdv{\bar H}{s}(s,p)} \leq \Lambda|\edgeset|\mu(\domain)\exp\left(-1/\lambda(t)\right)   
\end{equation*}
and for any $t^*$ such that $\exp(-1/\lambda(t^*))\leq \epsilon/(\Lambda|\edgeset|\mu(\domain))$, for all $t>t^*$
\begin{equation*}
     \norm{ \pdv{\tilde H}{s}(s,p;t)-\pdv{\bar H}{s}(s,p)} \leq \epsilon,
\end{equation*}
and hence $\pdv{\tilde H}{s}(\cdot,\cdot;t)$ converges uniformly to $\pdv{\bar H}{s}$.
\end{proof}
\begin{cor}
An immediate corollary of Proposition \ref{lem3.2} is $\hat{H}(\cdot,t)$ converges uniformly to $H$
\end{cor}
\begin{proof}
From definition of $H$, $\hat{H}$, $\bar{H}$ and $\tilde{H}$ one can see that for any $p\in\domain^N$
\begin{equation*}
    \bar{H}(p,p) = H(p) \text{ and } \tilde{H}(p,p;t) = \hat{H}(p;t)  
\end{equation*}
and using Proposition \ref{lem3.2} the assertion follows immediately.
\end{proof}
The coverage metrics $H$ and $\hat{H}$, as defined in \eqref{h_vor} and \eqref{h_rf}, are not differentiable for every configuration $p\in\domain^N$. However, if the agent configuration $p$ is such that it satisfies 
certain conditions, then $H$ and $\hat{H}$ are differentiable at $p\in\domain^N$, illustrated as follows: For a given agent configuration $p\in\domain^N$, and for each $\multi{i},\multi{j}\in\edgeset$, $\multi{i}\neq\multi{j}$ define 
\begin{equation*}
    T_{\multi{i}\multi{j}}(p) = \{q\in\domain\mid f_{\multi{i}}(p,q) = f_{\multi{j}}(p,q) \}
\end{equation*}
and 
\begin{equation*}
    T(p) = \bigcup\left\{T_{\multi{i}\multi{j}}(p)\mid (\multi{i},\multi{j})\in\edgeset\times\edgeset,\multi{i}\neq\multi{j}\right\},
\end{equation*}
then we have the following result:
\begin{prop}
\label{prop2.3}
Consider a given $p\in\domain^N$, such that $\mu(T_\multi{ij}(p'))=0$ for all $p'$ in an open neighborhood of $p$. In addition, suppose for each $\multi{i},\multi{j}\in\edgeset$, $\multi{i}\neq\multi{j}$ 
\begin{equation*}
    \norm{\pdv{f_\multi{i}}{q}(p,q)-\pdv{f_\multi{j}}{q}(p,q)}>0, \forall q\in T_\multi{ij}(p),
\end{equation*}
then for any such $p$, $H$ and $\hat{H}$ are differentiable, and for each $j\in[N]$ we have 
\begin{equation*}
    \pdv{H}{p_j} = \sum_{\multi{i}\in\edgeset}\int_{V_\multi{i}(p)}\inform(q)\pdv{f_\multi{i}}{p_j}(p,q)\d q,
\end{equation*}
and
\begin{equation*}
    \pdv{\hat H}{p_j} = \sum_{\multi{i}\in\edgeset}\int_{\domain}h(R_\multi{i}(p,q);t)\inform(q)\pdv{f_\multi{i}}{p_j}(p,q)\d q.
\end{equation*}
Moreover, we have 
\begin{equation*}
   \pdv{H}{p_j}(p,t) = \pdv{\bar{H}}{s_j}(p,p;t)\text{ and } \pdv{\hat H}{p_j}(p;t) = \pdv{\tilde H}{s_j}(p,p;t)
\end{equation*}
where $s = (s_1,\ldots,s_N)$.
\end{prop}
\begin{proof}
Let $p\in\domain^{N}$ be such that  $\mu(T_\multi{ij}(p))=0$ for each $\multi{i},\multi{j}\in\edgeset$, $\multi{i}\neq\multi{j}$. Since $|\edgeset|=M<\infty$, $T(p)$ is a measure zero set. Consequently, we have 
\begin{equation*}
\begin{split}
\hat{H}(p,t) &= \sum_{\multi{i}\in\edgeset}\int_{\domain}h(R_\multi{i}(p,q);t)f_{\multi{i}}(p,q)\inform(q,t)\d q\\
&=\sum_{\multi{i}\in\edgeset}\int_{\domain\setminus T(p)}h(R_\multi{i}(p,q);t)f_{\multi{i}}(p,q)\inform(q,t)\d q
\end{split}
\end{equation*}
For each $\multi{i}\in\edgeset$, and for each $k\in[0,|\edgeset|-1]$ define 
\begin{equation*}
    V_{\multi{i}}^k = \left\{q\in\domain\setminus T(p)\mid R_\multi{i}(p,q) = k\right\}
\end{equation*}
as the set of points having rank $k$ with respect to unit $\multi{i}$. Since for any $q\in\domain\setminus T(p)$ 
$$f_\multi{i}(p,q)\neq f_\multi{j}(p,q) ~\forall \multi{i}\neq\multi{j},$$ thus for each $k\in[0,M-1]$
$$V_\multi{i}^k(p,q)\cap V_\multi{j}^k(p,q) = \emptyset, \text{ and } \bigcup_{\multi{i}\in\edgeset} V_{\multi{i}}^k(p) = \domain\setminus T(p).$$ 
Furthermore, $\bnd{V_\multi{i}^k}$ and $\bnd{V_\multi{j}^k}$ share a common edge if and only if
\begin{equation*}
    V_{\multi{ij}}^k(p) = \left\{q\in\cl {V_{\multi{i}}(p)}\mid f_\multi{i}(p,q) -f_{\multi{j}}(p,q) = 0\right\}
\end{equation*}
is nonempty and is given by $V_{\multi{ij}}^k(p)$.

Note that from continuity of $f_\multi{i}$, for a $p\in\domain^N$ such that $\mu(T(p')) =0$ for all $p'$ in a small enough neighborhood of $p$,  $R_\multi{i}(p,q) = k$ implies there exists a neighborhood for $(p,q)$ such that $R_\multi{i}(p'',q'')=k$ for all $(p'',q'')$ in the neighborhood. Consequently on a small neighborhood of $p$, $\hat{H}$ can be equivalently written as
\begin{equation*}
\hat{H}(p,t) = \sum_{\multi{i}\in\edgeset}\sum_{k\in[0,|\edgeset|-1]}\int_{V_\multi{i}^k(p)} \exp\left(\frac{-k}{\lambda(t)}\right)f_\multi{i}(p,q)\inform(q,t)\d q.   
\end{equation*}
 
For each $k$ define 
$$\hat H_k(p,q) = \sum_{\multi{i}\in\edgeset}\int_{V_\multi{i}^k(p)} f_\multi{i}(p,q)\inform(q,t)\d q.$$ Using the Leibniz integral rule \cite{du1999centroidal}, we have
\begin{multline*}
\pdv{\hat H_k}{p_j} = \sum_{\multi{i}\in\edgeset}\int_{V_\multi{i}^k(p)}\pdv{f_\multi{i}}{p_j}(p,q)\inform(q,t)\d q\\
+\sum_{\multi{i}\in\edgeset}\sum_{\multi{j}\in\edgeset\setminus \multi{i}}\int_{V_\multi{ij}^k(p)}f_\multi{i}(p,q)\inform(q,t)\eta^\top_{\multi{ij}}\pdv{q}{p_j}\d \sigma
\end{multline*}
where $\eta_{\multi{ij}}$ is the outward unit normal for $V_\multi{ij}(p)$ and $\d\sigma$ is the arc length segment. Since for any $\multi{i}\neq\multi{j}$
\begin{equation*}
    \eta_{\multi{ij}} = -\eta_\multi{ji} \text{ and } f_{\multi{i}}(p,q) = f_{\multi{j}}(p,q) 
\end{equation*}
for all $q\in V_{\multi{ij}}^k(p)$, the second term in the expansion of $\pdv{\hat H}{p_j}$ vanishes and we have 
\begin{equation*}
\pdv{\hat{H}^k}{p_j}(p,q) = \sum_{\multi{i}\in\edgeset}\int_{V_\multi{i}^k(p)}\pdv{f_\multi{i}}{p_j}(p,q)\inform(q,t)\d q.    
\end{equation*}
Finally, from the fact $\hat{H} = \sum_{k}\hat \exp(-k/\lambda)H_k$, we have 
\begin{equation*}
\begin{split}
\pdv{\hat{H}}{p_j}& = \sum_{k}\exp(-k/\lambda)\pdv{}{\hat H_k}{p_j}\\
& = \sum_{k}\exp(-k/\lambda)\sum_{\multi{i}\in\edgeset}\int_{V_\multi{i}^k(p)}\pdv{f_\multi{i}}{p_j}(p,q)\inform(q,t)\d q\\
& = \sum_{\multi{i}\in\edgeset}\sum_{k}\exp(-k/\lambda)\int_{V_\multi{i}^k(p)}\pdv{f_\multi{i}}{p_j}(p,q)\inform(q,t)\d q\\
& = \sum_{\multi{i}\in\edgeset}\int_{\domain\setminus T(p)}h(R_\multi{i}(p,q),t)\pdv{f_\multi{i}}{p_i}(p,q)\inform(q,t)\d q\\
&=\sum_{\multi{i}\in\edgeset}\int_{\domain}h(R_\multi{i}(p,q),t)\pdv{f_\multi{i}}{p_j}(p,q)\inform(q,t)\d q\\
&= \pdv{\tilde{H}}{s_j}(p,p;t)
\end{split}
\end{equation*}
Since $H(p,t) = \hat{H}_0(p,t)$, we have 
\begin{equation*}
\pdv{H}{p_j}(p,t) = \sum_{\multi{i\in\edgeset}}\int_{V_\multi{i}(p,t)}\pdv{f_\multi{i}}{p_j}\inform(q,t)\d q = \pdv{\bar H}{s_j}(p,p;t)    
\end{equation*}
thereby concluding the assertion.
\end{proof}
An immediate consequence of Proposition \ref{prop2.3} is that differentiability of $H$ and $\hat{H}$ is completely characterized by $f_\multi{i}$. In the sequel, we shall assume that the functions $f_\multi{i}$s are such that for almost all $p$, $H$ and $\hat{H}$ are differentiable. 

Furthermore, for any $p$ such that $H$ and $\hat{H}$ are differentiable then 
\begin{equation}
\label{eq2.7}
    \norm{\pdv{\hat H}{p}(p,t)-\pdv{H}{p}(p,t)}\leq \Lambda |\edgeset|\mu(\domain)\exp(-1/\lambda(t))
\end{equation}
where $\Lambda$ is as defined in Proposition \ref{lem3.2}.
\begin{rmk}
Since $H$ and $\hat{H}$ are differentiable only for configurations $p\in\domain^N$ that satisfy the assumptions of Proposition \ref{lem3.2}, this can lead to convergence issues when tackling coverage control problems. It is customary to assume that the resulting agent trajectories $p(t)$ maintain configurations for which $\pdv{H}{p}$ is well-defined. For the standard coverage control problem \cite{cortes2004coverage} it translates to ensuring $p_i\neq p_j$ for all $i\neq j \in [N]$. Such assumptions are also enforced in higher-order coverage models considered in \cite{jiang2015higher,jiang2019higher} and are often handled by introducing relevant tie-breaking conditions when $f_\multi{i}(p,q) = f_\multi{j}(p,q) $. 
\end{rmk}

To avoid convergence issues, we place the following assumption on Problem \ref{gcov_tv_vor}.
\begin{assumption}
\label{ass2}
For all $t$, agent trajectories $p(t)$ are such that $\pdv{\hat H}{p}$ and $\pdv{H}{p}$ remain differentiable. Moreover, for each $t$, all local minimizers of $\hat{H}(\cdot,t)$ are in the interior of $\domain$ and are such that $\pdv{H}{p}$ is well defined at the local minimizers.
\end{assumption}

Finally, throughout the paper, the agents are modeled as single-integrator systems with unrestricted control inputs, i.e., for each $i\in[N]$, the agent's dynamics are given by
\begin{equation}
\label{kinmod}
\tag{$\Sigma$}
    \dot{p}_i = u_i,
\end{equation}
where $u_i\in\R[d]$ is the control input to be designed. In addition, we assume that the trajectories generated by the controller stay inside $\domain^N$.
\section{Time Invariant Scenario}
\label{sec:tiv_scen}
To build solutions for the Generalized Coverage Problem (Problem \ref{gcov_tv_vor}), we begin our discussion with the time-invariant scenario with static density functions, and subsequently build toward time-varying density functions. In this direction, in Problem \ref{gcov_tv_vor}, consider a time-invariant density function $q\ni\domain\mapsto\inform(q)\in\Rpos$. Then we have the following optimization problem:
\begin{problem}
\label{gcov_tiv}
Compute, if it exists, a local minimizer $p^*\in\domain^N$, such that it locally minimizes
\begin{equation}
\label{h_voronoi}
    H(p) = \sum_{\multi{i}\in\edgeset}\int_{V_\multi{i}(p)}f_\multi{i}(p,q)\inform(q)\d q,
\end{equation}
where $V_\multi{i}(p)$ is the Voronoi partition given by Definition \ref{gpr}.
\end{problem}

For a time-invariant scenario, we have the following result:
\begin{thm}
\label{thm3.1}
Let $p(0)\in\domain^{N}$ be the given arbitrary initial positions of the agents; then for each $i\in [N]$
\begin{equation}
\label{u_tiv}
    u_i = -\gamma_i\sum_{\multi{j}\in\edgeset}\int_{V_\multi{j}(p)}\pdv{f_\multi{j}}{p_i}(p,q)\inform(q)\d q,
\end{equation}
with $\gamma_i>0$, asymptotically drives agents from $p(0)$ to the set of critical points of $H$, given by  
\begin{equation}
    H^{-1}_p(0) \coloneqq \left\{p\in\domain^{N}\mid\pdv{H}{p}=0\right\}.
\end{equation}
Further, if every limiting critical point $p^*$ of $H$ is an isolated minimizer of $H$ then the trajectories $p(t)$ converge to a  local solution of 
Problem \ref{gcov_tiv}.
\end{thm}
\begin{proof}
Along the closed-loop trajectories of \eqref{kinmod} under the control law
\eqref{u_tiv},
\begin{equation*}
\begin{split}
\dot H(p(t))
&=
\sum_{i\in[N]}
\pdv{H}{p_i}\dot p_i
=
-\sum_{i\in[N]}
\gamma_i
\left(
\norm{\pdv{H}{p_i}}
\right)^2
\le0.
\end{split}
\end{equation*}
Hence $H$ is a Lyapunov-like function for the closed-loop system. Since
$\domain^{N}$ is compact and positively invariant, every trajectory is bounded.
Moreover,
$$
\dot H(p)=0 \iff \pdv{H}{p} =0,
$$
or equivalently $p\in H^{-1}_p(0)$,
so the set
$$
\{p\in\domain^N\mid\dot H(p)=0\}= H_p^{-1}(0),
$$
coincides with the set of critical points of \(H\). Therefore, by LaSalle's
Invariance Principle \cite{khalil2002nonlinear}, every trajectory converges to
the largest positively invariant subset of $H_p^{-1}(0)$.

Furthermore, every local minimizer of Problem~\ref{gcov_tiv} satisfies the
first-order necessary optimality condition: $$\pdv{H}{p}(p^*) =0,$$
and hence belongs to $H_p^{-1}(0)$. 

Finally, if every limiting critical point is an
isolated local minimizer of $H$, then the invariant set reduces to isolated
equilibria, implying that each trajectory converges to one such local minimizer.
Thus the agents asymptotically converge to a local solution of Problem
\ref{gcov_tiv}.
\end{proof}

Voronoi partition-based methods perform poorly in scenarios when the underlying region $\domain$ has large zero-information areas. In such scenarios, as shown in Section \ref{sec7}, ranking function methods often perform better.

From the definition of $\hat{H}$ and $H$, we have the following proposition:
\begin{prop}
\label{thm_timevarying_equivalence}
Consider the time-invariant optimal coverage problem (Problem \ref{gcov_tiv}) with the Assumptions \ref{ass1} and \ref{ass2} in place. Let $h$, $\lambda$, $H$ and $\hat{H}$ be as defined above. For any given continuous trajectory $\Rpos\ni t\mapsto p(t)\in\domain^N$, satisfying 
\begin{equation*}
    \lim_{t\lra\infty}\pdv{\hat H}{p}(p(t),t) = 0,
\end{equation*}    
one has
\begin{equation*}
    \lim_{t\lra\infty}\pdv{ H}{p}(p(t)) = 0.
\end{equation*}
Moreover, let $\mathcal{P}\subset\domain^N$ be the set of accumulation points\footnote{Consider a signal $x(t)\in\Omega$ ($\Omega$ being compact), then a point $x^*$ is an accumulation point of $x(t)$ if and only if there exists a sequence $\{x(t_k)| k\in\N, t_k\lra\infty\}$ converging to $x^*$.}
 of $p(t)$. Suppose for any $p^*\in \mathcal{P}$, $\pdv{H}{p}$ is continuous at $p^*$, then for any $p^*\in \mathcal{P}$, $$\pdv{H}{p}(p^*) = 0.$$
\end{prop}
\begin{proof}
For any given trajectory $t\mapsto p(t)$ one can write 
\begin{equation*}
\begin{split}
\norm{\pdv{H}{p}(p(t))} = \norm{\pdv{H}{p}(p(t))-\pdv{\hat H}{p}(p(t),t)+\pdv{\hat H}{p}(p(t),t)},&\\
\leq \norm{\pdv{H}{p}(p(t))-\pdv{\hat H}{p}(p(t),t)}+\norm{\pdv{\hat H}{p}(p(t),t)}.&
\end{split}    
\end{equation*}
From \eqref{eq2.7}
one can see that if $\pdv{\hat H}{p}(p)$ and $\pdv{H}{p}$ are well defined along $p(t)$ for each $t$, then for any given $\epsilon>0$, there \blue{exists} a $t'$ such that for all $t'$
\begin{equation*}
    \norm{\pdv{H}{p}(p(t))-\pdv{\hat H}{p}(p(t),t)}\leq \frac{\epsilon}{2}~\forall t>t'
\end{equation*}
Similarly, since $\lim_{t\lra\infty}\pdv{\hat H}{p}(p(t),t) = 0$, for any $\epsilon>0$, there exists a $t''$, such that
\begin{equation*}
    \norm{\pdv{\hat H}{p}(p(t),t)}\leq \frac{\epsilon}{2}~ \forall t>t''.
\end{equation*}
Consequently for any given $\epsilon>0$, there exists a $t^* = \max(t',t'')$, such that for all $t\geq t^*$,
\begin{equation*}
    \norm{\pdv{H}{p}(p(t))}\leq \epsilon~\forall t\geq t^*
\end{equation*}
and thus $\lim_{t\lra\infty}\pdv{H}{p}(p(t)) = 0$.

Let $p^*\in\mathcal{P}$, then there \blue{exists} a sequence $t_k\lra p(t_k)$ converging to $p^*$. From the continuity of $\pdv{H}{p}$ we have
\begin{equation*}
0 = \lim_{k\lra\infty}\pdv{H}{p}(p(t_k)) = \pdv{H}{p}\left(\lim_{k\lra\infty} p(t_k)\right) = \pdv{H}{p}(p^*).
\end{equation*}
Since $p^*$ is chosen arbitrarily, therefore, for any $p^*\in\mathcal{P}$, $\pdv{H}{p}(p^*) = 0$
thereby completing the assertion.
\end{proof}

One can now use a gradient descent-based algorithm to find minimizers of $\hat{H}$ and $H$. We then have the following result:
\begin{thm}
\label{gcov_tvar_thm}
Consider the coverage control Problem \ref{gcov_tiv}, and let $p(0)\in\domain^{N}$ be a given arbitrary initial configuration such that $p_i(0)\neq p_j(0)$ for all $i,j \in [N]$. Consider the optimal coverage Problem \ref{gcov_tiv} with Assumptions \ref{ass1} and \ref{ass2} in place. Let $\lambda$, $h$, $H$, and $\hat { H}$ be defined as in Section \ref{sec_gen_het_cov}. 
Consider agent dynamics \eqref{kinmod} and a control input $u = (u_1,\ldots,u_N)\in\R[dN]$, with  
\begin{equation}
\label{gcov_rf_ctrl}
    u_i = -\gamma_i\sum_{\multi{j}\in\edgeset}\int_{\domain}h(R_\multi{j}(p,q),t)\pdv{f_\multi{j}}{p_i}\inform(q)\d q,
\end{equation}
and $\gamma_i>0$ for all $i\in[N]$.
Suppose \blue{that the} second order derivatives of $\hat H$ i.e. $\pdv[2]{\hat H}{p}$, $\pdv{\hat H}{p,t}$ $\pdv[2]{\hat H}{t}$, are bounded on a neighborhood of the trajectory $p(t)$ generated under the control input $u(t)$ given  by \eqref{gcov_rf_ctrl}, then
\begin{equation*}
    \lim_{t\lra\infty}\pdv{H}{p}(p(t)) = 0.
\end{equation*}
Moreover, if the set of critical points of $H$
\begin{equation*}
    H^{-1}_p(0) = \left\{s\in\domain^{N}\mid \pdv{H}{p}(s) = 0\right\} 
\end{equation*}
is finite (and hence isolated points), then $p(t)$ converges in $H^{-1}_p(0)$. Furthermore, if every limiting critical point of $H$ is an isolated local minimizer of $H$, then the trajectories asymptotically converge to a solution of Problem \ref{gcov_tiv}.
\end{thm}
\begin{proof}
Consider a Lyapunov like function $\Psi:\domain^N\times\Rpos$, mapping $(p,t)\mapsto \Psi(p,t) = \hat H(p,t)$. From definition of $\Psi$, we have
\begin{equation*}
    \dot{\Psi} = \sum_{i\in[N]}\pdv{\hat H}{p_i}^\top \dot{p}_i+\pdv{\hat H}{t}.
\end{equation*}
From agent dynamics \eqref{kinmod}, and substituting the control input from \eqref{gcov_rf_ctrl}, we have 
\begin{align*}
\pdv{\hat H}{p_i}^\top \dot p_i&=\left( \sum_{\multi{j}\in\edgeset}\int_{\domain} h(R_\multi{j}(p,q),t)\pdv{f_\multi{j}}{p_i}(p,q)\inform(q)\d q \right)^\top u_i,\\
&=-\gamma_i\left( \sum_{\multi{j}\in\edgeset}\int_{\domain} h(R_\multi{j}(p,q),t)\pdv{f_\multi{j}}{p_i}(p,q)\inform(q)\d q \right)^2,\\
&= -\gamma_i\norm{\pdv{\hat H}{p_i}}^2,
\end{align*}
and 
\begin{equation*}
\pdv{\hat H}{t} =  \sum_{\multi{j}\in\edgeset}\int_{\domain}\pdv{h}{t}(R_\multi{j},t)f_\multi{j}(p,q)\inform(q)\d q.
\end{equation*}
Since $\lambda$ is a monotonically decreasing function, we have $\pdv{\lambda}{t}<0$, and therefore, for all $(p,t)\in\domain^N\times\Rpos$,  $$\pdv{h}{t}(R_\multi{j},t)\coloneqq  \frac{R_\multi{j}}{\lambda^2(t)}\exp\left(-\frac{R_\multi{j}}{\lambda(t)}\right)\pdv{\lambda}{t}\leq 0.$$ 
Consequently, we have
\begin{equation*}
\dot{\Psi} = -\sum_{i\in[N]}\gamma_i\norm{\pdv{\hat H}{p_i}}^2+\pdv{H}{t}\leq -\sum_{i\in[N]}\gamma_i\norm{\pdv{\hat H}{p_i}}^2. 
\end{equation*}
Furthermore, since $\lim_{t\lra \infty}\pdv{\hat H}{t} = 0$, 
\begin{equation*}
    \lim_{t\lra \infty}\dot{\Psi}(p,t) = 0 \iff \lim_{t\lra\infty}\pdv{\hat H}{p} = 0.
\end{equation*}
Since $\pdv[2]{\hat H}{p}$, $\pdv{\hat H}{p,t}$ and $\pdv[2]{\hat H}{t}$ are bounded, $\ddot{\psi}$ is bounded and therefore uniformly continuous, with $\dot{\Psi}\leq 0$ for all $t$ and using Barbalat's lemma \cite{barbalat1959systemes} we have $$\lim_{t\lra \infty}\dot{\Psi}(t)= 0  \implies \lim_{t\lra\infty}\pdv{\hat H}{p}(p(t)) = 0.$$ 

Since $u_i$ is bounded for each $i\in[N]$, $p(t)$ is continuous and $\domain^N$ is compact, $p(t)$ has an accumulation point and from continuity of $\pdv{H}{p}$ along $p(t)$, for every accumulation point $p^*$ of $p(t)$, 
\begin{equation*}
 \lim_{t\lra\infty}\pdv{\hat{H}}{p}(p(t)) =   \pdv{H}{p}(p^*) = 0.
\end{equation*}
Further, if the set of critical points of $H$ 
\begin{equation*}
    H_{p}^{-1}(0) \coloneqq \left\{s\in\domain^N\mid \pdv{H}{p}(s)=0\right\}
\end{equation*}
is finite (and hence isolated), then $p(t)$ converges to one of the critical points. Finally, if every critical point of $H$ is an isolated local minimizer, then $p$ converges to a (local) solution of Problem \ref{gcov_tiv}.
\end{proof}
\begin{rmk}
We make the following remarks on Theorem \ref{gcov_tvar_thm}
\begin{enumerate}[label=\textup{(\roman*)},leftmargin=*, widest=b, align=left]
\item Theorem \ref{gcov_tvar_thm} only ensures convergence to the critical point; one needs an additional condition on the Hessian of $H$, i.e., $\mathrm{D}^2H(p^*)$ is positive definite to ensure local minima. However, if we suppose $H^{-1}_p(0)$ is finite, and all critical points of $H$ are regular, i.e., $\mathrm{D}^2H(p)$ is nonsingular for all $p\in H^{-1}_p(0)$, then any $p'$ that is not a local minimum is an unstable equilibrium point, and the set of trajectories converging to such a $p'$ is of measure zero in $\domain^N$. Consequently, for almost all initial conditions, Theorems \ref{thm3.1} and \ref{gcov_tvar_thm} ensure trajectories converge to a local solution of Problem \ref{gcov_tiv}. 
\item The convergence of Theorem \ref{gcov_tvar_thm} depends on the choice of the map $h$. As long as $\Rpos\times\Rpos\in(x,t)\mapsto h(x,t)$ satisfies the following conditions:
\begin{enumerate}[label=\textup{(\alph*)},leftmargin=*, widest=b, align=left]
    \item for each $t>0$, $h(0,t)=1$.
    \item for each $x\neq 0$, $h(x,\cdot)$ is monotonically decreasing, with $\lim_{t\lra\infty}h(x,t)=0$ for all $x$.
    \item $\pdv{h}{t}(x,t)$ and $\pdv[2]{h}{t}(x,t)$ are bounded for each $x,t$.
\end{enumerate}
$h(x,t) = \exp\left(-x/\lambda(t)\right)$ with $\lambda(t) = \lambda_s\alpha^{-rt}$, with $\lambda_s,~\alpha>1,~r>0$ is one such function satisfying the above requirements; however, one may come up with alternate choices as well. Here, in this paper, we do not analyze the effect of the choice of $h$ on convergence. However, such an analysis and an appropriate choice of $h$ are important to consider in future extensions. 
\item For each sensing unit $\multi{i}$, in $t=0$, $h(R_\multi{i}(p,q),t)$ is non-zero for all $q\in\domain$ with $h(R_\multi{i}(p,q),0)=1$ for all $q\in V_\multi{i}(p,q)$ and $h(R_\multi{i}(p,q),0)<1$ otherwise. This allows the sensing units to explore the entire domain at $t=0$ and then, as $t\lra\infty$, restrict the sensing to their respective Voronoi partitioning. Thus, an appropriate selection of $h$ is crucial for optimal convergence.
\end{enumerate}
\end{rmk}

\subsection{Discrete-time implementation}
The control law given in \eqref{u_tiv} and \eqref{gcov_rf_ctrl} drives agents to a local optimal solution of  Problem \ref{gcov_tiv}. However, in order to implement these controls, the agents must continuously compute and update their Voronoi Partitions in the former and Ranking Function values in the latter, at each time instant in real time. This is computationally expensive; further, the agents also need to share their information for coordinating with each other. For the standard coverage problem and Voronoi Partitioning methods, Cortes et al. in \cite{cortes2004coverage} present a family of discrete-time Lloyd's-descent algorithms that drive agents to a configuration resulting in optimal coverage, in a discrete fashion. In this paper, based on Lloyd's algorithm, we present an algorithm that enables agents to converge to local optimal solutions of Problem \ref{gcov_tiv}, requiring only that agents evaluate ranking function values at discrete instances. In this direction, let $k\in\N$ be the discrete time index and, for a given $k$, $p_k$ denote the agents' positions at the $k^\text{th}$ instance. In addition, let $\{\lambda_k\mid k\in\N\}$ be a monotonically decreasing sequence with $\lim_{k\lra\infty}\lambda_k = 0$. Consider $p_k$ to be updated as per Algorithm \ref{alg-dis-gpr}
\begin{algorithm}
\caption{Lloyd's Descent based Discrete Time Implementation\label{alg-dis-gpr}}
\begin{algorithmic}
\State  \textbf{DATA}: {$\domain, \inform, p_0,\epsilon$}
\State $k \gets 0$
\State \textbf{RESULT}: {$p^* = p_k$}
\While{$\norm{p_{k+1}-p_{k}}>\epsilon$}
\State For each $q\in\domain$, $\multi{i}\in\edgeset$ compute
$$
\vspace{-10pt}
R_\multi{i}(p_k,q) = \sum_{\multi{j}\in\edgeset}\kappa(f_\multi{i}(p_k,q)-f_\multi{j}(p_k,q)).$$
\vspace{-10pt}
\State Define,
\vspace{-5pt}
\begin{multline*}
\vspace{-5pt}
  s\mapsto\bar H(s,p_k,k) = \\\sum_{\multi{i}\in\edgeset}\int_{\domain}\exp(-\frac{R_\multi{i}(p_k,q)}{\lambda_k})f_\multi{i}(s,q)\inform(q)\d q.
\end{multline*}
\vspace{-5pt}
\State Compute
\vspace{-5pt}
$$s^*(p_k;k) = \arg\min\{\bar H(s;p_k,k)\mid s\in\domain^{N}\}.$$
\vspace{-10pt}
\State Set $p_{k+1}\gets s^*(p_k;k).$
\State Set $k\gets k+1.$
\EndWhile
\end{algorithmic}
\end{algorithm}
Then we have the following result
\begin{thm}[Discrete-time Lloyds' Descent]
\label{thm_discrete}
Consider the coverage control Problem \ref{gcov_tiv}, along with Assumptions \ref{ass1} and \ref{ass2}. Consider a monotonically decreasing sequence $(\lambda_k\in\Rspos\mid \lambda_{k+1}\leq\lambda_{k},k\in\N)$, satisfying $\sum_{k\in\N}\exp(-1/\lambda_k)<\infty$. For each fixed $k$, define $\hat{H}(\cdot;k):\domain^N\lra\Rpos$, given by 
\begin{equation*}
    \hat H(p;k) = \sum_{\multi{i}\in\edgeset}\int_{\domain}\exp(-R_\multi{i}(p,q/\lambda_k)f_\multi{i}(p,q)\inform(q)\d q,
\end{equation*}
and $\bar{H}(\cdot,\cdot;k):\domain^{N}\times\domain^N\lra\Rpos$, given by 
\begin{equation*}
    \bar H(s,p;k) = \sum_{\multi{i}\in\edgeset}\int_{\domain}\exp(-R_\multi{i}(p,q/\lambda_k)f_\multi{i}(s,q)\inform(q)\d q.
\end{equation*}
and consider a sequence $(p_k\mid k\in\N)$ generated by Algorithm \ref{alg-dis-gpr}, i.e., 
\begin{equation*}
    p_{k+1} = s^*(p_k;k) = \arg\min\{\bar{H}(s,p_k;k)\mid s\in\domain^N\},
\end{equation*}
then $H(p_k)$ converges to a limit.

Suppose in addition, $\hat H$ satisfies the following: for each $k\in \N$ and for each $p\in\domain^N$, let $$s^*(p;k) = \arg\min\{\hat H(s,p;k))\mid s\in\domain^N\},$$ then if for all $(s,p)\in\domain^{N}\times\domain^N$, \begin{equation}
\label{eq3.9}
    \bar H(s,p;k)-\bar H(s^*(p;k),p;k)\geq \varrho(\norm{s-s^*(p;k)}),
\end{equation}
where $\varrho:\Rpos\lra\Rpos$ is a positive definite function, i.e., $\varrho(0) = 0$ and $\varrho(r)>0$ for $r>0$.

Let $\mathcal{P}$ be the set of accumulation points\footnote{Consider a sequence $\{x_k\}$, then a point $x^*$ is an accumulation point of $x_k$ if and only if there exists a subsequence $\{x_{k_m}\}$ converging to $x^*$.} of the sequence ${p_k}$. Suppose for every $p^*\in\mathcal{P}$, the family 
\begin{equation*}
    \mathcal{S} = \{s^*(.;k)\mid k\in\N\}
\end{equation*}
is equicontinuous at $p^*$ i.e., for every given $\epsilon>0$, there exists a $\delta>0$, such that for all $k\in\N$, 
\begin{equation*}
    \norm{s^*(p;k)-s^*(p^*;k)}\leq \epsilon~\forall \norm{p-p^*}\leq \delta
\end{equation*}
then 
\begin{equation*}
    \lim_{k\lra\infty}s^*(p^*;k) = p^*.
\end{equation*}
Moreover, if $p^*\in\intr\domain^N$, and $\pdv{H}{p}$ is continuous at $p^*$, then $p^*$ is a critical point of $H$ i.e., $p^*\in H^{-1}_p(0)$. 

Finally, if $H^{-1}_p(0)$ is finite then $p_k$ converges in $H^{-1}_p(0)$ and if in addition, every critical point in $H$ is also a local minimizer of $H$, then $p^* = \lim_{k\lra\infty} p_k$ is a local solution of Problem \ref{gcov_tiv}. 
\end{thm}
\begin{proof}
Using Proposition \ref{lem3.2}, for any $p\in\domain^N$ we have 
\begin{equation}
\label{eq3.6}
    0\leq \bar{H}(s,p;k)-H'(s,p)\leq \Gamma'\exp(-1/\lambda_k),
\end{equation}
and
\begin{equation}
\norm{\pdv{\bar H}{s}(s,p;k)-\pdv{H'}{s}(s,p)}\leq \Lambda'\exp(-1/\lambda_k),    
\end{equation}
where $\Gamma'$ and $\Lambda'$ are as in Proposition \ref{lem3.2}. 

Moreover, for any $p\in\domain^N$, 
$$\bar{H}(p,p;k) = \hat{H}(p;k) \text{ and }  H'(p,p) = H(p),$$ 
and 
$$\pdv{\bar H}{s}(p,p;k) = \pdv{\hat H}{p}(p;k) \text{ and } \pdv{H'}{s}(p,p) = \pdv{H}{p}(p).$$
Furthermore, from the definition of $H'$, we have
\begin{equation*}
    H'(s,p) = \sum_{\multi{i}\in\edgeset}\int_{V_\multi{i}(p)}f_\multi{i}(s,q)\inform(q)\d q.
\end{equation*} 
Since the Voronoi Partition corresponding to $s$ is $V(s)$, using Proposition \ref{thm_opt_par} we have 
\begin{multline*}
        H'(s,p) = \sum_{\multi{i}\in\edgeset}\int_{V_\multi{i}(p)}f_\multi{i}(s,q)\inform(q)\d q\\\geq \sum_{\multi{i}\in\edgeset}\int_{V_\multi{i}(s)}f_\multi{i}(s,q)\inform(q)\d q = H'(s,s),
\end{multline*}
and consequently for any $(s,x)\in\domain^N\times\domain^N$, 
\begin{equation}
\label{eq3.8}
  H'(s,x)\geq H'(s,s) = H(s).
\end{equation}

Now, for the proof of Theorem \ref{thm_discrete}, consider a given $k\in\N$:  Since 
\begin{equation*}
    p_{k+1} = \arg\min\{\bar H(s,p_{k};k)\mid s\in\domain^N\},
\end{equation*}
we have
\begin{equation*}
    \bar{H}(p_{k+1},p_k;k)\leq \bar{H}(p_k,p_k;k),
\end{equation*}
and from \eqref{eq3.8}, we have 
\begin{equation*}
    H'(p_{k+1},p_{k+1})\leq H'(p_{k+1},p_{k}).
\end{equation*}
Using \eqref{eq3.6}, there exists an $\epsilon_k>0$ such that for any $(s,p)\in\domain^N\times\domain^N$
\begin{equation*}
    |H'(s,p)-\bar H(s,p;k)|\leq \epsilon_k
\end{equation*}
Combining, we get
\begin{align*}
H(p_{k+1})&=H'(p_{k+1},p_{k+1})\\
&\leq H'(p_{k+1},p_k)\\
&\leq \bar{H}(p_{k+1},p_k;k)\\
&\leq \bar{H}(p_{k},p_k;k)\\
&\leq H'(p_k,p_k)+\epsilon_k = H(p_k)+\epsilon_k.
\end{align*}
From Proposition \ref{lem3.2}, we have $\epsilon_k\leq \Gamma'\exp(-1/\lambda_k)$, and therefore for a sequence $\lambda_k$ satisfying $\sum_{k\in\N}\exp{1/\lambda_k}<\infty$, we have, $\sum_{k\in\N}\epsilon_k<\infty$, and therefore $H(p_k)$ is convergent. Doing some rearrangement, for each $k\in\N$, we can write 
\begin{equation*}
    H'(p_{k+1},p_{k+1})\leq H'(p_{k+1},p_k)\leq H'(p_{k},p_{k})+\epsilon_k,
\end{equation*}
and therefore for each $K\in\N$ 
\begin{multline*}
 H'(p_{K},p_{K})-H'(p_1,p_1)\leq \\\sum_{k\in[K]} H'(p_{k+1},p_k)-H'(p_{k},p_k)\leq \sum_{k\in[K]}\epsilon_k.  
\end{multline*}
Since $\epsilon_k$ is summable and $\lim_{K\to\infty}H(p_K) = H^*\geq 0$, we have 
\begin{equation*}
-\infty<\sum_{k\in\N} H'(p_{k+1},p_k)-H'(p_{k},p_k)<\infty,    
\end{equation*}
and hence is summable. Using uniform convergence of $\bar{H}$ to $H$, a similar argument can be made to show that
\begin{equation*}
-\infty<\sum_{k\in\N}\bar H(p_{k+1},p_k;k)-\bar H(p_{k},p_k;k)<\infty,     
\end{equation*}
and hence is summable. Therefore, we have 
\begin{equation*}
  \lim_{k\to\infty} (\bar{H}(p_k,p_k;k)-\bar{H}(p_{k+1},p_k;k))=0.  
\end{equation*}
Since $p_{k+1} = s^*(p_k;k)$ is a minimizer of $\bar{H}(\cdot,p_k;k)$, from \eqref{eq3.9}, for any $k\in\N$, we have 
\begin{equation*}
    0\leq \rho(p_{k+1}-p_k)\leq \bar{H}(p_k,p_k;k)-\bar{H}(p_{k+1},p_k;k)
\end{equation*}
and therefore
\begin{equation}
\label{eq3.10}
\lim_{k\to\infty}\rho(p_{k+1}-p_k) = 0.
\end{equation}
Since $p_k\in\domain^N $ for all $k\in\N$ and $\domain^N$ is compact, the sequence $\{p_{k+1}-p_k\}$ is bounded. Since $\rho$ is continuous and positive definite, we have
\begin{equation}
\label{pcon}
\lim_{k\to\infty}(p_{k+1}-p_k) = \lim_{k\to\infty}(s^*(p_{k};k)-p_k)) =  0.     
\end{equation}
Since ${p_k}$ is a sequence on a compact set $\domain^N$, it has at least one accumulation point. Let $p^*$ be such an accumulation point; then there exists a subsequence $p_{k_m}$ converging to $p^*$. From \eqref{pcon} we get 
\begin{equation*}
   \lim_{k_j\lra\infty} \norm{s^*(p_{k_j};k_j)-p_{k_j})} = 0.
\end{equation*}
Now, to show 
\begin{equation*}
    \lim_{k\lra\infty}s^*(p^*;k) = p^*,
\end{equation*}
consider (sub)sequence $p_{k_m}$. From the triangular inequality, we have 
\begin{multline*}
\norm{s^*(p^*;k_m)-p^*}\leq \norm{s^*(p^*;k_m)-s^*(p_{k_m};k_m)}\\+ \norm{s^*(p_{k_m};{k_m})-p_{k_m}} +\norm{p_{k_m}-p^*}. 
\end{multline*}
Since $p^*$ is an accumulation point and $\mathcal{S}$ is equicontinuous at $p^*$, for any given $\epsilon$ there exists a $k_1'$, such that for all $k_m>k_1'$,  $$\norm{s^*(p^*;k_m)-s^*(p_k;k_m)}\leq \epsilon/3,$$ similarly there exists a $k_2'$, such that for all $k_m>k_2$, 
$$\norm{s^*(p^*;k_m)-s^*(p_{k_m};k_m)}\leq \epsilon/3,$$ and a $k_3'>0$, with 
$$\norm{s^*(p^*;k_m)-s^*(p_{k_m};k_m)}\leq \epsilon/3,$$ 
for all $k_m>k_3'$, and consequently we have 
\begin{equation*}
    \norm{s^*(p^*;k_m)-p^*}\leq \epsilon~\forall k_m\geq k',
\end{equation*}
where $k' = \max\{k_1',k_2',k_3'\}$, and equivalently we have
\begin{equation}
\lim_{k_m\lra\infty} s^*(p^*;k_m) = p^*.   
\end{equation}
In addition, for each $k_m\in\N$, $s^*(p_{k_m};k_m)$ is a minimizer of $\bar{H}(\cdot,p_{k_m},k_m)$ and is in $\intr{\domain}$ by assumption, it satisfies first order optimality conditions
\begin{equation*}
    \pdv{\bar{H}}{s}(s^*(p_{k_m};k),p_k,k) = 0,
\end{equation*}
and consequently 
\begin{multline*}
    \lim_{k_m\lra\infty} \pdv{\bar H}{s}(s^*(p_{k_m};k_m),p_{k_m};k_m)\\=\lim_{k_m\lra\infty}\pdv{H'}{s}(s^*(p_{k_m};k_m),p_{k_m}) = 0.
\end{multline*}
Since $\pdv{\bar H}{s}$ is continuous about $(p^*,p^*)\in\domain^N\times\domain^N$, we get 
\begin{equation*}
   \pdv{H'}{s}(p^*,p^*) = \pdv{H}{p}(p^*) =0
\end{equation*}
and therefore $p^*\in H^{-1}_p(0)$.

All that remains to show is that if $\mathcal{P}$ is finite, then the sequence $\{p_k\}$ is convergent.
Suppose $\mathcal{P} = \{p_1^*,\ldots,p_l^*\}$ is finite, then there exists \blue{a} $\delta>0$, such that 
\begin{equation*}
\norm{p_i^*-p_j^*}>\delta~\forall i\neq j \in[l].
\end{equation*}
Furthermore, for any given $0<\epsilon<\delta/3$, there exists a $K_1$ such that 
\begin{equation*}
    p_k\in\bigsqcup_{i\in[l]}\mathbf{B}(p_i^*,\epsilon),~\forall k>K_1,
\end{equation*}
where $\mathbf{B}(p_i^*,\epsilon)=\{s\in\domain^N\mid \norm{s-p_i^*}\leq \epsilon\}$ is the $\epsilon$ ball around limit point $p^*_i$ and is disjoint from $\mathbf{B}(p_j^*,\epsilon)$ for all $j\neq i$.

Now, from \eqref{pcon}, we have $\lim_{k\lra\infty}\norm{p_{k+1}-p_k} = 0$, therefore for each $0<\epsilon<\delta/3$ there exists a $K_2$ such that 
\begin{equation*}
    \norm{p_k-p_{k+1}}\leq \epsilon~\forall k>K_2
\end{equation*}
Now consider a $k> \max\{K_1,K_2\}$, consequently there exists a $j\in[l]$, such that 
\begin{equation*}
    \norm{p_k-p_j^*}\leq \epsilon, 
\end{equation*}
and 
\begin{equation*}
    \norm{p_k-p_{k+1}}\leq \epsilon .
\end{equation*}
For any $i\in[l], i\neq j$, one has  
\begin{align*}
\norm{p_{k+1}-p_i^*}&\geq \left\lvert\norm{p_i^*-p_j^*}-\norm{p_{k+1}-p_{k}}-\norm{p_{k}-p_j^*}\right\lvert\\
&\geq \delta-\epsilon-\epsilon >=\epsilon,
\end{align*}
but 
\begin{equation*}
    p_{k+1}\in\bigsqcup_{r\in[l]}\mathbf{B}(p_r^*,\epsilon),
\end{equation*}
and consequently 
\begin{equation*}
    \norm{p_{k+1}-p_j^*}\leq \epsilon. 
\end{equation*}
Therefore, once a sequence enters the $\epsilon<\delta/3$ radius neighborhood of a limit point $p^*$, then it cannot exit it.  Hence, for sufficiently large $k>\max\{K_1, K_2\}$, the sequence remains arbitrarily close to a given limit point $p_j^*$, and since $\epsilon$ can be chosen arbitrarily small, $p_k$ converges to a fixed point $p^*_j\in \mathcal{P}$. Dropping the subscript $j$, we show that $\{p_k\}$ converges to $p^*$, and from the convergence of subsequence we have 
\vspace{0.5pt}
\begin{equation*}
    p^* = \lim_{k\lra\infty}s^*(p^*;k),
\end{equation*}
\vspace{0.5pt}
and
\begin{equation*}
   \pdv{H'}{s}(p^*,p^*) = \pdv{H}{p}(p^*) =0,
\end{equation*}
and therefore $p^*\in H^{-1}_p(0)$.

Finally, if $H^{-1}_p(0)$ is finite and hence consists of isolated points, and if every point is a local minimizer of $H$, then $p^*$ is a local solution of Problem \ref{gcov_tiv}.
\end{proof}

\begin{rmk}
Algorithm \ref{alg-dis-gpr} can be implemented in a discrete asynchronous manner, i.e., at a given $k$, the agents (sensing units) first compute their Voronoi partitions or assign corresponding values to the ranking functions and then locally optimize $\bar H$ and drive agents to $s^*$ using a simple gradient descent or accelerated gradient descent-based algorithm. This step is done in continuous time; once all agents reach (or are in proximity of) $s^*(p_k)$, the agents recompute the Voronoi Partitions, and the routine is updated repeatedly until a stable configuration is achieved.    
\end{rmk}

\section{Time Varying Coverage Control}
\label{sec_time_var}
In the previous section, we considered the generalized coverage problem in the time-invariant setting, where the information density function $\inform$ is time-independent. In many practical applications, however, the information density varies with time. For example, consider a team of remote sensors monitoring an offshore oil spill, where the spatial distribution of the spill evolves dynamically over time. Similarly, in a disaster-response scenario, the probability of finding survivors may vary with time as the situation evolves. In such applications, the agents must continuously update their positions to track the evolving information density and maintain effective coverage over time.

Let $\domain$ be a closed and bounded region as before. Let $\inform:\domain^{N}\times\Rpos\lra\Rpos$, mapping $$\domain\times\Rpos\ni(q,t)\mapsto \inform(q,t)\in \Rpos,$$ be a time-varying density function. We put the following assumptions on $\inform$
\begin{assumption}
\label{ass3}
Let $\inform:\domain\times\Rpos\lra\Rpos$ be such that it satisfies the following:
\begin{enumerate}[label=\textup{(A.\roman*)},leftmargin=*, widest=b, align=left]
    \item For each $t\in\Rpos$, and $q\in\domain$, $\inform(q,t)\leq\Phi_0$, for some $0<\Phi_0<\infty$.
    \label{a1}
    \item For each $q\in\domain$, $\inform(q,\cdot)$ is continuously differentiable and $\norm{\pdv{\inform}{t}(q,t)}$ is upper bounded for all $q\in\domain$ and $t\in\Rpos$, i.e., the information density cannot change arbitrarily fast for any point $q\in\domain$. 
        \label{a2}
\end{enumerate}
\end{assumption}
For a given agent configuration $p\in\domain^N$, the effective coverage at time $t$ is defined by
\begin{equation}
\label{eq4.1}
    H(p,t) =\sum_{\multi{i}\in\edgeset}\int_{V_\multi{i}(p)}f_\multi{i}(p,q)\inform(q,t)\d q,
\end{equation}
where $\edgeset$ is the set of the sensing units, $f_\multi{i}$ is the sensing performance of the $\multi{i}^\text{th}$ unit and $V_\multi{i}(p)$ is the associated Voronoi partition as defined in Definition \ref{gpr}. Correspondingly, using the ranking function, the time varying coverage is defined as
\begin{equation}
\label{4.2}
\hat{H}(p,t) =  \sum_{\multi{i}\in\edgeset}\int_{\domain}h(R_\multi{i}(p,q),t)f_\multi{i}(p,q)\inform(q,t)\d q,
\end{equation}
where $(x,t)\mapsto h(x,t) = \exp\left(-x/\lambda(t)\right)$, with $\lambda$ be a continuously monotonically decreasing function with $\lim_{t\lra\infty} \lambda(t) = 0$, with $\pdv{\lambda}{t}$, $\pdv[2]{\lambda}{t}$ bounded.  One can immediately see that 
\begin{equation}
\label{heq}
\lim_{t\lra\infty}\left(\sup\left\{|\hat H(p,t)-H(p,t)|\mid p\in\domain^N\right\}\right) = 0,    
\end{equation}
and
\begin{equation}
\label{hpeq}
\lim_{t\lra\infty}\left(\sup\left\{\norm{\pdv{\hat H}{p} (p,t)-\pdv{H}{p}(p,t)}\mid p\in\domain^N\right\}\right) = 0,    
\end{equation}
and for a bounded $\pdv{\inform}{t}$, 
\begin{equation}
\label{hteq}
\lim_{t\lra\infty}\left(\sup\left\{\left\lvert{\pdv{\hat H}{t} (p,t)-\pdv{H}{t}(p,t)}\right\lvert\mid p\in\domain^N\right\}\right) = 0.    
\end{equation}
Unlike the time-invariant scenario, the control law given by \eqref{u_tiv} no longer guarantees optimal coverage. For each $t$, let $p^*(t)$ be a local minimizer of $\hat{H}(\cdot,t)$ and define 
\begin{equation}
\label{timevarying_diff}
\tilde H(p,t) \coloneqq \hat H(p,t) - \hat H(p^*,t),   
\end{equation}
in a local neighborhood of $p^*(t)$. Since $p^*(t)$ is a local minimizer of $\hat H$, there exists a local neighborhood $\mathcal{O}_t$ containing $p^*(t)$, such that for all $p\in\mathcal{O}_t$, $\hat H(p,t)\geq\hat H(p^*,t)$ and therefore $\tilde H(p,t)\geq0$ for all $p\in\mathcal{O}_t$, and $\tilde H(p^*,t) =0$ for all $t$. Problem \ref{gcov_tv_vor} is then equivalent to finding a control $u$ that drives $\tilde H$ to $0$. From \eqref{timevarying_diff}, we have 
\begin{equation}
\begin{split}
\dot{\tilde H} = \sum_{i\in\vertset}\pdv{\hat H}{p_i}(p,t)u_i+\pdv{\hat H}{t}(p,t)-\pdv{\hat H}{t}(p^*,t)    
\end{split}
\end{equation}
Substituting for $u_i$ from \eqref{gcov_rf_ctrl}, we can see that 
\begin{equation*}
\dot{\tilde H} = -\sum_{i\in\vertset}\gamma_i\left(\pdv{\hat H}{p_i}\right)^2 + \pdv{\hat H}{t}(p,t)-\pdv{\hat H}{t}(p^*,t),   
\end{equation*}
 and for $$\pdv{\hat H}{t}(p,t)-\pdv{\hat H}{t}(p^*,t)>\sum_{i\in\vertset}\gamma_i\left(\pdv{\hat H}{p_i}\right)^2$$ 
one has $$\dot{\tilde{H}}>0,$$ and therefore $\dot{\tilde{H}}$ is sign indefinite. Hence $u$ as given by \eqref{gcov_rf_ctrl} does not necessarily drive $p$ to $p^*$.

In \cite{lin2025disentangled}, the authors utilize a control barrier function-based method to achieve optimal single-order coverage under a time-varying density function. We now extend these results for generalized multi-level coverage problems. Consider the Generalized Coverage Problem (Problem \ref{gcov_tv_vor}). Let  $\hat H(p,t)$ be as defined in \eqref{4.2} and for each $(p,t)\in\domain^N\times\Rpos$ define a map $s\mapsto\bar{H}(s;p,t)$, defined as
\begin{equation}
\label{4.6}
\bar{H}(s;p,t)=\sum_{\multi{i}\in\edgeset}\int_{\domain}h(R_\multi{i}(p,q),t)f_\multi{i}(s,q)\inform(q,t)\d q,
\end{equation}
and define
\begin{equation}
\label{eq4.9}
 s^*(p,t)= \arg\min\{\bar{H}(s;p,t)\mid s\in\domain^{N}\}.   
\end{equation}
Then the following Lemma holds:
\begin{lem}
\label{lem4.1}
Consider the time-varying coverage control Problem \ref{gcov_tv_vor}, along with Assumptions \ref{ass1}, \ref{ass2} and \ref{ass3}. Let $\hat{H}$ be as in \eqref{4.2} and $\bar{H}$ as in \eqref{4.6}. Then 
\begin{enumerate}[label=\ref{lem4.1}.\textup{(\roman*)},leftmargin=*, widest=b, align=left]
    \item For each $(p,t)\in\domain^{N}\times\Rpos$, $\bar{H}(\cdot;p,t)$ is strictly convex\footnote{One must note, although not explicitly written, for $f_\multi{i}$ we assume strict convexity over variables $p_{i_1},\dots,p_{i_k},q$, where $\multi{i} = (i_1,\ldots,i_k)$, in addition we assume for every $i\in[N]$ there exists a  $\multi{j}$ of the form $\multi{j} = (\ldots,i,\ldots).$}.
    \label{lem4.1.1}
    \item For any given $t$, let $p^*(t)\in\intr{\domain^N}$ be a critical point of $\hat H$ i.e., $\pdv{\hat H}{p}(p^*(t),t) =0$, then $p^*(t)$ satisfies 
    \begin{equation*}
    s^*(p^*(t),t) = p^*(t),    
    \end{equation*}
    where $s^*(p,t)$ is defined by \eqref{eq4.9}.
    \label{lem4.1.2}
    \item Moreover, if for each $t$, $\hat{H}(\cdot,t)$ is locally convex around every stationary point, then every fixed point of $s^*(\cdot,t)$ is a local minimizer of $\hat{H}(\cdot,t)$.
    \label{lem4.1.3}
\end{enumerate}
\end{lem}
\begin{proof}
To show \ref{lem4.1.1}, consider $r,s\in\domain$ and an $\alpha\in[0,1]$. Then, for a given fixed $t>0$ and $p\in\domain^{N}$ we have
\begin{equation*}
\bar{H}(\alpha r+(1-\alpha)s;p,t)
=\sum_{\multi{i}\in\edgeset}\int h\cdot f_\multi{i}(\alpha r+(1-\alpha)s,q)\cdot \inform\d q,
\end{equation*}
where we have omitted $p,q,t$ in expression of $h$ and $\inform$ on the right hand side for brevity. From strict convexity of $f$ we have 
\begin{equation*}
f_\multi{i}(\alpha r+(1-\alpha)s,q)< \alpha f_\multi{i}(r,q)+(1-\alpha)f_\multi{i}(s,q),    
\end{equation*}
which, on substituting in the above expressions, gives
\begin{equation*}
\begin{split}
&\bar{H}((\alpha r+(1-\alpha)s);p,t) \\
&= \sum_{\multi{i}\in\edgeset}\int h\cdot f_\multi{i}(\alpha r+(1-\alpha)s,q)\cdot \inform\d q,\\
&< \sum_{\multi{i}\in\edgeset}\int h\cdot (\alpha f_\multi{i}(r,q)+(1-\alpha)f_\multi{i}(s,q))\cdot \inform\d q,\\
&= \alpha\sum_{i\in\edgeset}\int h.f_\multi{i}(r,q)\inform\d q + (1-\alpha)\sum_{i\in\edgeset}\int h.f_\multi{i}(s,q)\inform\d q\\
&=\alpha \bar H(r;p,t)+(1-\alpha)\bar{H}(s;p,t)
\end{split}
\end{equation*}
where the strict inequality utilizes the fact $\int_\domain\inform(q)\d q>0$ and for any fixed $p\in\domain^N$, for each $\multi{i}\in\edgeset$, $f_\multi{i}(p,q)>0$ for almost all $q$.

\noindent Now for \ref{lem4.1.2}, for any $p\in\domain^{N}$, $t\geq0$ we have 
\begin{equation}
 \bar{H}(p;p,t) = \hat{H}(p,t) \text{ and } \pdv{\bar H}{s}(p;p,t) = \pdv{\hat H}{p}(p,t)  .
\end{equation}
Since $p^*(t)$ is a critical point of $\hat H(\cdot,t)$, therefore
\begin{equation*}
\pdv{\hat H}{p}(p^*,t) = 0 \implies \pdv{\bar H}{s}(p^*;p^*,t) = 0.
\end{equation*}
From strict convexity of $\bar H(\cdot;p^*,t)$, $p^*$ is a unique minimizer of $\bar H(\cdot;p^*,t)$ and therefore we have 
\begin{equation*}
    s^*(p^*(t),t) = p^*(t). 
\end{equation*}
Furthermore, for a given $t$ consider $p'(t)\in\intr{\domain^{N}}$ such that $s^*(p'(t),t)=p'(t)$, then $p'(t)$ is a local minimizer of $\bar{H}(\cdot;p'(t),t)$ and hence 
\begin{equation*}
    \pdv{\bar H}{s}(p';p'(t),t) =0 =\pdv{\hat H}{p}(p',t).
\end{equation*}
Therefore, $p'(t)$ is a stationary point of $\bar{H}(\cdot,t)$. Consequently, from properties of local convexity, \ref{lem4.1.3} follows straightforwardly. 
\end{proof}
\begin{rmk}
In Lemma \ref{lem4.1} we have restricted ourselves to scenarios where $s^*(p,t)\in\intr{\domain^N}$; however, similar conclusions may be suitably extended to scenarios with $s^*(p,t)\in\bnd{\domain^N}$ by replacing the first-order optimality conditions. For simplicity, we do not consider such a case here.   
\end{rmk}
For any given $t>0$, let 
\begin{equation*}
 \hat{H}_{p}^{-1}(0;t) = \left\{p\in\domain\mid \pdv{\hat H}{p}(p,t) = 0\right\}
\end{equation*}
be the set of critical points of $\hat H(\cdot,t)$ at time $t$. Then under the additional assumption that for each $t\in\Rpos$, $\hat{H}(\cdot;t)$ is locally convex around $\hat{H}^{-1}_p(0;t)$, Lemma \ref{lem4.1} implies that finding a trajectory $p^*(t)$ that solves Problem \ref{gcov_tv_vor} is equivalent to driving $p(t)$ to a fixed point of the map $s^*(p,t)$ as $t\to\infty$.

\noindent To this end, define
\begin{equation}
\label{tvcbf}
J(p,t) = \sum_{i=1}^{N}\norm{p_i-s_i^*(p,t)}^2,
\end{equation}
where $p=(p_1,\ldots,p_N)\in\domain^N$ and $$s^*(p,t)=(s_1^*(p,t),\ldots,s_N^*(p,t))\in\domain^N$$ denote the component-wise representations of $p$ and $s^*(p,t)$, respectively. Thus, $J(p,t)$ measures the deviation of the agent configuration $p$ from the fixed point of $s^*(p,t)$.

Using Lemma \ref{lem4.1}, any solution $p(t)$ of \ref{gcov_tv_vor} lying in the $\intr{\domain^N}$ satisfies $J(p(t),t) =0$. We now focus our attention on finding control laws that ensure $J(p(t),t)\lra 0$ as $t\lra\infty$.

\subsection{Time Varying Control Barrier Function}

\begin{defn}[Time Varying Control Barrier Function]
Let $h:\R[n]\times\Rpos\lra\R$ be a continuously differentiable map. Consider a dynamical system \begin{equation}
\label{cts}
    \dot{x}=f(x)+g(x)u,
\end{equation}
with $f$ and $g$ Lipschitz continuous. Consider a time-varying set 
$$S(t)\coloneqq \{x\in\R[n]\mid h(x,t)\geq0\}.$$
Then $h$ is a Time-Varying Zeroing Control Barrier Function (TVZCBF) if there exists an extended class $\kappa$ function\footnote{A function $\alpha:\R\lra\R$ is an extended class $\kappa$ function, if (i) $\alpha(0) =0$, (ii) $\alpha$ is strictly increasing, and (iii) $\lim_{x\lra\pm\infty}\alpha(x) = \pm\infty.$} such that for all $x\in\R[n]$, and $t\in\R_+$ \begin{equation}
\label{eq4.6}
    \supr{\pdv{h}{t}+\dot{h}(x,t;u)+\alpha(h(x,t))}{u\in\mathcal{U}}\geq 0
\end{equation} 
where $\dot{h}(x,t;u) = L_fh(x,t)+L_gh(x,t)u$.
\end{defn}
\begin{thm}[Time Varying Set Stability  \cite{lin2025disentangled}]
\label{thm4.2}
If $h$ is a TVZCBF for \eqref{cts}, then for any control input $u$ satisfying \eqref{eq4.6}, it ensures that for any $x(0)\notin S(0)$, the trajectories asymptotically converge to $S(t)$ in the sense of Lemma III.2 from \cite{lin2025disentangled}.
\end{thm}

\begin{thm}[Time Varying Optimal Coverage]
Consider the Generalized Coverage Problem (Problem \ref{gcov_tv_vor}), with Assumptions \ref{ass1}, \ref{ass2} and \ref{ass3} in place. Let $H$, $\hat{H}$ and $\bar{H}$ be as given by \eqref{eq4.1}, \eqref{4.2} and \eqref{4.6} respectively, and $(p,t) \mapsto s^*(p,t)$ be as in \eqref{eq4.9} and $J(p,t)$ be as in \eqref{tvcbf}. Consider a control input $u\coloneqq (u_1,\ldots,u_N)$, with $u_i\in\R[d]$ for each $i\in [N]$, such that for each $t$ 
\begin{multline}
    \label{eq4.10}
u(t) \in\Big\{
 u =(u_1,\ldots,u_N)\in\R[d\times N]\mid\\
 \pdv{J}{t}+\sum_{i\in[N]}\pdv{J}{p_i}^\top u_i\leq -\alpha(J)\Big\}    
\end{multline}
for some extended class $\kappa$ function $\alpha$ and let $t\mapsto p(t)$ be the trajectories of \eqref{kinmod} under control input \eqref{eq4.10} from an initial configuration $p(0)\in\domain^{N}$. Suppose  for each $t$, $(p,t)\mapsto s^*(p,t)$ is continuous at  $(p(t),t)$, and $t\mapsto s^*(p(t),t)$ is regular enough such that $\pdv{J}{t},\pdv{J}{p}$ are well defined, then we have 
\begin{equation*}
    \lim_{t\lra \infty} \norm{s^*(p(t),t)-p(t)} =0.
\end{equation*}
In addition, if for each $\multi{i},\multi{j}\in\edgeset$, $f_{\multi{i}}, f_{\multi{j}}$ are such that, for any given $\epsilon>0$, there exist a $\delta>0$ such that 
\begin{equation*}
  \supr{\norm{\pdv{f_\multi{i}}{p}(p,q)-\pdv{f_\multi{i}}{p}(s,q)}}{q\in\domain}\leq\epsilon,  
\end{equation*}
for all $p,s\in\domain^N$ satisfying $\norm{p-s}\leq\delta$, then we have 
\begin{equation*}
\lim_{t\lra\infty}\pdv{\hat H}{p}(p(t),t) = 0.  
\end{equation*}
Moreover, if $\pdv{H}{p}$ is continuous along the trajectory $p(t)$, then we also have
\begin{equation*}
\lim_{t\lra\infty}\pdv{H}{p}(p(t),t) = \lim_{t\lra\infty}\pdv{\hat H}{p}(p(t),t) = 0.      
\end{equation*}
\label{thm4.3}
\end{thm}
\begin{proof}
Consider $h(p,t) = - J(p,t)$, where 
\begin{equation*}
    J(p,t) = \sum_{i\in[N]}\norm{p_i-s_i^*(p,t)}^2.
\end{equation*}
Setting $f(x) = 0$ and $g(x) = \eye{d}$, we have  
\begin{equation*}
\begin{split}
\pdv{h}{t} +L_fh(p,t)+&L_g(p,t)u = \pdv{h}{t} + \sum_{i\in[N]}\pdv{h}{p_i}^\top u_i\\
& = -\left(\pdv{J}{t}+\sum_{i\in[N]}\pdv{J}{p_i}^\top u_i\right),
\end{split}    
\end{equation*}
and consequently for $u$ given by \eqref{eq4.10}, we have
\begin{equation*}
\pdv{h}{t} +L_fh(p,t)+L_g(p,t)u \geq \alpha(J) = \alpha(-h),    
\end{equation*}
and  
\begin{equation*}
\pdv{h}{t} +L_fh(p,t)+L_g(p,t)u -\alpha(-h)\geq 0.
\end{equation*}
Setting $-\alpha(-h) = \alpha'(h)$, we have 
\begin{equation*}
\pdv{h}{t} +L_fh(p,t)+L_g(p,t)u +\alpha'(h)\geq 0    
\end{equation*}
and using Theorem \ref{thm4.2}, 
$$\lim_{t\lra\infty}h(t) = 0.$$ 
Since $h(p,t) = -\sum_{i\in[N]}\norm{p_i(t)-s_i^*(p,t)}^2,$ it is easy to see that
\begin{equation*}
    \lim_{t\lra\infty}\norm{p(t)-s^*(p(t),t)} = 0.
\end{equation*}
From the definition of $\bar H$ and $\hat{H}$, for any $(s,p,t)\in\domain^N\times\domain^N\times\Rpos$ we have
\begin{equation*}
\begin{split}
&\norm{\pdv{\bar H}{s}(s,p,t)-\pdv{\hat H}{p}(p,t)}\\
=&\norm{\sum_{\multi{i}}\int_\domain h(R_\multi{i}(p,q),t)\left(\pdv{f_\multi{i}}{p}(s,q)-\pdv{f_\multi{i}}{p}(p,q)\right)\inform(q)\d q}\\
\leq &\mu(\domain)|\edgeset|\inform_0\supr{\norm{\pdv{f_\multi{i}}{p}(s,q)-\pdv{f_\multi{i}}{p}(p,q)}}{q\in\domain},
\end{split}
\end{equation*}
where $\inform_0= \supr{\inform(q)}{q\in\domain}>0$. Since $\norm{s^*(p(t),t)-p(t)}\lra 0$, for any given $\delta>0$, there exist a $t_\delta$, such that for all $t>t_\delta$, $\norm{s^*(p(t),t)-p(t)}\leq \delta$. For a given $\epsilon^*>0$, choose $\epsilon = \epsilon^*/(\mu(\domain)|\edgeset|\inform_0)$ and therefore there exists a $\delta_\epsilon>0$ such that for all $\norm{s^*(p,t)-p}<\delta(\epsilon)$, and there exists a $t_{\delta(\epsilon)}$ such that for all $t>t_{\delta(\epsilon)}$
\begin{equation*}
  \norm{\pdv{\bar H}{s}(s^*(p(t),t),p(t),t)-\pdv{\hat H}{p}(p,t)}\leq \epsilon^*.  
\end{equation*}
Since $\epsilon^*$ is chosen arbitrarily, we have  
$$\norm{\pdv{\bar H}{s}(s^*(p(t),t),p(t),t)-\pdv{\hat H}{p}(p,t)}\lra 0.$$ 
Moreover, $s^*(p,t)$ is a local minimizer of $\bar{H}(\cdot,p(t),t)$ and lies in $\intr{\domain}$, we have $$\pdv{\bar{H}}{s}(s^*(p(t),t),p(t),t) = 0,$$ therefore
\begin{equation*}
    \lim_{t\lra\infty}\norm{\pdv{\hat H}{p}(p,t)} = 0.
\end{equation*}
Finally, since $\pdv{\hat H}{p}$ converges uniformly to $\pdv{H}{p}$, if for each $t$, $\pdv{H}{p}$ is continuous around $p(t)$, we have 
\begin{equation*}
\lim_{t\to \infty}\pdv{H}{p}(p(t),t) =  \lim_{t\to \infty}\pdv{\hat H}{p}(p(t),t) = 0   
\end{equation*}
which completes the proof.
\end{proof}
\begin{rmk}
Theorem \ref{thm4.3} provides a family of control laws satisfying \eqref{eq4.10}, that drive agents to configurations such that  $\lim_{t\lra\infty}\pdv{\hat H}{p}(p(t),t) = 0$. However, this does not necessarily correspond to a local solution of Problem \ref{gcov_tv_vor}. One needs additional assumptions such as local convexity around each point in $\hat H^{-1}_p(0;t)$ for each time $t$ to ensure convergence to local minima.
\end{rmk}

The control algorithm given by \eqref{eq4.10} is centralized in nature and can not be implemented in a distributed manner. This challenge is addressed in \cite{lin2025disentangled}, where the author provides a distributed control law based on control barrier functions. One can use a similar argument to come up with the following modified control laws for distributed/decentralized implementation for the time-varying coverage Problem \ref{gcov_tv_vor}.
\begin{thm}
\label{thm_tvcbf_dist}
Consider the Generalized Coverage Problem (Problem \ref{gcov_tv_vor}) with Assumptions \ref{ass1}, \ref{ass2} and \ref{ass3} in place. Suppose the conditions of Theorem \ref{thm4.3} hold. Let $u = (u_1,\ldots,u_N)$ be a control input such that for each $t$, for each $j\in[N]$
\begin{equation}
    \label{tvcbf-dist}
    u_j(t) \in\arg\begin{cases}
       \minimize &\norm{y}^2,~~y\in\R[n]\\ 
    \text{subject to} & \left(\sum_{i\in[N]}(p_i-s_i)^\top\left(\pdv{p_i}{p_j}-\pdv{s_i}{p_j}\right)\right)y\\&-(p_j-s_j)^\top\pdv{s_j}{t}\leq -\frac{1}{2}\alpha(\norm{p_j-s_j}^2).  
    \end{cases}
\end{equation}
Let $t\mapsto p(t)$ be the trajectories of \eqref{kinmod} under $u$, from an initial configuration $p(0)\in\domain^N$, then we have 
\begin{equation*}
    \lim_{t\lra\infty}\norm{s^*(p(t),t)-p(t)} = 0,
\end{equation*}
and 
\begin{equation*}
    \lim_{t\lra\infty}\norm{\pdv{H}{p}(p(t),t)} = 0.
\end{equation*}
Further, if for each $j\in[N]$, agent $j$ can compute $s^*_j$ from locally available information, i.e., $p_k$ and $s_k$ and their derivatives of the connected neighbors, then \eqref{tvcbf-dist} can be implemented in a distributed manner.
\end{thm}

\begin{proof}
Since regularity assumptions on $H$, $\hat{H}$, $s^*$, and $p(t)$ are carried over from Theorem \ref{thm4.3}, we only need to show that under the control input given by \eqref{tvcbf-dist}, $\lim_{t\lra\infty}J(p,t) =0$. In this direction, for each $i\in[N]$, define
\begin{equation*}
    J_i(p,t) = \norm{p_i-s_i^*(p,t)}^2,
\end{equation*}
then for each $j\in[N]$, we have 
\begin{equation*}
 \pdv{J_i}{p_j}  =  2(p_i-s_i^*(p,t))^\top \left(\pdv{p_i}{p_j}-\pdv{s_i}{p_j}\right),
\end{equation*}
and 
\begin{equation*}
 \pdv{J_j}{t}  =  -2(p_j-s_j^*(p,t))^\top\pdv{s_j}{t}.
\end{equation*}
Consequently, we have 
\begin{align*}
&\odv{J}{t} = \sum_{j\in[N]}\pdv{J}{p_j}u_j+\pdv{J}{t}\\
&= \sum_{j\in[N]}\left(\sum_{i\in[N]}\pdv{J_i}{p_j}\right)u_j + \sum_{j\in[N]}\pdv{J_j}{t}\\
& = \sum_{j\in[N]}\left(\left(\sum_{i\in[N]}\pdv{J_i}{p_j}\right)u_j+\pdv{J_j}{t}\right).
\end{align*}
Substituting for $\pdv{J_i}{p_j}$ and $\pdv{J_j}{t}$ we get
\begin{equation*}
\odv{J}{t} = 2\sum_{j\in[N]}\pmat{\left(\sum_{i\in[N]}(p_i-s_i)^\top(\pdv{p_i}{p_j}-\pdv{s_i}{p_j})\right)u_j \\ -(p_j-s_j)^\top\pdv{s_j}{t}}, 
\end{equation*}
and for control input $u$, given by \eqref{tvcbf-dist}, for each $j\in[N]$, we have
\begin{multline*}
    \left(\sum_{i\in[N]}(p_i-s_i)^\top\left(\pdv{p_i}{p_j}-\pdv{s_i}{p_j}\right)\right)u_j -(p_j-s_j)^\top\pdv{s_j}{t}\\\leq -\frac{1}{2}\alpha(\norm{p_j-s_j}^2). 
\end{multline*}
Consequently we have 
\begin{align*}
    \odv{J}{t}(p,t)&\leq - \sum_{j\in[N]}\alpha(\norm{p_j-s_j}^2)\\
    &\leq -\alpha'(\sum_{j\in[N]}\norm{p_j-s_j}^2) = -\alpha'(J(p,t)),
\end{align*}
where $\alpha'$ is a extended class $\kappa$ function and consequently, using Theorem \ref{thm4.3}, we have 
\begin{equation*}
    \lim_{t\lra\infty} J(p,t) = 0
\end{equation*}
and $\lim_{t\lra\infty}\norm{s^*(p,t)-p(t)} = 0$. An analysis similar to that of Theorem \ref{thm4.3} gives the remaining assertion 
\begin{equation*}
\lim_{t\lra\infty}\norm{\pdv{H}{p}(p(t),t)} = \lim_{t\lra\infty}\norm{\pdv{\hat H}{p}(p(t),t)} = 0     
\end{equation*}
completing the proof.
\end{proof}
\begin{rmk}
Theorem \ref{thm4.3} and \ref{thm_tvcbf_dist} utilize $s^*$, i.e., the optimizer of $\bar H(\cdot,p,t)$ and its derivatives to drive trajectories of \eqref{kinmod} such that $\pdv{H}{p}(p(t),t)\lra 0$. While $s^*$ is the unique minimizer of $\bar{H}$, a strictly convex function, and hence can be obtained by any convex solver, \blue{one must estimate these derivatives numerically or derive closed-form expressions}. If such an expression is unavailable, one can utilize $\pdv{\hat H}{p}$ instead, and implement the following version of Theorem \ref{thm_tvcbf_dist}, to ensure $\pdv{H}{p}(p(t),t)\lra 0$ as $t\lra\infty$.
\end{rmk}
\begin{thm}
\label{thm_tvcbf_deriv}
Consider the Generalized Coverage Problem (Problem \ref{gcov_tv_vor}) with Assumptions \ref{ass1}, \ref{ass2}, and \ref{ass3} in place. Let $H$,  and $\hat{H}$ be as in \eqref{eq4.1} and \eqref{4.2} respectively. Consider a control input $u \coloneqq (u_1,\ldots,u_N)$, with $u_j\in\R[d]$ for each $j\in[N]$, given by 
\begin{equation}
\label{tvcbf-deriv_dist}
    u_j \in\arg\begin{cases}
       \minimize &\norm{y}^2, ~y\in\R[d]\\  
    \text{subject to} & \left(\sum_{i\in[N]}\pdv{\hat H}{p_i}^\top\pdv{\hat H}{p_i,p_j}\right)y\\&+\pdv{\hat H}{p_j}^\top\pdv{\hat H}{p_j,t}\leq -\frac{1}{2}\alpha\left(\norm{\pdv{\hat{H}}{p_j}}^2\right).  
    \end{cases}    
\end{equation}
for some extended class $\kappa$ function $\alpha$. Let $t\mapsto p(t)$ denote the trajectories of \eqref{kinmod} under the control input \eqref{tvcbf-deriv_dist}, starting from an initial configuration $p(0)\in\domain^N$. Suppose for each $t$, $\pdv{\hat H}{p}(p(t),t)$ is continuously differentiable at $(p(t),t)$, and for each $t$, $\norm{\pdv[2]{\hat H}{p}},~\norm{\pdv{\hat H}{p,t}},~\norm{\pdv[2]{\hat H}{t}}$ are bounded above along trajectory $p(t)$. Then we have 
\begin{equation*}
\lim_{t\lra\infty}\pdv{H}{p}(p(t),t) = \lim_{t\lra\infty}\pdv{\hat H}{p}(p(t),t) = 0. 
\end{equation*}
\end{thm}
\begin{proof}
Define $J = \sum_{j\in[N]}\norm{\pdv{\hat H}{p_j}}^2$, then we have
\begin{align*}
 &\odv{J}{t} = \sum_{j\in[N]}\pdv{J}{p_j}\dot{p_j}+\pdv{J}{t}\\
&= 2\sum_{j\in[N]} \left(\sum_{i\in[N]}\pdv{\hat H}{p_i}^\top\pdv{\hat H}{p_i,p_j}u_j+\pdv{\hat H}{p_j}^\top\pdv{\hat H}{p_j,t}\right),  \\
&\leq -\sum_{j\in[N]}\alpha\left(\norm{\pdv{\hat H}{p_j}}^2\right)\leq - \alpha'\left(\sum_{j\in[N]}\norm{\pdv{\hat H}{p_j}}^2\right) = -\alpha'(J)
\end{align*}
for some extended class $\kappa$ function $\alpha'$ and therefore 
$-\norm{\pdv{\hat H}{p}}^2$ is a TVZCBF and thus using Theorem \ref{thm4.2}, we have
\begin{equation*}
    \lim_{t\lra\infty} J(p,t) =   \lim_{t\lra\infty} \sum_{j\in[N]}\norm{\pdv{\hat H}{p}}^2 = 0.
\end{equation*}
Since for each $t$, $\pdv{H}{p}(p,t)$, by assumption, is continuous at $(p(t),t)$ and $\pdv{\hat H}{p}$ converges uniformly to $\pdv{H}{p}$, we get 
\begin{equation*}
\lim_{t\lra\infty}\pdv{H}{p}(p(t),t) = \lim_{t\lra\infty}\pdv{\hat H}{p}(p(t),t) = 0. \end{equation*}
and hence completing the proof.
\end{proof}

\section{Quadratic Sensing over Hypergraphs}
\label{sec5}
In previous sections, we presented the generalized coverage problem for time-invariant and time-varying density functions. In this section, we specialize the generalized coverage framework to a commonly used sensing model relevant to prevalent examples. Here, we consider a quadratic sensing model, in which the sensing cost for an agent is proportional to the square of the Euclidean distance from the points being monitored. This model forms the basis of the classical coverage control problem \cite{cortes2004coverage} and has been extensively studied in both single-agent and cooperative sensing settings \cite{li2005distributed,li2024higher}. Using our generalized framework, we further extend this model by allowing sensing tasks to be completed by a group of agents collaborating. The framework is similar to that of \cite{li2024higher}; however, it allows us to consider mixed heterogeneous teams of various sizes. Furthermore, it also allows the agents to be part of multiple teams simultaneously. Naturally, \cite{cortes2004coverage} and \cite{li2024higher} can be recovered as special cases of the presented framework.

In this direction, let $\domain\subset\R[2]$ be a closed convex bounded region that is free from obstacles, and let $\inform:\domain\times\Rpos\lra\Rpos$ be the associated density function, satisfying \ref{ass3}. Consider $N$
mobile agents indexed by $[N] \coloneqq \{1,\ldots,N\}$ and let their positions be denoted by $p=(p_1,\ldots,p_N)\in\domain^{N}$. We consider the quadratic sensing model employed by \cite{cortes2004coverage} and others, which is given as follows: for each agent $i\in[N]$ with position $p_i\in\domain$, the sensing performance at a point $q\in\domain$ is described by a function
\begin{equation}
\label{sensing_cost_qf}
 \domain\times\domain\ni (p_i,q)\mapsto \psi_i(p_i,q) = \norm{p_i-q}^2.
\end{equation}
To model generalized collaborative coverage, we employ a hypergraph-based approach. Consider a hypergraph $\hygraph \coloneqq (\vertset,\edgeset)$, where the vertex set $\vertset=[N]$ represents the individual agents, and each hyperedge
\begin{equation*}
   \edgeset\ni e_k\coloneqq(i_1,\ldots,i_k), \quad i_{m}\in [N],~ m\in[K]
\end{equation*}
corresponds to a collaborative sensing unit consisting of agents $(i_1,\ldots,i_{k})$. In the sequel, we shall refer to $\hygraph$ as the sensor hypergraph. We want to make note that we are considering edges to be ordered, in the sense that a permutation of $(i_1,\ldots, i_{l_k})$ is to be treated as a different edge. Associated with every hyperedge is a nonnegative weight vector 
$$w_{k} = (w_{k1},\ldots,w_{kN})\in\Rpos[N],$$ satisfying $w_{ki}>0\iff i\in e_k$.

One can then define the sensing cost associated with the $k$th unit as 
\begin{equation}
\begin{split}
\label{eq5.2}
\domain^{N}\times\domain\ni (p,q)\mapsto &f_k(p,q)\\= &\sum_{i\in[N]}w_{ki}\norm{p_i-q}^2\in\Rspos.  
\end{split}
\end{equation}
Note that for a given $k$, $f_k$ depends on $p_i$ if and only if $i\in e_k$. For a given agent configuration $p$, the generalized Voronoi region associated with the $k$th sensing unit is given by
\begin{multline}
        V_k(p)\coloneqq\{q\in\domain\mid f_k(p,q)\leq f_{k'}(p,q)\\ \forall k'\neq k, e_{k'}\in\edgeset\}.
\end{multline}
One must note that, unlike standard Voronoi partitioning (as in \cite{cortes2004coverage}), for a given $p\in\domain$, some of the regions from $V = (V_1,\ldots, V_m)$ may very well be empty or of measure zero.

To ensure that the problem is well-defined and to eliminate redundant edges, we introduce the following definitions:
An edge $e_k$ is said to be trivial if for all agent configurations $p\in\domain^{N}$, $\mu(V_k(p)) = 0$, where $\mu$ is the Lebesgue measure \footnote{One must note that this is different from the corresponding Voronoi cell being empty for a particular agent configuration.}. Two distinct edges $e_k$ and $e_l$ are said to be duplicate if for all $p$, their corresponding Voronoi regions coincide up to a set of measure zero, i.e., $\mu(V_k(p)\Delta V_l(p) ) =0$, where $V_k(p)\Delta V_l(p) = (V_k(p)\cup V_l(p))\setminus (V_k(p)\cap V_l(p))$ is the symmetric set difference. In the sequel, we assume that all duplicate and trivial edges have been removed, and, with slight abuse of notation, we continue to refer to the resulting set of edges as $\edgeset$ and let $M\coloneqq |\edgeset|$ denote the number of nontrivial distinct edges. Under the above assumptions, the overall sensing metric  $H:\domain^N\times\Rpos\lra\Rpos$ is then given by
\begin{equation}
\begin{split}
\label{H-quad}
    H(p,t) &= \sum_{k\in[M]}\int_{V_k(p)}f_k(p,q)\inform(q,t)\d q,\\
    &=\sum_{k\in[M]}\int_{V_k(p)}\sum_{i\in[N]}w_{ki}\norm{p_i-q}^2\inform(q,t)\d q.
\end{split}
\end{equation}
Since, in large areas, Voronoi partitioning suffers from zero-information areas, one can define the ranking function: for each $k\in[M]$ define
\begin{equation}
\label{eq5.5}
    R_k(p,q) = \sum_{l\in[M]}\kappa(f_k(p,q)-f_l(p,q)),
\end{equation}
where $\kappa$ is the Heaviside function as defined in Section \ref{sec_gen_het_cov}. The modified metric is then given by 
\begin{equation}
\label{eq5.6}
    \hat{H}(p,t) = \sum_{k\in[M]}\int_{\domain}h(R_k(p,q),t)f_k(p,q)\inform(q,t)\d q
\end{equation}
with 
\begin{equation}
\label{eq5.7}
(x,t)\mapsto h(x,t) = \exp(-x/\lambda(t)),
\end{equation}
where $\lambda$ is a continuous, monotonically decreasing function, with $\pdv{\lambda}{t}$, $\pdv[2]{\lambda}{t}$ bounded and $\lim_{t\lra\infty} \lambda(t)=0$.
\subsection{Generalized Centroids}
Associated with the sensor hypergraph $\hygraph$, we define an incidence matrix $E\in\R[M\times N]$, with its $(k,i)$th entry given by 
\begin{equation}
\label{eq5.8}
    [E]_{ki} = w_{ki}~\forall~k\in[M],~i\in[N]
\end{equation}
where $M=|\edgeset|$ is the number of unique and nontrivial sensing units, and $N=|\vertset|$ is the number of agents. Furthermore, define a map $f:\domain^{N}\times\domain\lra\Rpos[N]$, mapping points $(p,q)\in \domain^{N}\times\domain$ to 
\begin{equation}
    (p,q)\mapsto f(p,q) \coloneqq (\norm{p_1-q}^2,\ldots,\norm{p_N-q}^2).
\end{equation}
In addition, define $\eta:\domain^{N}\times\domain\times\Rpos\lra\Rpos$,
\begin{multline}
      (p,q,t) \mapsto \eta(p,q;t) = (h(R_1(p,q),t),\\\ldots,h(R_M(p,q),t))\in\Rpos[M],
\end{multline}
where for each $k\in[M]$ $R_k(p,q)$ is given by \eqref{eq5.5} and $h$ is as defined in \eqref{eq5.7}. Then, $\hat H$ and $H$ can be equivalently written as
\begin{equation}
\label{eq5.11}
\hat{H}(p,t) = \int_{\domain}\eta(p,q,t)^{\top}\cdot E\cdot f(p,q)\inform(q,t)\d q,~\text{and}
\end{equation}
\begin{equation}
\label{eq5.12}
{H}(p,t) = \int_{\domain}\chi(p,q)^{\top}\cdot E\cdot f(p,q)\inform(q,t)\d q,
\end{equation}
where 
\begin{align*}
  \chi(p,q) &= \lim_{t\lra\infty}\eta(p,q;t)=(\indic{V_1(p)}(q),\ldots,\indic{V_M(p)}q)
\end{align*}
with 
\begin{equation*}
 \chi_{V_k(p)}(q) = \begin{cases}
     1, &\quad q\in V_k(p)\\
     0,&\quad\text{otherwise}.
 \end{cases}   
\end{equation*}
is the indicator function corresponding to $V_k(p)$, $k\in[M]$.

One can then define the generalized centroid and generalized mass as follows:
\begin{defn}[Generalized Centroid] Let $\domain\subset\R[2]$ and $\inform:\domain\times\Rpos\lra\Rpos$, mapping $(q,t)\mapsto\inform(q,t)$ be a time varying density function. Let $E$ be as in \eqref{eq5.8}.  For a given agent configuration $(p_1,\ldots,p_N) \eqqcolon p\in\domain^N$ define the generalized mass $m:\domain^N\times\Rpos\lra\Rpos[N]$, given by 
\begin{multline}
    (p,t)\mapsto m(p,t) \coloneqq(m_1(p,t),\ldots,m_N(p,t))
\end{multline}
    with 
\begin{equation*}
    m_i(p,t) = \int_{\domain}\inform(q,t)\left(\chi(p,q)^{\top}\cdot E\cdot \pi_i\right)\d q \in \Rpos
\end{equation*}    
where $\pi_i = (\ldots,0,1,0\ldots)\in\R[N]$ is the canonical vector with $i$th component 1 and others zero. Similarly, one can define the generalized centroid as follows: $c:\domain^N\times\Rpos\lra\R[2N] $
given by 
\begin{multline}
\label{eq5.14}
    (p,t)\mapsto c(p,t) \coloneqq(c_1(p,t),\ldots,c_N(p,t))
\end{multline}
    with for each $i\in[N]$
\begin{equation*}
    c_i(p,t) = \frac{1}{m_i}\int_{\domain}q\inform(q,t)\left(\chi(p,q)^{\top}\cdot E\cdot \pi_i\right)\d q \in \R[2]
\end{equation*}    
for all $m_i\neq 0$. If $\inform$ is time-invariant, then we may suppress the time argument and denote the mass $m(p,t)$ and centroid $c(p,t)$ by $m(p)$ and $c(p)$, respectively.
\end{defn}
In addition, for each $t>0$, we also define approximate mass and approximate centroids given by 
\begin{equation}
\label{eq5.15}
 \hat{m}(p,t) = (\hat{m}_i(p,t),\ldots,\hat{m}_N(p,t))\in\R[N],  
\end{equation}
with 
\begin{equation*}
    \hat{m}_i(p,t) = \int_{\domain}\inform(q,t)\left(\eta(p,q;t)^{\top}\cdot E\cdot \pi_i\right)\d q \in \Rpos,
\end{equation*}  
and  
\begin{equation}
\label{eq5.16}
 \hat{c}(p,t) = (\hat{c}_i(p,t),\ldots,\hat{c}_N(p,t))\in\R[2N],  
\end{equation}
with
\begin{equation*}
    \hat{c}_i(p,t) = \frac{1}{\hat{m}_i}\int_{\domain}q\inform(q,t)\left(\eta(p,q;t)^{\top}\cdot E\cdot \pi_i\right)\d q \in \R[2]
\end{equation*}
respectively.

\noindent One must note that 
\begin{equation*}
\lim_{t\lra\infty}\left(\supr{\norm{m(p,t)-\hat m(p,t)}}{p\in\domain^N}\right) = 0
\end{equation*}
\blue{and if there exist a $t^*$ and an $m_0>0$ independent of $t$ such that for all $t>t^*$, and $\hat{m}$ is such that $$\hat{m}_i(p(t),t)>m_0, ~\forall i\in[N],~\forall t>t^*,$$ then } 
\begin{equation*}
\lim_{t\lra\infty}\left(\supr{\norm{c(p,t)-\hat c(p,t)}}{p\in\domain^N}\right) = 0.
\end{equation*}
\subsection{Time Invariant Case}
We now address the generalized time-invariant coverage control under quadratic sensing over hypergraphs. Suppose $\inform$ is time-invariant, i.e., $\inform(q,t) =  \inform(q)$ for all $q\in\domain,t\in\Rpos$. Then we have the following result,
\begin{thm}
Let $\domain\subset\R[2]$ be a closed, bounded, and convex set. Let $\inform:\domain\lra\Rpos$ be a time-invariant density function and let $\hat{H}$ and $H$ be as given by \eqref{eq5.11} and \eqref{eq5.12} respectively. Consider the following control law: $(u_1,\ldots,u_N) = u:\domain^{N}\lra\R[2N]$
\begin{equation}
\label{eq5.17}
    u_i = -\gamma_i(p_i-\hat c_i) ~\forall i\in[N]
\end{equation}
with $\gamma_i>0$, and $\hat{c}_i\in\R[2]$. Let $c$ and $\hat{c}$ be as in \eqref{eq5.14} and \eqref{eq5.16} respectively.  Let $p(t)$ be the trajectory of \eqref{kinmod} under the control law $u$ \eqref{eq5.17}. Suppose the second order derivatives for $\pdv[2]{\hat H}{p}$, $\pdv{\hat H}{p,t}$, and $\pdv[2]{\hat H}{t}$ are bounded along $p(t)$ and $\lim_{t\lra\infty}\hat c(p(t),t)\in\domain$, then 
\begin{equation*}
   \lim_{t\lra\infty}\pdv{H}{p}(p(t))=  \lim_{t\lra\infty}\pdv{\hat H}{p}(p(t),t) = 0.
\end{equation*}
Furthermore, for any $p^*\in H_{p}^{-1}(0)$, the set of critical points of $H$, one has
\begin{equation*}
    p^* = c(p^*) = \lim_{t\lra\infty}\hat{c}(p^*,t),
\end{equation*}
and if $H_p^{-1}(0)$ is finite, then $p(t)$ converges in $H_p^{-1}(0)$.
 
In addition, consider a monotonically decreasing sequence $(\lambda_n\mid n\in\N,~\lambda_{n+1}<\lambda_{n}<=0)$ and satisfying $\sum_{n\in\N}\exp(-1/\lambda_n)\leq \infty$. Define a sequence $p_{n}\in\domain^{N}$ as follows
\begin{equation}
    p_{n+1} = \hat c(p_n,n)
\end{equation}
where $\hat c(p_n,n)$ is obtained by substituting $\lambda(t)=\lambda_n$ in the definition of $\hat{c}(p,t)$ in \eqref{eq5.16},
\blue{then $H(p_n)$ and $\hat{H}(p_n;n)$ converges to a limit i.e.
\begin{equation*}
    \lim_{n\lra\infty} H(p_n) = \lim_{n\lra\infty} \hat{H}(p_n;n) = H^*>0.
\end{equation*}
Furthermore, if there exist a $n^*$ and an $m_0>0$ independent of $n$, such that for all $n>n^*$, 
\begin{equation*}
    \hat{m}_{i,n} = \int_{\domain}\inform(q,t)(\eta(p_n,q;n)^\top\cdot E\cdot \pi_i)\d q >m_0
\end{equation*}
for each $i\in[N]$, where 
\begin{equation*}
\eta(p,q;n) = \left(\exp\left(-\frac{R_1(p,q)}{\lambda_n}\right),\ldots,\exp\left(-\frac{R_M(p,q)}{\lambda_n}\right)\right),    
\end{equation*}}
and $H_p^{-1}(0)$ is finite,
then the sequence $p_n$ converges in  $H_p^{-1}(0)$ and let $p^* = \lim p_n$, then 
\begin{equation*}
     \lim_{n\lra\infty}p_n \coloneqq p^* = c(p^*) = \lim_{n\lra\infty}\hat{c}(p_n,n)
\end{equation*}
Finally, if every point in $H^{-1}_p(0)$ is a local minimizer of $H$, then $p^*$ is a local solution of Problem \ref{gcov_tiv}.
\end{thm}
\begin{proof}
From \eqref{eq5.6}, we have 
\begin{equation*}
\begin{split}
    \pdv{\hat H}{p_i}(p,t)& = \sum_{k\in[M]}\int_{\domain}h(R_k(p,q),t)\pdv{f_k(p,q)}{p_i}\inform(q,t)\d q \\
    & = 2\hat{m}_i(p_i-\hat{c}_i).
\end{split}
\end{equation*}
Rewriting $u$ as, 
$$u_i = -\frac{\gamma_i}{2\hat m_i}2\hat m_i(p_i-\hat{c}_i) = -\gamma_i'(2\hat m_i(p_i-\hat c_i)),$$
with $\gamma'_i = \frac{\gamma_i}{2\hat m_i}$, we have $$u_i = -\gamma_i'\pdv{\hat H}{p_i},$$and therefore using Theorem \ref{gcov_tvar_thm}, the trajectories of \eqref{kinmod} converge in $H_p^{-1}(0)$. 

For the discrete time convergence, for each $p\in\domain^{N}$ and $t\in\Rpos$ define $s:\domain^{N}\lra\Rpos,$ mapping $s\mapsto \hat{H}(s;p,t)$ given by 
\begin{equation*}
    \bar{H}(s;p,t) = \int_{\domain}\eta(p,q,t)^{\top}\cdot E\cdot f(s,q)\inform(q,t)\d q,
\end{equation*}
and consequently we have 
\begin{equation*}
    \pdv{\bar H}{s_i} (s;p,t)= 2\hat{m}_i(p,t)(s_i-\hat{c}_i(p,t))
\end{equation*}
and 
$$\pdv{\bar H}{s_i}(\hat c(p,t);p,t) = 0~\forall i\in[N].$$
From strict convexity of $\bar{H}(\cdot;p,t)$, if $\hat c(p,t)\in\domain^{N}$, then $\hat c(p,t)$ is unique minimizer of $\bar{H}(\cdot;p,t)$. \blue{ Consequently from Algorithm \ref{alg-dis-gpr}, we have 
\begin{equation*}
    p_{n+1} = \hat{c}(p_n,n)
\end{equation*}
and from Theorem \ref{thm_discrete}, we can see that $H(p_n)$ and $\hat{H}(p_n,n)$ converges to a limit.  Further, we have 
\begin{multline*}
    \hat{H}(p_n;n)-\bar{H}(\hat{c}(p_n,n);p_n,n) =\\ \sum_{i\in[N]} \hat{m}_{i}(p_n,n)\norm{p_{i,n}-\hat c_{i}(p_n,n)}^2
\end{multline*}
where 
$$p_n \coloneqq (p_{1,n},\ldots,p_{i,n},\ldots,p_{N,n}),$$ 
$$\hat{m}(p,n)\coloneqq (\hat{m}_{1}(p_n,n),\ldots,\hat{m}_{i}(p_n,n),\ldots,\hat{m}_{N}(p_n,n))$$
and 
$$\hat{c}(p,n)\coloneqq (\hat{c}_{1}(p_n,n),\ldots,\hat{c}_{i}(p_n,n),\ldots,\hat{c}_{N}(p_n,n))$$
are expressed in component form. Since for each $n>n^*$, $m_{i,n}>m_0$ for all $i\in[N]$, and 
\begin{equation*}
    \lim_{n\lra\infty} (\hat{H}(p_n;n)-\bar{H}(p_{n+1},p_n,n)) = 0,
\end{equation*}
we have 
\begin{equation*}
    \lim_{n\lra\infty} (p_{n+1}-p_{n}) = 0.
\end{equation*}
Following a procedure similar to that of Theorem \ref{thm_discrete}, we can show that if $$H_p^{-1}(0)= \{p\in\domain^N\mid \pdv{H}{p}(p) = 0\}$$  is finite, sequence $p_n$ converges in $H_p^{-1}(0)$,
thereby proving the result.}
\end{proof}
\subsection{Time Varying Case}
We now consider the time-varying coverage under quadratic sensing on hypergraphs. Let $\inform:\domain\times\Rpos\lra\Rpos$ be a time-varying density function defined by $(q,t)\mapsto \inform(q,t)$ satisfying Assumption \ref{ass3}. Similar to the generalized case, the control law \eqref{eq5.17} cannot guarantee that agents track the time-varying critical points of $H(\cdot,t)$. Hence, one must use Theorem \ref{thm4.3} and \ref{thm_tvcbf_dist} for time-varying optimal coverage \footnote{To avoid convergence issues, in this section, we implicitly assume that along the resultant trajectory $\hat c(p,t)$ and $\hat{m}(p,t)$ are continuously differentiable along the trajectory $(p(t),t)$.}. Adapting Theorem \ref{thm4.3} and \ref{thm_tvcbf_dist} for quadratic sensing, we have the following result.
\begin{thm}
\label{thm_qaud_tv_dist}
Consider a time-varying coverage control problem on $\domain$. Let $\hat{m},\hat{c}$ be as given by \eqref{eq5.15} and \eqref{eq5.16} respectively. Then,
\begin{enumerate}[label=\textup{(\roman*)},leftmargin=*, widest=b, align=left]
    \item Centralized control law: Consider a control input $(u_1,\ldots,u_n) = u\in\R[2N]$ satisfying
    \begin{equation}
    \label{tvcbf-quad}
    u\in\arg\begin{cases}
        \minimize &\norm{y}^2,~y\in\R[2N]\\
        \text{\blue{subject} to} &(p-\hat c)^\top\left(\eye{2N}-\pdv{\hat c}{p}\right)y\\&-(p-\hat{c})^\top\pdv{\blue{\hat c}}{t}\leq -\frac{1}{2}\alpha(\norm{p-\hat c}^2)
    \end{cases}
    \end{equation}    
    where $\alpha$ is an extended class $\kappa$ function, locally Lipschitz near the origin, i.e., for some $L>0$, $\alpha(s)\leq Ls$ for all $|s|<\epsilon$ for some $\epsilon>0$. Suppose for each $p\neq\hat{c}$, $\eye{2N}-\pdv{\hat c}{p}\in\R[2N\times2N]$ is nonsingular in a neighborhood of the desired trajectory $p(t)=\hat c(p(t),t)$, and there exists an $\mathbf{M}>0$ such that
    \begin{equation*}
        0<\norm{\left(\eye{2n}-\pdv{\hat c}{p}(p(t),t)\right)^{-1}}\leq \mathbf{M}
    \end{equation*}
    for all $t$, and $\pdv{\hat c}{t}$ is bounded, then $u(t)$ is bounded. Let $t\mapsto p(t)$ be the trajectory of \eqref{kinmod} under control input \eqref{tvcbf-quad}, then one  has 
\begin{equation*}
\lim_{t\lra \infty} \norm{p(t)-\hat{c}(p(t),t)} = 0.
\end{equation*}
and 
\begin{equation*}
 \lim_{t\lra\infty}\pdv{H}{p}(p(t),t) = \lim_{t\lra\infty}\pdv{\hat H}{p}(p(t),t) = 0.    
\end{equation*}
\item Suppose, in addition, the block degeneracy condition is also satisfied, i.e., for each $j$
$$a_j(p,\hat c)\coloneqq \sum_{i\in[N]}(p_i-\hat c_i)^\top\left(\pdv{p_i}{p_j}-\pdv{\hat c_i}{p_j}\right), $$satisfies
$\norm{a_j(p,t)}\geq \lambda_j\norm{p_j-\hat c_j}$ for some $\lambda_j>0$, then one has a disentangled control law $$(u_1,\ldots,u_N)\eqqcolon u\in\R[N\times 2]$$ satisfying, for each $j\in[N]$, 
\begin{equation}
    \label{tvcbf-quad_dist}
    u_j \in\arg\begin{cases}
       \minimize &\norm{y}^2, ~~y\in\R[2]\\  
    \text{subject to} & a_j(p,\hat c)y-(p_j-\hat c_j)^\top\pdv{\hat c_j}{t}\\&~\leq -\frac{1}{2}\alpha(\norm{p_j-\hat c_j}^2)
    \end{cases}
\end{equation}
which is bounded, and similarly under control input \eqref{tvcbf-quad_dist}, one has
\begin{equation*}
 \lim_{t\lra\infty}\pdv{H}{p}(p(t),t) = \lim_{t\lra\infty}\pdv{\hat H}{p}(p(t),t) = 0.    
\end{equation*}
\end{enumerate}    
\end{thm}
\vspace{4pt}
\begin{proof}
We first prove the boundedness of $u$ as given by \eqref{tvcbf-quad}: In this direction, let us denote $a = (\eye{2N}-\pdv{\hat c}{p})^\top(p-\hat c)$, and $b = -\frac{1}{2}\alpha(\norm{p-\hat{c}}^2)+(p-\hat{c})^\top\pdv{c}{t}$, then $u$ needs to satisfy 
\begin{equation*}
    a^\top y\leq b
\end{equation*}
If $b<0$, the solution is given by $u = y^* = b\frac{a}{\norm{a}^2}$, and consequently, $u$ is bounded if $\frac{|b|}{\norm{a}}<\infty$ for all $(p,t)$. On substituting expressions for $b$ and $a$, we have
\begin{equation*}
\begin{split}
\frac{|b|}{\norm{a}}&= \frac{|-\frac{1}{2}\alpha(\norm{p-\hat{c}}^2)+(p-\hat{c})^\top\pdv{c}{t}|}{\norm{(\eye{2N}-\pdv{\hat c}{p})^\top(p-\hat c)}}\\
&\leq \frac{\frac{1}{2}\alpha(\norm{p-\hat c}^2)+\norm{p-\hat c}\norm{\pdv{\hat c}{t}}}{\norm{(\eye{2N}-\pdv{\hat c}{p})^\top(p-\hat c)}}
\end{split}    
\end{equation*}
Since, $\eye{2N}-\pdv{\hat c}{p}$, is nonsingular and 
\begin{equation*}
        0<\norm{\left(\eye{2n}-\pdv{\hat c}{p}(p(t),t)\right)^{-1}}\leq \mathbf{M}
\end{equation*}
by assumption, for $\norm{p-\hat c}^2<\epsilon$,  we have
\begin{equation*}
\begin{split}
\frac{|b|}{\norm{a}}&\leq{\norm{\left(\eye{2N}-\pdv{\hat c}{p}\right)^{-1}}}\left(\frac{1}{2}\frac{\alpha(\norm{p-\hat{c}}^2)}{\norm{p-\hat c}}+\norm{\pdv{\hat c}{t}}\right)\\
&\leq \mathbf{M}\left(\frac{1}{2}L\norm{p-\hat{c}}+K\right)<\infty
\end{split}    
\end{equation*}
where $\norm{\pdv{\hat c}{t}}\leq K< \infty$ (by assumption) and therefore $u$ as given by \eqref{tvcbf-quad} is bounded. 

Now for the boundedness of $u$ as given by \eqref{tvcbf-quad_dist}, for each $j\in[N]$, we have
\begin{equation*}
    a_j = \sum_{i\in[N]}(p_i-\hat c_i)^\top\left(\pdv{p_i}{p_j}-\pdv{\hat c_i}{p_j}\right)
\end{equation*}
and define 
\begin{equation*}
    b_j = -\frac{1}{2}\alpha(\norm{p_j-\hat c_j}^2)+(p_j-\hat c_j)^\top\pdv{\hat c_j}{t}
\end{equation*}
If $b_j<0$, then $u_j = b_j\frac{a_j}{\norm{a_j}^2}$, and
\begin{equation*}
\begin{split}
\norm{u_j}&=\frac{|b_j|}{\norm{a_j}}\\
&= \frac{|-\frac{1}{2}\alpha(\norm{p_j-\hat c_j}^2)+(p_j-\hat c_j)^\top\pdv{\hat c_j}{t}|}{\norm{\sum_{i\in[N]}(p_i-\hat c_i)^\top\left(\pdv{p_i}{p_j}-\pdv{\hat c_i}{p_j}\right)}}
\end{split}    
\end{equation*}
and using the block degeneracy condition, we have
\begin{equation*}
\begin{split}
    \norm{u_j}&\leq \frac{\frac{1}{2}\alpha(\norm{p_j-\hat c_j}^2) + \norm{p_j-\hat c_j}\norm{\pdv{\hat c_j}{t}}}{\lambda_j\norm{p_j-\hat c_j}}\\
    &\leq \frac{1}{2}L\norm{p_j-\hat c_j}+K_j\leq \infty
\end{split}    
\end{equation*}
for all $\norm{p_j-\hat c_j}^2\leq\epsilon$,
where $\norm{\pdv{\hat c_j}{t}}\leq K_j<\infty$ (by assumption), and hence $u_j$ is bounded for all $j$ and therefore $u$ as given by \eqref{tvcbf-quad_dist} is bounded.

To show convergence, suppose for each given $t$, $\hat c(p,t)\in\domain^N$, then, similar to the time-invariant case, we have $s = \hat c(p,t)$ as the unique minimizer of $\bar{H}(\cdot;p,t)$ and therefore setting $$J(p,t) = \norm{p-\hat c(p,t)}^2$$ and applying Theorem \ref{thm4.3} and Theorem \ref{thm_tvcbf_dist} (decentralized case) one can show that 
\begin{equation*}
    \lim_{t\lra \infty}\norm{p-\hat{c}(p,t)} = 0
\end{equation*}
and since 
\begin{equation*}
 \pdv{\hat{H}}{p_i} = 2\hat m_i(p,t)(p_i-\hat c_i(p,t))   
\end{equation*}
with $0<\hat{m}_i(p,t)\leq M_0$ for some $M_0>0$ for all $t>0$, we have 
\begin{equation*}
    \lim_{t\lra\infty}\pdv{\hat H}{p}(p(t),t) = 0.    
\end{equation*}
Finally, using uniform convergence of $\pdv{\hat H}{p}$ to $\pdv{H}{p}$ we can conclude that
   \begin{equation*}
 \lim_{t\lra\infty}\pdv{H}{p}(p(t),t) = \lim_{t\lra\infty}\pdv{\hat H}{p}(p(t),t) = 0.    
\end{equation*}
and thereby completing the proof.
\end{proof}
\subsection{Computing derivatives for $\hat{m}$ and $\hat{c}$}
To implement the control laws \eqref{tvcbf-quad} and \eqref{tvcbf-quad_dist} given by Theorem \ref{thm_qaud_tv_dist}, one needs to compute $\pdv{\hat m}{p}$ and $\pdv{\hat c}{p}$. From expression of $\hat{m}_i$, for any $i\in[N]$ we have  
\begin{equation*}
\begin{split}
 \hat{m}_i(p,t) &=  \int_{\domain}\inform(q,t)\left(\eta(p,q;t)^{\top}\cdot E\cdot \pi_i\right)\d q\\
 &=\sum_{k:i\in e_k}\int_{\domain}\left(w_{ki}h(R_k(p,q),t)\right)\inform(q,t) \d q
\end{split}    
\end{equation*}
For any $l,m\in[M]$, $l\neq m$, define 
\begin{equation*}
    T_{lm}(p) = \{q\in \domain\mid \sum_{i\in[N]}w_{li}\norm{p_i-q}^2=\sum_{i\in[N]}w_{mi}\norm{p_i-q}^2\}
\end{equation*}
and $T(p) = \cup_{l,m\in[M]}T_{lm}$, then 
for any $ p\in\domain^N$ such that $T(p)$ is of zero measure, we can equivalently write
\begin{equation*}
\begin{split}
     &\hat{m}_i(p,t) =\sum_{k:i\in e_k}\int_{\domain\setminus T(p)}\left(w_{ki}h(R_k(p,q),t)\right)\inform(q,t)\d q \\    
    &=\sum_{k:i\in e_k}\sum_{l\in[0,M-1]}\int_{V_k^l(p)}\left(w_{ki}
 \exp\left(\frac{-l}{\lambda(t)}\right)\right)\inform(q,t) \d q
 \end{split}
\end{equation*}
where 
$$V_k^l(p) = \left\{q\in\domain\mid R_k(p,q)=l\right\}.$$ 
Define 
\begin{equation*}
    I_{k}^l(p,t) = \int_{V_{k}^l(p)}\inform(q,t)\d q
\end{equation*}
then we have 
\begin{equation*}
 \hat{m}_i = \sum_{k:i\in e_k}\sum_{l\in[0,M-1]}\left(w_{ki}
 \exp\left(\frac{-l}{\lambda(t)}\right)\right) I_k^l(p,t)   
\end{equation*}
and since $N,M$ are both finite, if for any $j\in[N]$, $\pdv{I_k^l}{p_j}(p,t)$ is well defined for each $k\in[M]$, $l\in[M-1]$, then 
\begin{equation*}
 \pdv{\hat m}{p_j} = \sum_{k:i\in e_k}\sum_{l\in[0,M-1]}\left(w_{ki}
 \exp\left(\frac{-l}{\lambda(t)}\right)\right) \pdv{I_k^l}{p_j}(p,t)     
\end{equation*}
In order to compute $\pdv{I_{k}^l}{p_j}$, let 
$$V_{kk'}^l = \{q\in\cl{V_{k}^l(p)}\mid f_k(p,q) = f_{k'}(p,q)\}$$ 
be the shared boundary between $V_{k}^l$ and $V_{k'}^l$, and $\eta_{kk'}$ be the outward normal on boundary $V_{kk'}^l$, then using Leibnitz Integral rule, we have 
\begin{equation*}
    \pdv{I_{k}^l}{p_j} = \sum_{k'\in [M]\setminus k}\int_{V_{kk'}^l(p)}\inform(q,t)\eta_{kk'}^\top\pdv{q}{p_j}\d\sigma
\end{equation*}
where $\d\sigma$ is the arc length along $V_{kk'}^l$. On calculation, we can show that $\eta_{kk'}$ is well defined whenever $T(p)$ is of measure zero and is given by 
\begin{equation*}
    \eta_{kk'}^l(p) = \frac{\pdv{g_{kk'}}{q}(p)}{\norm{\pdv{g_{kk'}}{q}(p)}}
\end{equation*}
where $g_{kk'}(p,q) = f_k(p,q)-f_{k'}(p,q)$. Then we have the following result:
\begin{lem}
\label{lem5.3}
Consider quadratic sensing on hypergraphs, and let $\hygraph$, $\vertset,\edgeset$ be as before and $f_k$ be defined as in \eqref{eq5.2}, then 
\begin{equation}
    \label{eq5.25}
\pdv{g_{kl}}{q}(p,q) =2\sum_{i\in[N]}(w_{ki}-w_{li})(p_i-q)   
\end{equation}
and it satisfies 
\begin{equation*}
    \pdv{g_{kk'}}{q}(p,q)\neq 0 
\end{equation*}
for almost all $q\in V_{kk'}(p)$, for almost all (except a measure-zero set) $p \in\domain^N$ and as a consequence $\eta_{kk'}^l(p)$ is well defined for almost all $p\in\domain^N$.
\end{lem}
\begin{proof}
To prove the above lemma, we consider two scenarios: First, suppose 
$$\sum_{i\in[N]}(w_{ki}-w_{k'i})\neq 0,$$ 
then for each $p\in\domain^{N}$, $$\pdv{g_{kk'}}{q}(p,q)\neq 0$$ for almost all $q\in V_{kk'}^l(p)$. 

Otherwise, assume 
$$\sum_{i\in[N]}(w_{ki}-w_{k'i})= 0,$$ 
and since $\edgeset$ considers only nontrivial and unique edges, there exists at least some $j\in[N]$ such that $(w_{kj}-w_{k'j}) \neq 0$, and then $\pdv{g_{kl}}{q}(p,q)$ is independent of $q$ and 
\begin{equation*}
    \pdv{g_{kk'}}{q}(p,q) = 2\sum_{i\in[N]}(w_{ki}-w_{k'i})p_i = 0 
\end{equation*}
only on a measure zero set in $\domain^{N}$.
\end{proof}
Using Lemma \ref{lem5.3}, we have
\begin{equation*}
    \pdv{I_{k}^l}{p_j} = \sum_{k'\in[M]\setminus k}\int_{V_{kk'}^l(p)}\frac{\inform(q,t)}{\norm{\pdv{g_{kk'}}{q}}}\pdv{g_{kk'}}{p_j}\d\sigma
\end{equation*}
and correspondingly we have 
\begin{equation*}
    \pdv{\hat m}{p_j} = -\sum_{k:i\in e_k}\left(\sum_{k'\in[M]\setminus k} \int_{T_{kk'}(p)}\frac{\psi_{kk'}(p,q,t)}{\norm{\pdv{g_{kk'}}{q}(p,q)}}\pdv{g_{kk'}}{p_j}\d\sigma \right)
\end{equation*}
where $\psi_{ki}(p,q,t) = w_{ki}\inform(q,t)h(R_k(p,q),t).$

To compute $\pdv{\hat c_i}{p_j}$, we rewrite $\hat{c_i} = \frac{\bar c_i}{\hat m_i} $, with  
\begin{equation*}
\bar{c}_i =  \sum_{k:i\in e_k}\int_{\domain}w_{ki}h(R_k(p,q),t)\inform(q,t)q \d q 
\end{equation*}
and consequently we have
\begin{equation*}
    \pdv{\hat c_i}{p_j} =  \frac{1}{\hat m_i}\left(-\hat c_i\pdv{\hat m_i}{p_j}+\pdv{\bar{c}_i}{ p_j}\right).
\end{equation*}
Following a computation similar to that of $\pdv{\hat m_i}{p_j}$, we have 
\begin{equation*}
 \pdv{\bar c_i}{p_j} = -\sum_{k:i\in e_k}\left(\sum_{k'\in[M]\setminus{k}}\int_{T_{kk'}(p)}\frac{\psi_{ki}^{'}(p,q,t)}{\norm{\pdv{g_{kk'}}{q}(p,q)}}\pdv{g_{kk'}}{p_j}\d\sigma \right)       
\end{equation*}
with $\psi_{ki}^{'}(p,q,t) = w_{ki}h(R_k(p,q),t)\inform(q,t)q$. Owing to a cumbersome expression, we omit the exact expression of $\pdv{\hat c_i}{p_j}$, which can be obtained from $\pdv{\bar c_i}{p_j}$.

Computing time derivatives is relatively straightforward:
\begin{multline*}
 \pdv{\hat m_i}{t} =    \sum_{k:i\in e_k}\int_{\domain}w_{ki}h(R_k(p,q),t)\pdv{\inform}{t} \d q+\\\sum_{k:i\in e_k}\int_{\domain}w_{ki}\pdv{h}{t}\inform(q,t)\d q   
\end{multline*}
and
\begin{equation*}
    \pdv{\hat c_i}{t} =  \frac{1}{\hat m_i}\left(-\hat c_i\pdv{\hat m_i}{t}+\pdv{\bar{c}_i}{ t}\right).
\end{equation*}
with
\begin{multline*}
 \pdv{\bar c_i}{t} =    \sum_{k:i\in e_k}\int_{\domain}\left(w_{ki}h(R_k(p,q),t)\pdv{\inform}{t}\right)q \d q+\\\sum_{k:i\in e_k}\int_{\domain}\left(w_{ki}\pdv{h}{t}\inform(q,t)\right)q\d q   
\end{multline*}
Note $\pdv{\hat c_j}{t}$ is bounded above as long as $\inform$ satisfies Assumption \ref{ass3}.

With $\pdv{\hat c_i}{p_j}$, $\pdv{\hat{c}_i}{t}$ and $\pdv{\hat m_i}{p_j}$, $\pdv{\hat m_i}{t}$, one can then implement the control laws given by \eqref{tvcbf-quad} and \eqref{tvcbf-quad_dist} for time varying coverage.
\begin{rmk} Here are a few remarks about the control laws $u$ given by \eqref{tvcbf-quad}, and the decentralized version given by \eqref{tvcbf-quad_dist}:
\begin{enumerate}[label=\textup{(\roman*)},leftmargin=*, widest=b, align=left]
    \item The control law is well defined for almost all $p\in\domain^{N}$ as $\pdv{\hat c}{p}$ is well defined for all $p\in\domain^{N}$ barring a measure zero set.
    \item The control law \eqref{tvcbf-quad_dist} is disentangled in the sense that to compute $u_j$, agent $j$ does not require other \blue{agents' control inputs}.
    \item However, even with disentanglement, to compute control input \eqref{tvcbf-quad_dist}, agents must communicate over a complete graph, i.e., each agent must share its information ($p$, $\hat{c}$, and their derivatives) with every other agent. This dependency arises because, to evaluate the ranking function $R_k$, the $k$th team needs to know the positions of all teams (and agents), and hence the evaluation cannot be computed distributively using only local neighbors. 
    \item Time-varying coverage control problem is also addressed in\cite{miah2017generalized,li2024higher,miah2016non}. A key advantage of control input \eqref{tvcbf-quad}, and the decentralized version \eqref{tvcbf-quad_dist}, over those of \cite{miah2017generalized,li2024higher,miah2016non} is that the presented control law does not grow unbounded as $p\lra\hat{c}(p,t)$, resulting in the agent converging to the centroid, and not just to an open neighborhood of $\hat{c}$.
    \item The presented control laws \eqref{tvcbf-quad} and \eqref{tvcbf-quad_dist} are derived using results from \cite{lin2025disentangled}. However, \cite{lin2025disentangled} does not consider its application for generalized coverage; moreover, a boundedness analysis for the control input is missing in \cite{lin2025disentangled}. 
\end{enumerate}
\end{rmk}

\section{Obstacle and Collision Avoidance}
\label{sec6}
In multi-agent applications, where multiple robots operate in a coordinated manner, safety is of paramount importance. To ensure reliable operation, robots must maintain a safe distance from both environmental obstacles and one another. In the standard coverage control framework \cite{cortes2004coverage}, agents are assigned disjoint Voronoi cells, which, under quadratic sensing models and nondegenerate partitions, naturally yield collision-free configurations. In the generalized coverage framework considered in this paper, however, multiple agents may cooperatively sense the same region, and consequently, the optimal configuration may allow multiple agents to occupy the same location. As demonstrated in the simulation results presented in Section~\ref{sec5}, this phenomenon can lead to inter-agent collisions unless an additional safety mechanism is incorporated.

To guarantee safe operation, we augment the proposed coverage controller with a control barrier function (CBF)-based safety filter. Control barrier functions have emerged as a powerful framework for enforcing safety constraints in robotic and multi-agent systems while minimally altering a given nominal controller \cite{ames2014control}.

Consider the generalized coverage problem with quadratic sensing over hypergraphs introduced in Section~\ref{sec5}. Let $\obstacleset\in\N$ denote the number of obstacles in the environment. For each $k\in[\obstacleset]$, the $k$th obstacle is centered at $o_k\in\domain$ and has radius $r_k>0$. The obstacle is modeled as the region
\begin{equation}
    \mathcal{\obstacleset}_k = \{q\in\domain\mid \norm{q-o_k}\leq r_k\}
\end{equation}
and the safeset is defined by 
$$\domain^* = \domain\setminus (\cup_{k\in[\obstacleset]}\mathcal{\obstacleset}_k).$$Further for any given $i,j\in[N]$, the distance between agents $i$ and $j$ is given by
\begin{equation}
    d_{ij} = \norm{p_i-p_j}.
\end{equation}
and for safe collision avoidance, $d_{ij}>r_*$ for all $i,j\in[N]$. For each $k\in[O]$, and for each $i\in[N]$, define $h_{ik}:\domain^{N}\lra\R$, defined as 
\begin{equation}
\label{obs-avoid}
    h_{ik}(p) = \norm{p_i-o_k}^2-r_k^2
\end{equation}
and for each $i,j\in[N]$, $i\neq j$, $h_{ij}:\domain^{N}\lra\R$
\begin{equation}
\label{col-avoid}
    h_{ij}(p) = \norm{p_i-p_j}^2-r_*^2
\end{equation}
and define a safe set 
\begin{multline}
\label{safe-set}
\mathcal{C} \coloneqq \{p\in\domain^N\mid h_{ik}>0,h_{ij}>0,~\forall \\i,j\in[N],~i\neq j,~k\in[O]\}
\end{multline}
Then, for every $p\in\domain^N$, safety is ensured if $p(t)\in\mathcal{C}$ for all $t>0$. The safe optimal coverage control problem is then given by 
\begin{problem}
Consider the generalized coverage objective H given by \eqref{H-quad} together with the agent dynamics \eqref{kinmod}. Design a control law $u$ such that, for every initial condition $p(0)\in\mathcal{C}$,
\begin{enumerate}[label=\textup{(\roman*)},leftmargin=*, widest=b, align=left]
    \item the agent trajectories remain safe, i.e., $p(t)\in\mathcal{C}$ for all $t>0$.
    \item whenever the locally optimal coverage configuration is safe, i.e., $\hat c(p(t),t)\in\mathcal{C}$ and feasible, the agents asymptotically converge to the corresponding locally optimal solution of the generalized coverage problem.
\end{enumerate}
\end{problem}
In general, it is not possible to guarantee safety and optimality simultaneously. Rather than redesigning the proposed coverage controller to explicitly account for safety constraints, we employ the standard control barrier function (CBF) framework to construct a safety filter that minimally modifies the nominal control input u given by \eqref{tvcbf-quad} and its distributed counterpart \eqref{tvcbf-quad_dist}. The resulting controller preserves the desired coverage behavior whenever possible while ensuring that the safety constraints are satisfied. Using this CBF-based safety filter, we obtain the following result.

\begin{thm}
Consider the control input $u$ as given by \eqref{tvcbf-quad}, (decentralized \eqref{tvcbf-quad_dist}). For each $i,j\in[N]$ and $k\in[O]$, let $h_{ij}$ and $h_{ik}$ be as defined in \eqref{col-avoid} and \eqref{obs-avoid} respectively. Let $\beta_{ij}:\R\lra\R$, $\beta_{ik}:\R\lra\R$ be extended class $K_\infty$ functions.

Then under the control input $u^*$ given by 
    \begin{equation}
    \label{tvcbf-quad_safe}
    u^* \in\arg\begin{cases}
       \minimize &\norm{u-y}^2, ~~y\in\R[2N]\\  
    \text{subject to} & \pdv{h_{ij}}{p}^\top y +\beta_{ij}(p)\geq 0\\
    &\pdv{h_{ik}}{p}^\top y +\beta_{ik}(p)\geq 0\\
    & i,j\in[N],~i\neq j,~k\in[O]
    \end{cases}
\end{equation}
then $u^*$  renders $\mathcal{C}$ forward invariant and ensures that agent trajectories stay in $\mathcal{C}$ for all time $t>0$, guaranteeing safety.
\end{thm}
It should be emphasized that the primary objective of this paper is the design of generalized coverage controllers rather than the development of safety-critical control algorithms. Accordingly, the safety filter presented above is based on the standard control barrier function (CBF) framework available in the literature \cite{ames2014control,singletary2021apf}. Furthermore, the collision avoidance constraints in \eqref{tvcbf-quad_safe} are not disentangled, as the computation of each agent's modified control input generally depends on the modified control inputs of its neighboring agents. Since the design of decentralized or disentangled collision avoidance mechanisms is beyond the scope of this work, we do not pursue this issue further and instead refer the interested reader to \cite{lin2025disentangled}. Finally, although the proposed minimum-deviation safety filter modifies the nominal coverage controller as little as possible to ensure safety, alternative formulations based on slack variables or other optimization-based safety-critical control approaches can also be employed to explicitly balance coverage performance and safety.
\section{Simulations}
\label{sec7}
In this section, we present some simulations illustrating the ideas above. We consider the following topology describing the sensing units: Consider $N$ agents; out of these $N$ agents, $1<m<N$ are the leader agents and are responsible for high-level sensing. Each leader agent then chooses a set of at most $0<n<N-m$ subordinate agents out of $N-m$ agents responsible for the low-level sensing. A sensing unit then consists of leader $i\in[m]$ and a follower $j\in[m+1,N]$, and the sensing cost is given by 
\begin{equation}
    f_{ij}(p_i,p_j,q) = w_l\norm{q-p_i}^2+w_f\norm{q-p_j}^2
\end{equation}
\vspace{1pt}
where $w_l>0$, $w_f>0$ are the weights for the leader and follower agent, respectively. 
\begin{rmk}
    Here we do not focus on how leaders and followers are assigned. For simulation purposes, for a given initial condition, firstly, $m$ agents are chosen randomly, and then the remaining subordinate agents are assigned to the nearest leader. If a certain leader is not assigned any subordinate, then one random agent is allocated to it.
\end{rmk}
\subsection{Time Invariant Case (continuous)} 
\begin{figure}
    \centering
    \includegraphics[width=0.45\linewidth]{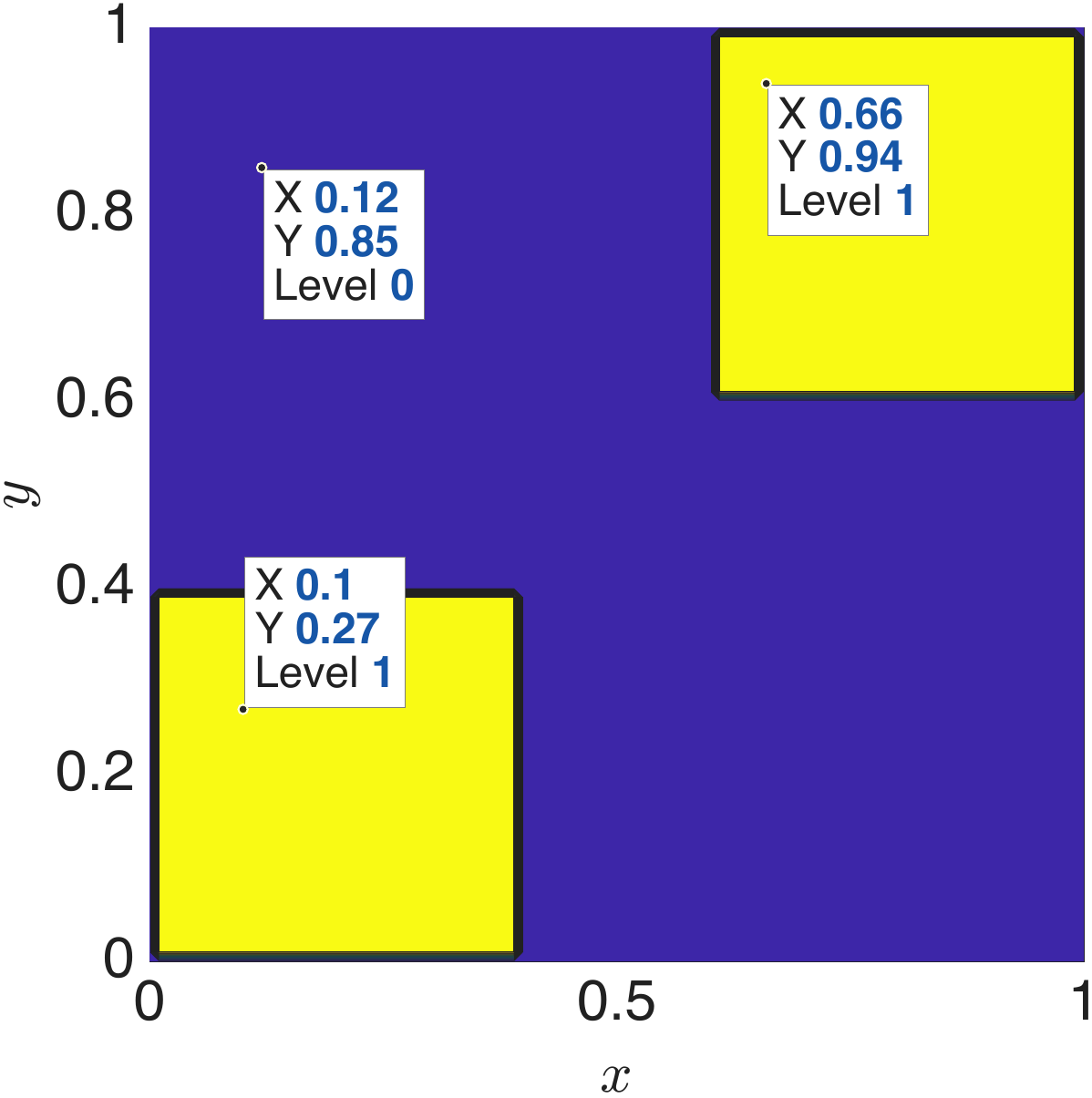}
    \caption{Density function $\inform$ over $\domain$; The blue region shows $\inform(q) =0$, and the yellow region shows $\inform(q) =1$}
        \label{fig:phi_tiv}
\end{figure}

\begin{figure}
    \centering
    \includegraphics[width=0.95\linewidth]{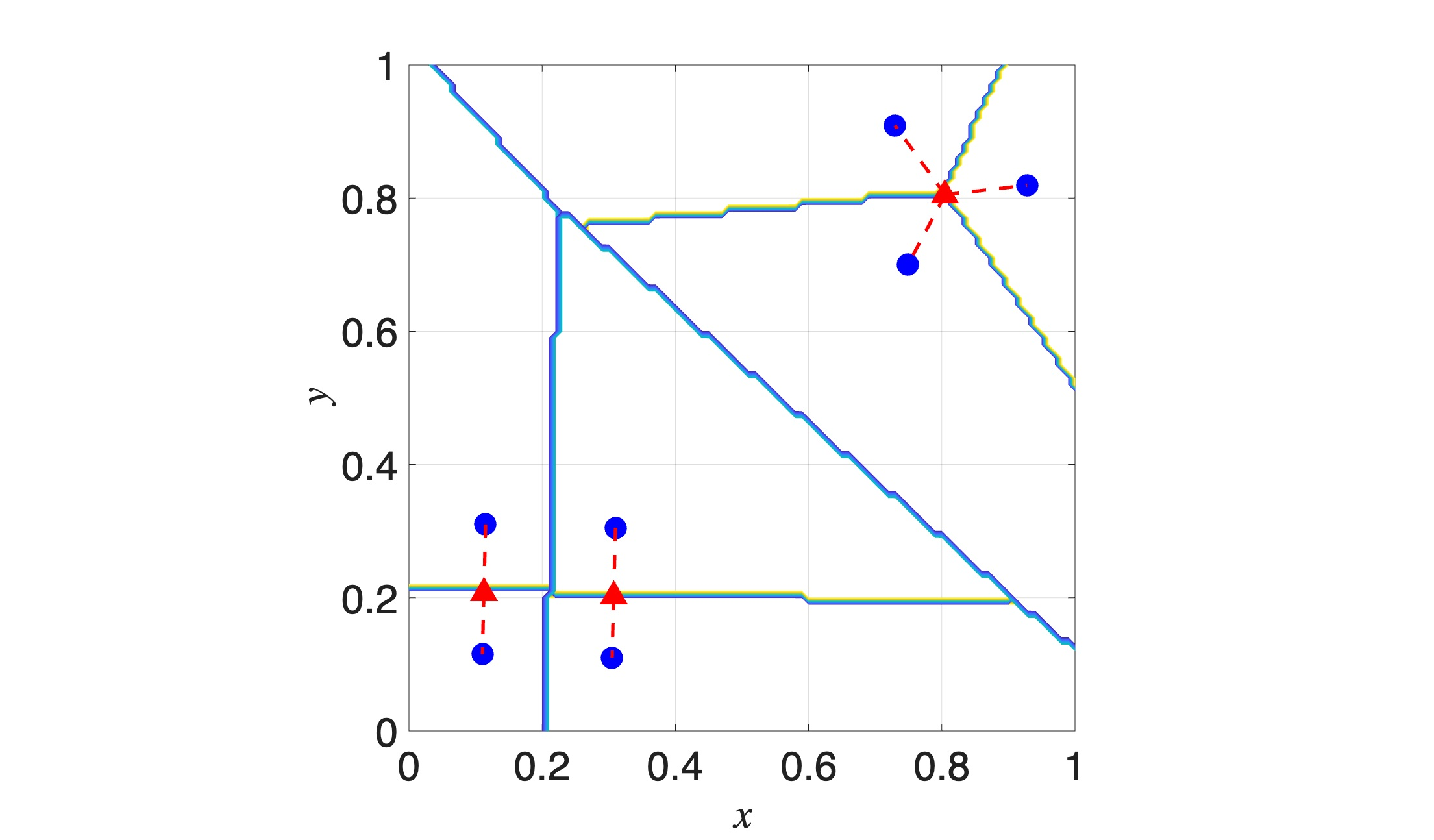}
    \caption{Final configuration of agents $p_i(1)$ at the locally optimal coverage. The leaders are shown by red triangles, and subunits by blue circles; the edges are denoted by red dashed lines. The boundaries of Voronoi Cells are shown using a contour map. The leaders first partition the space among themselves, and then the dedicated space to each leader (blue contour lines) is further subdivided (green contour lines) by its associated subordinate units.}
    \label{fig:leader_config_final}
\end{figure}

\begin{figure}
    \centering
    \includegraphics[width=0.95\linewidth]{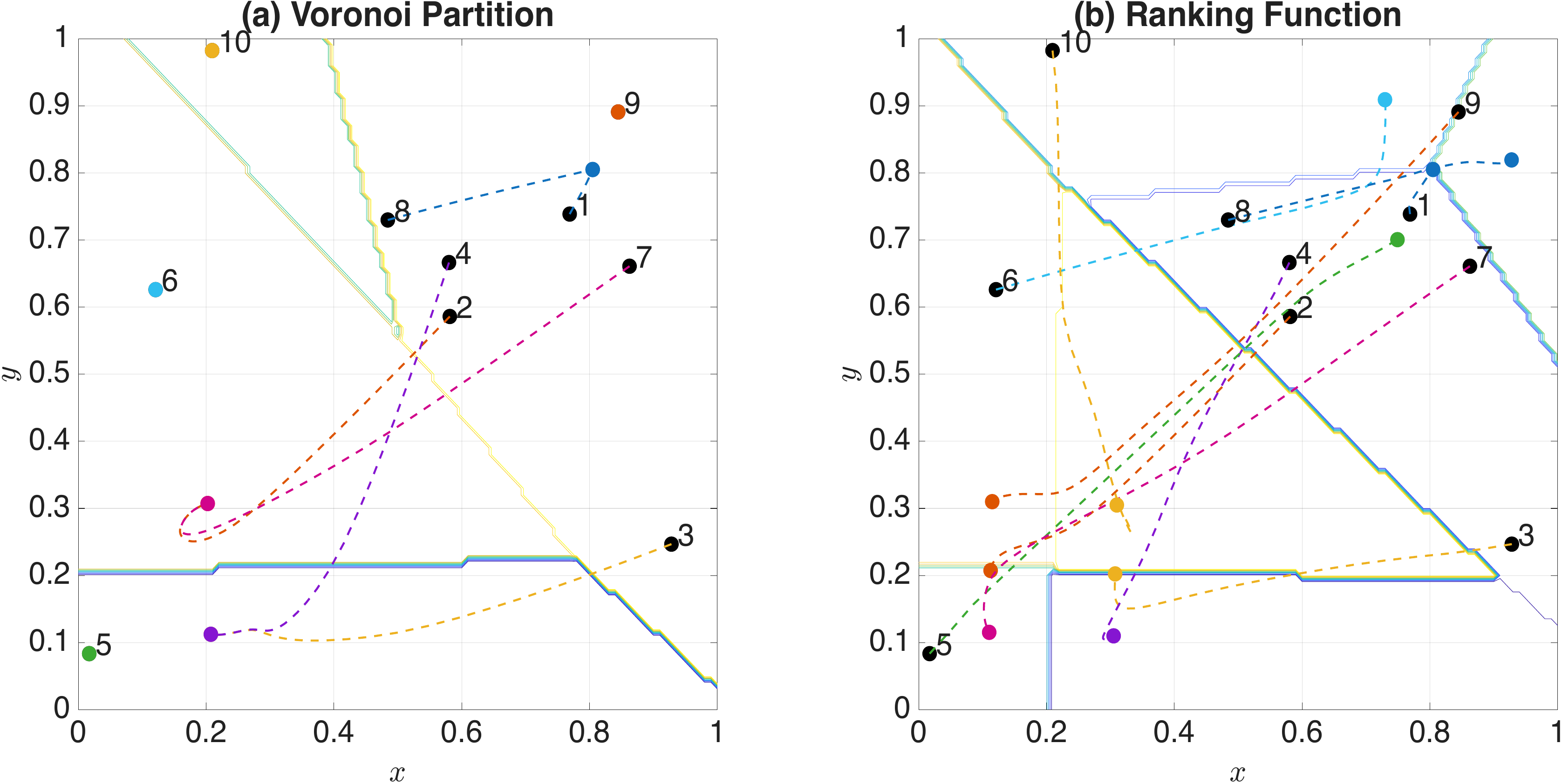}
    \caption{Optimal coverage configuration using (a) Voronoi and (b) ranking function approach. The initial position of the agents, $p(0)$, is shown by black circles, and the final position, $p(1)$, by a colored circle. The trajectories are shown by dashed lines of the same color as the final position of the agent.}
    \label{fig:vor_vs_rf_config}
\end{figure}

\begin{figure}
    \centering
    \includegraphics[width=0.55\linewidth]{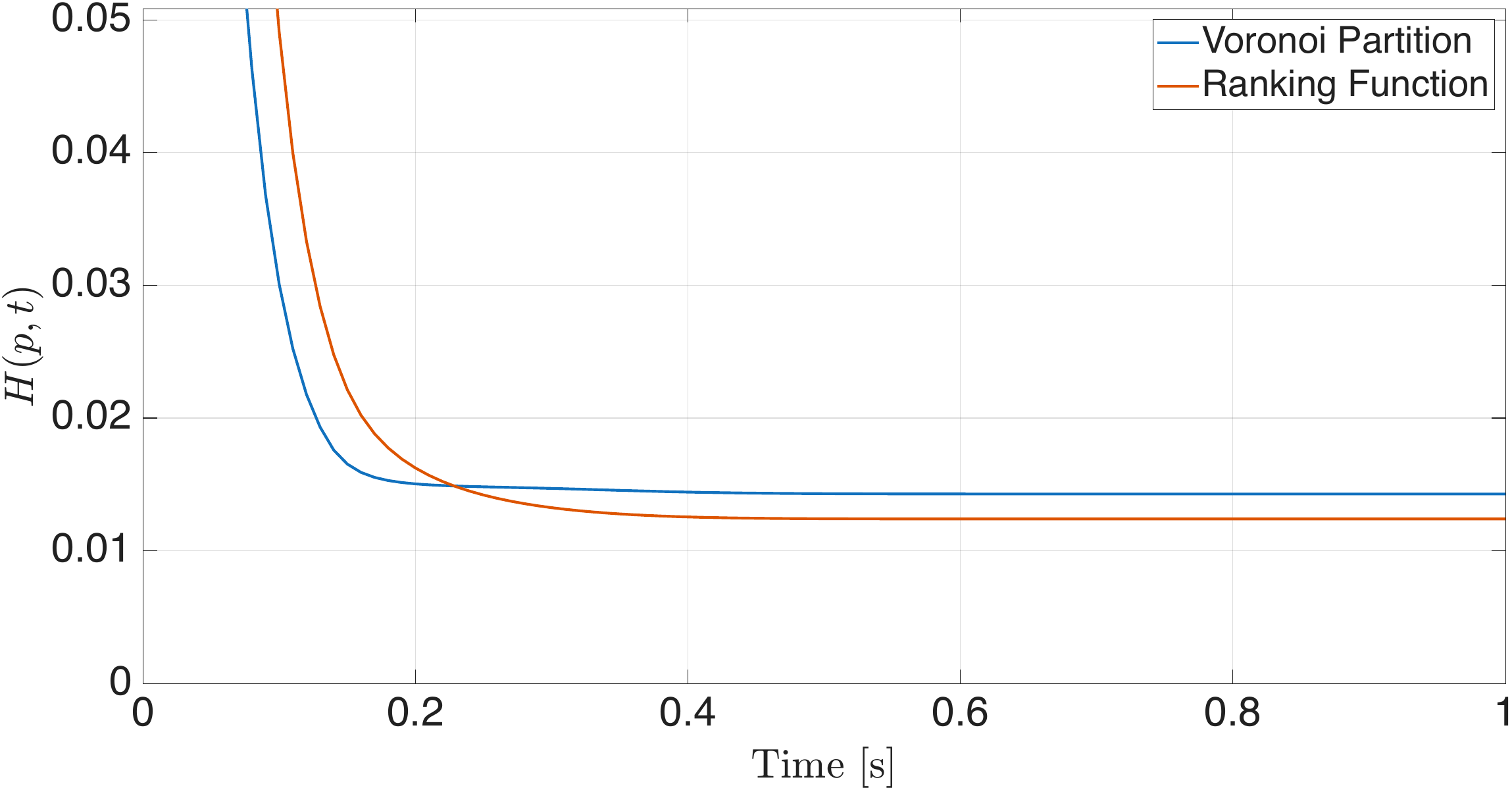}
    \caption{Coverage cost for the Voronoi partition-based method (blue) and ranking function-based method (red) is plotted against time. The ranking function scheme leads to a lower cost.}
    \label{fig:vor_vs_rf_cost}
\end{figure}

\begin{figure}
    \centering
    \includegraphics[width=0.95\linewidth]{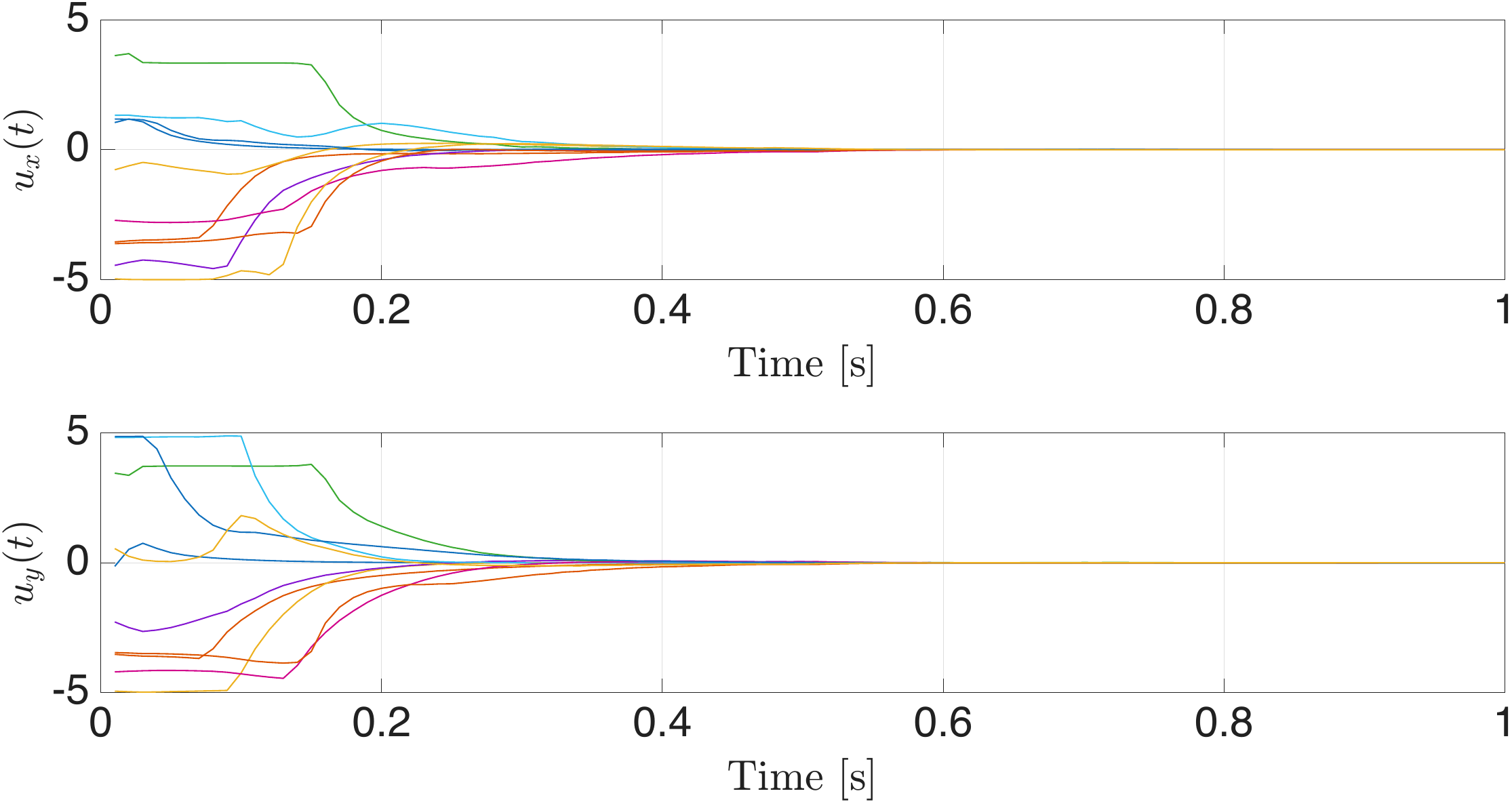}
    \caption{The control input $u_i = [u_{xi}(t),u_{yi}(t)]$, as given by \eqref{eq5.17}. The control input goes to zero as $p$ approaches $\hat{c}$.}
    \label{fig:control_input}
\end{figure}

\blue{To demonstrate the} time invariant case, we consider $N=10$ agents, and set number of leaders as $m=3$. The subordinate units to each leader are assigned as $3,2,$ and $2$ respectively. The weights are chosen as $w_l=5$ and $w_f=1$. We set the domain as $\domain\coloneqq[0,1]\times[0,1]$ and the density function $\inform$ is defined as follows:
\begin{equation}
q\mapsto \inform(q) =\begin{cases}
 1,\quad  q\in [0,0.4]\times[0,0.4],\\
 1,\quad  q\in [0.6,1]\times[0.6,1],\\
 0,\quad  \text{otherwise.} 
\end{cases}    
\end{equation}
A filled contour plot showing $\inform$ over $\domain$ is shown in Figure \ref{fig:phi_tiv}. The agents are initialized at random positions, and a control law 
\begin{equation}
    u_i = -\gamma(p_i-\hat c_i)~\forall i\in[N]
\end{equation}
with $\gamma = 25$ is chosen, where $p_i$ is the agents' position and $\hat c_i$ is the generalized centroid.  The simulation runs for 1 second, and the agents' final configurations are plotted in Figure \ref{fig:leader_config_final}. Under chosen sensing configuration, the leaders first partition the space among themselves and then for each leader, the associated subordinate units divide the space for their Voronoi partitions. To illustrate, the limitation of Voronoi Partitioning, we compare the ranking method based approach with the Voronoi partitioning. Since, for Voronoi partitioning, $c_i$s can sometime be not defined (i.e., if $m_i=0$), we modify the control law:
\begin{equation}
    u_i = \begin{cases}
        -\gamma(p_i-c_i),\quad &m_i> 0\\
        0,\quad &m_i = 0
    \end{cases}
\end{equation}
In Figure \ref{fig:vor_vs_rf_config} (a), we can see that for Voronoi Partitioning, for the given initial configuration, agents $\{5,6,10\}$ do not move from their initial configuration and do not contribute to sensing. On the other hand, in the case of ranking function based approach (Figure \ref{fig:vor_vs_rf_config} (b)), all agents contribute to sensing and move to the optimal location. This results in a higher sensing cost than the ranking function shown in Figure \ref{fig:vor_vs_rf_cost}. The control input is shown in \ref{fig:control_input}, the control input is saturated such that $\norm{u_i}\leq 5\sqrt{2}$ for all $t\in\Rpos$ and for all $i\in[N]$. 
\subsection{Time-Invariant Case (Discrete-time)} 
\begin{figure}
    \centering
    \includegraphics[width=0.65\linewidth]{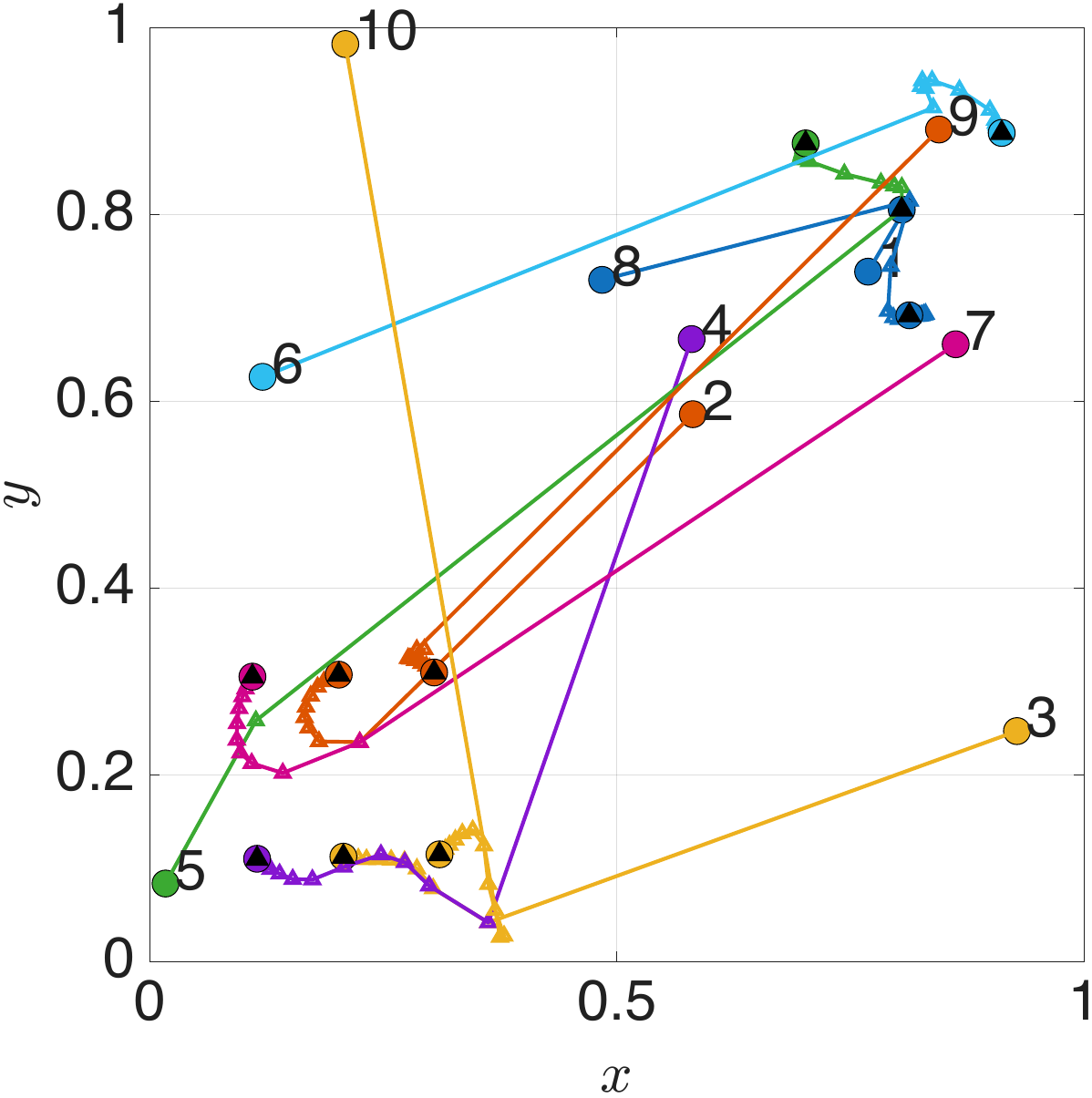}
    \caption{Agent trajectory as generated by Algorithm \ref{alg-dis-gpr}. The agents (shown by colored circles) converge from a randomly initialized position to the centroid $\hat{c}$ (shown by black triangles).}
    \label{fig:traj_disc}
\end{figure}

\begin{figure}
    \centering
    \includegraphics[width=0.85\linewidth]{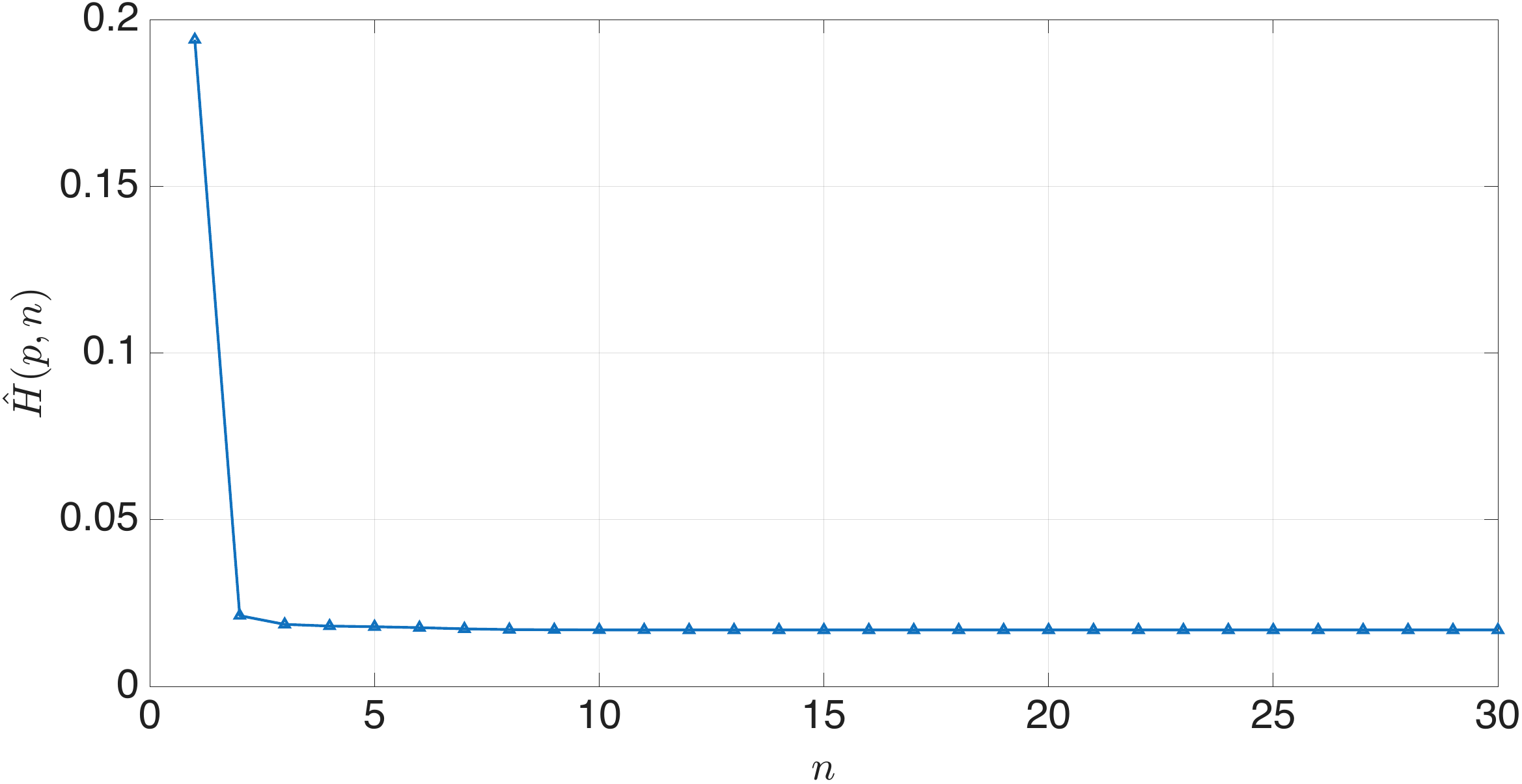}
    \caption{The cost $\hat{H}(p,n)$ decreases with $n$ and converges to a local minimum.}
    \label{fig:cov_disc}
\end{figure}

We simulate a similar condition for the discrete setting. The initial condition, network topology $(\vertset,\edgeset)$, $w_l,w_f$ are same as before. The density function is also kept the same as the continuous case. Following a discrete-time descent algorithm (Algorithm \ref{alg-dis-gpr}), the sensing performance metric $\hat{H}$ converges to a local minimum and agents converge to generalized centroids $\hat{c}_i$. A discrete-time trajectory of agents is shown in Figure \ref{fig:traj_disc} and the sensing performance metric $\hat{H}$ is shown in Figure \ref{fig:cov_disc}.
\subsection{Time Varying Case} 
\begin{figure}
    \centering
    \includegraphics[width=1.0\linewidth]{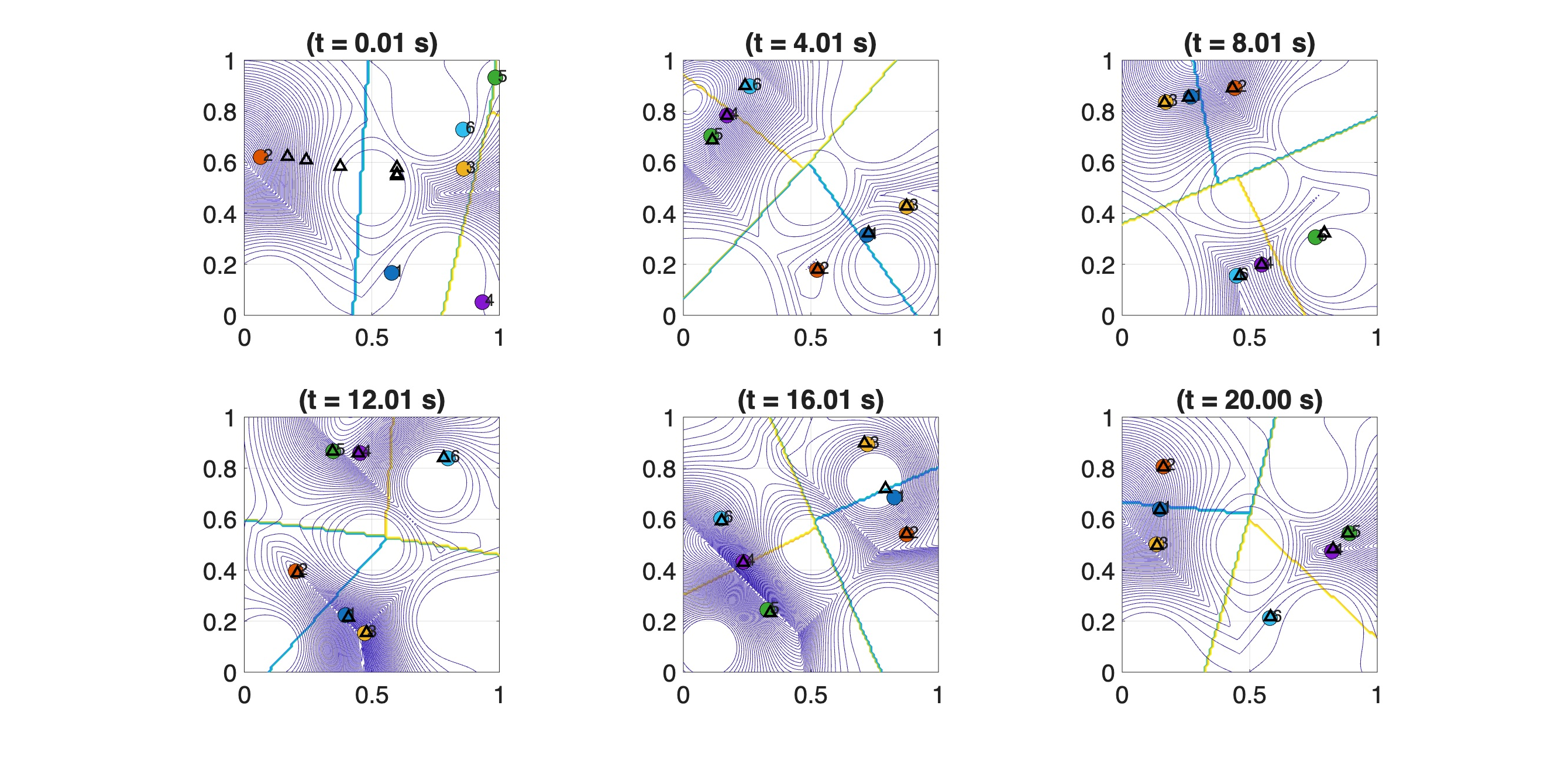}
    \caption{Figure shows the evolution of $\inform$ over time, and agents tracking optimal coverage location. The instantaneous positions of agents (colored circles) are plotted against the contour plot of $\inform(\cdot,t)$, and the corresponding centroids $\hat{c}$ are shown using black triangles. The overlaid lines show corresponding Voronoi partitioning.  }
    \label{fig:agent_traj_col_avoid}
\end{figure}

\begin{figure}
    \centering
    \includegraphics[width=0.95\linewidth]{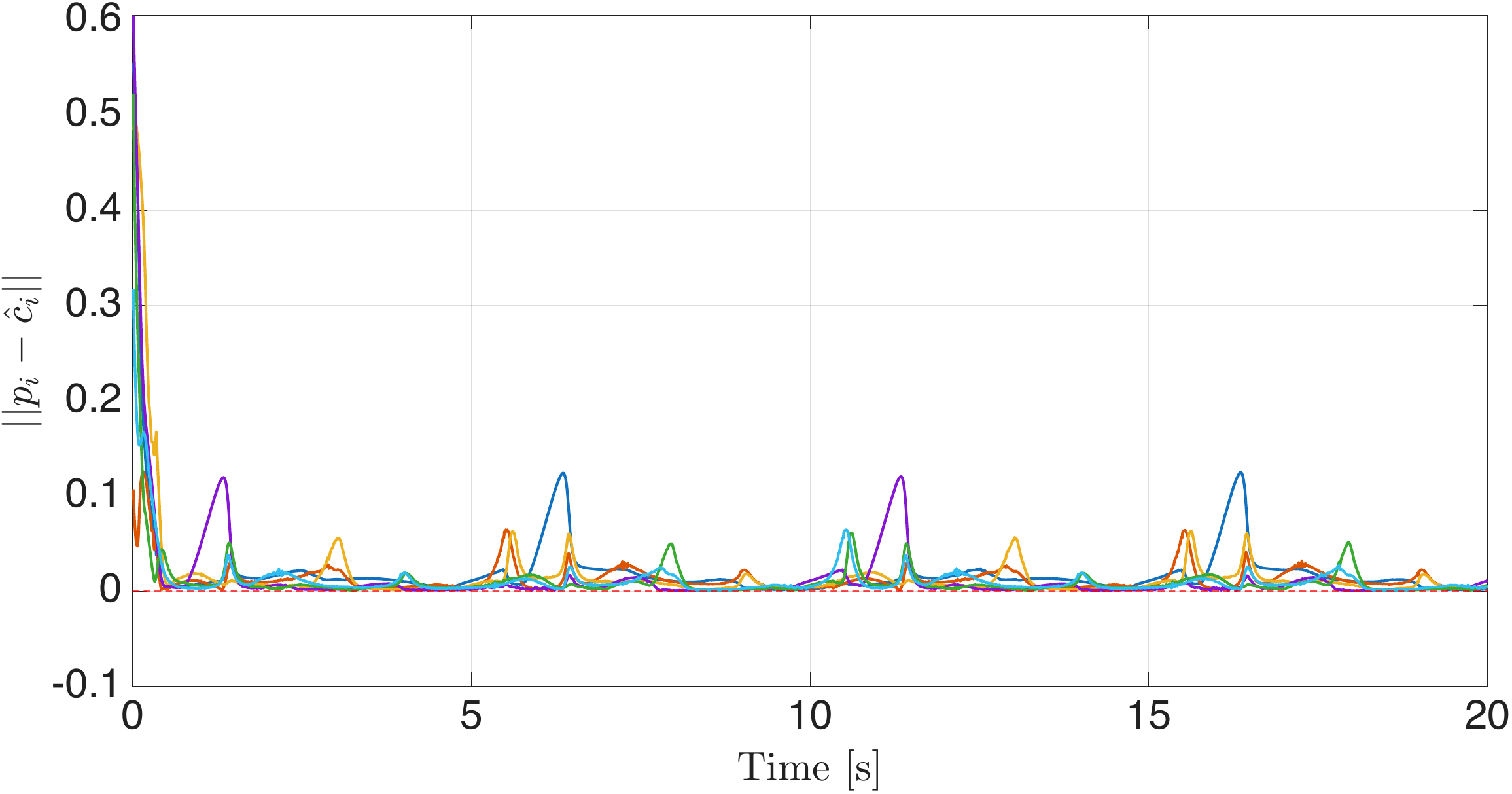}
    \caption{Under chosen control input \eqref{tvcbf-quad_dist} and the modified safe control input \eqref{tvcbf-quad_safe} agents $p_i$ \blue{track} $\hat{c}_i$ while ensuring safety.}
    \label{fig:centrack_tim_var}
\end{figure}

\begin{figure}
    \centering
    \includegraphics[width=0.85\linewidth]{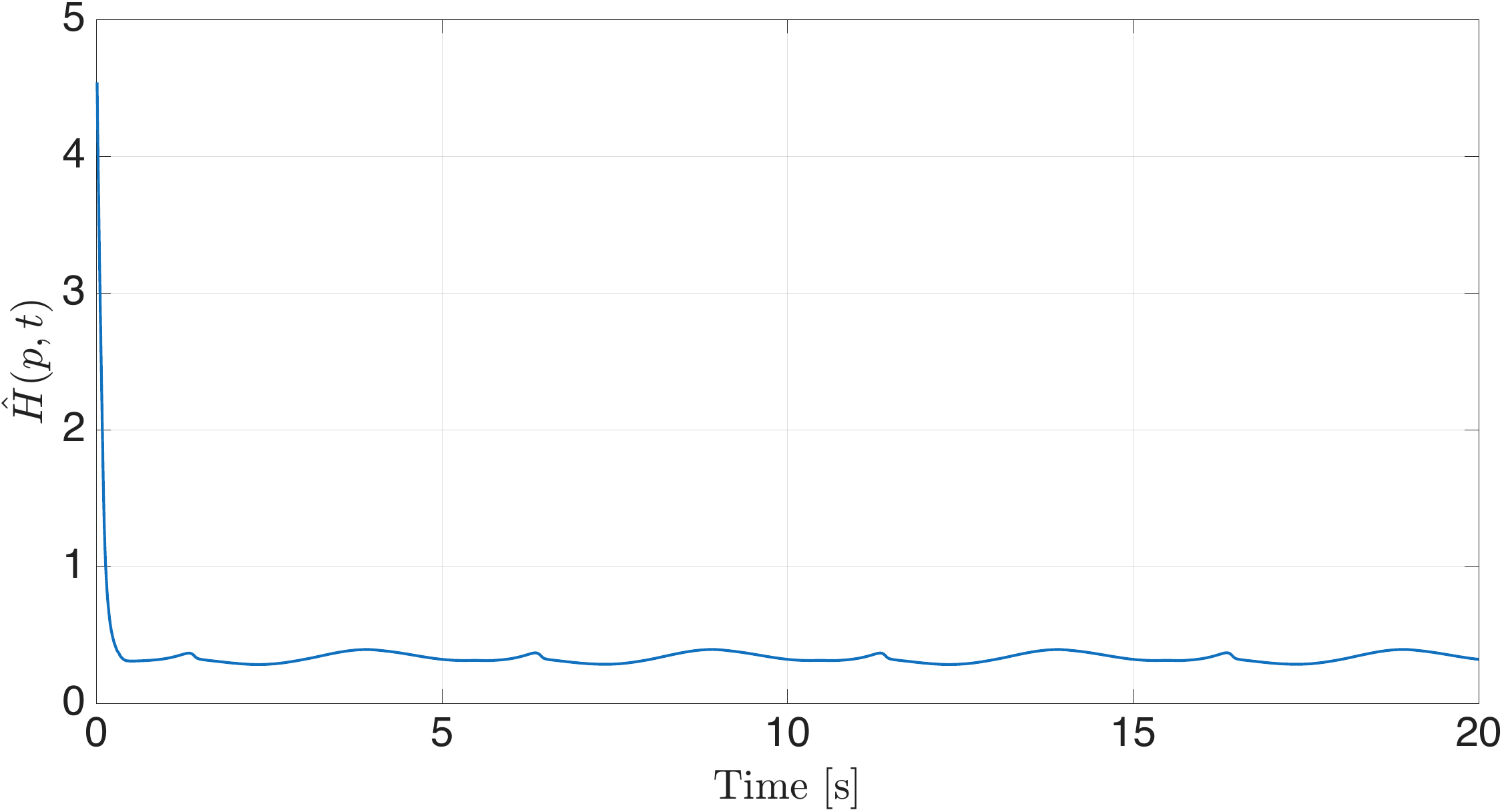}
    \caption{The coverage cost initially decreases as agents try to track locally optimal positions, and then varies in \blue{response to changes in} $\inform$.}
    \label{fig:coveragecost_colavoid}
\end{figure}

\begin{figure}
    \centering
    \includegraphics[width=0.95\linewidth]{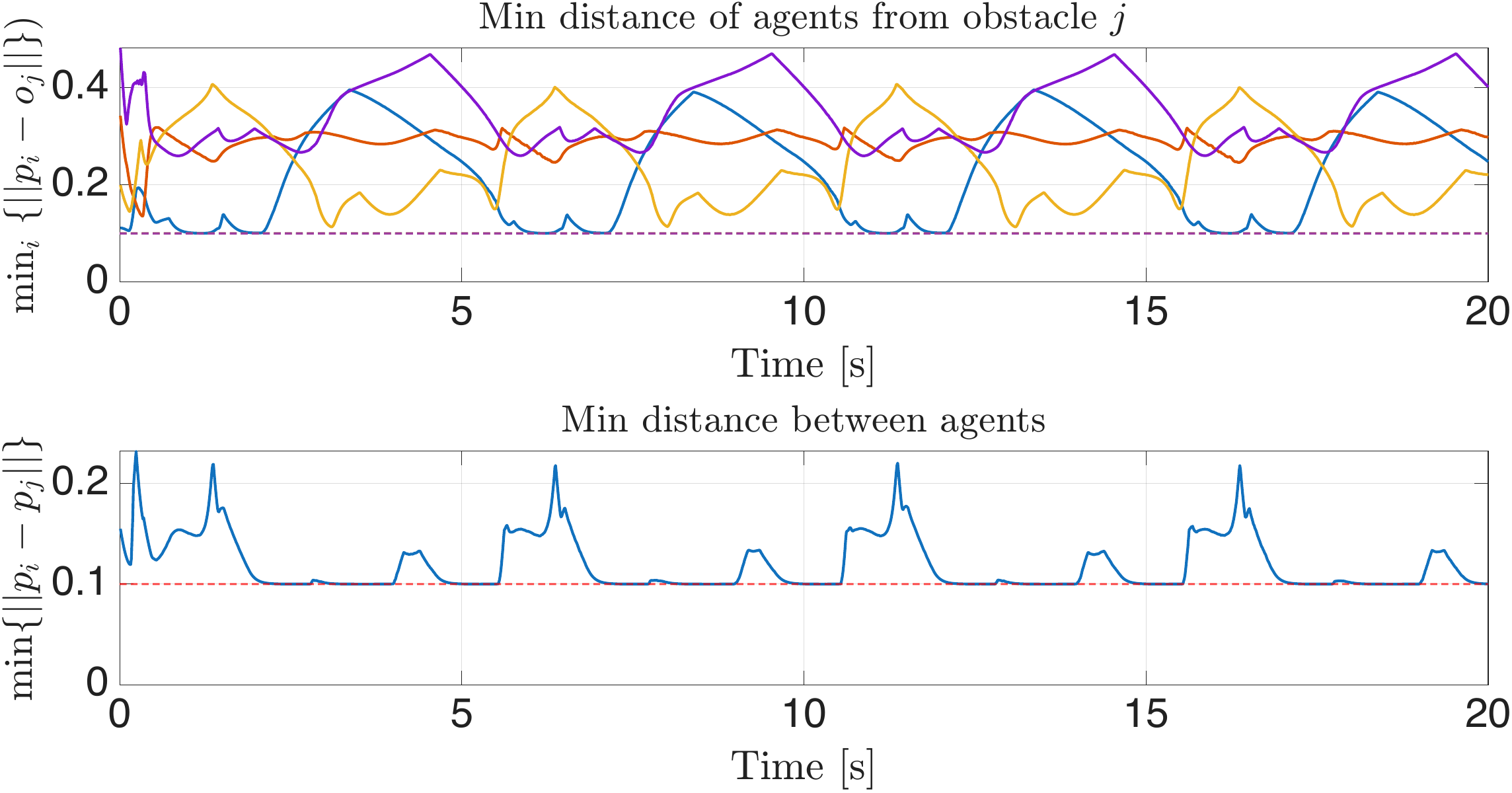}
    \caption{Under control input \eqref{tvcbf-quad_safe}, the agents ensure minimum separation (a) from the obstacles and (b) from other agents, for all $t\in[0,20]$.}
    \label{fig:colision_avoid}
\end{figure}

\begin{figure}
    \centering
    \includegraphics[width=0.95\linewidth]{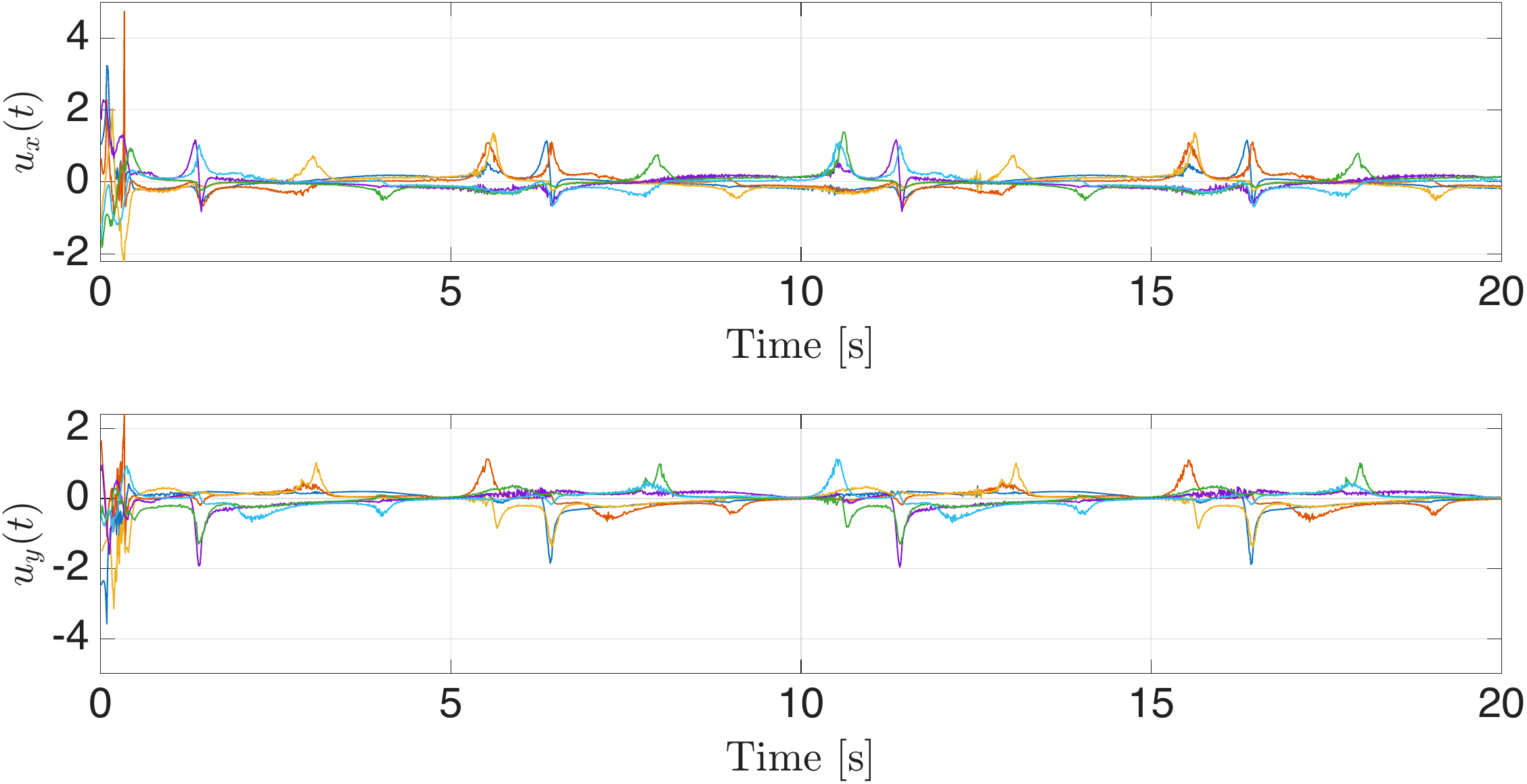}
    \caption{The control input $u_i = [u_{xi}(t),u_{yi}(t)]$, remains bounded for all $t\in[0,20]$ and $i\in[N]$. The control input for individual agents is denoted by different colors.}
    \label{fig:control_col_avoid}
\end{figure}

\begin{figure}
    \centering
    \includegraphics[width=0.55\linewidth]{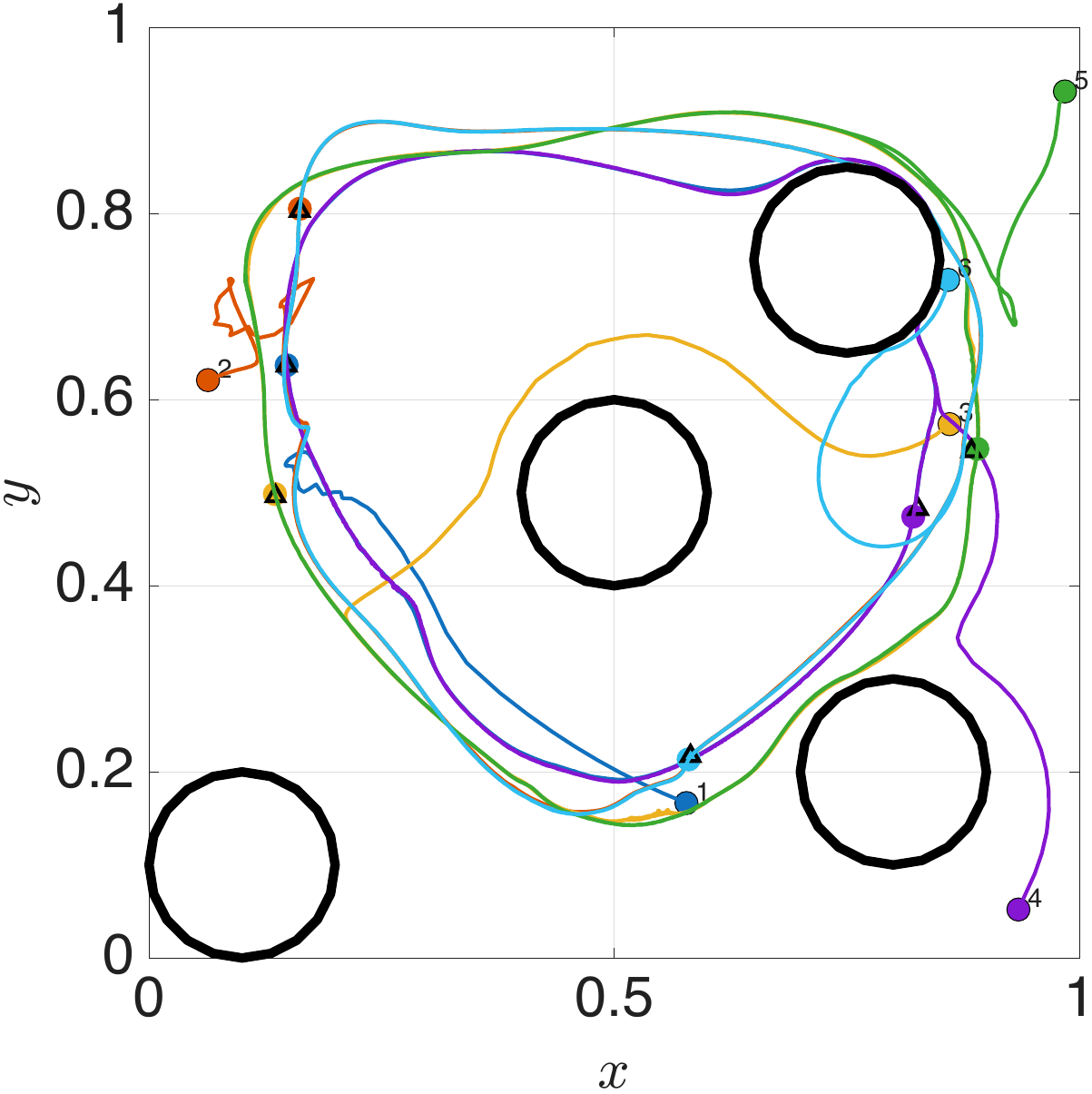}
    \caption{Agents' trajectory over $t=[0,20]$s, optimizing $\hat{H}(\cdot,t)$. The agents avoid obstacles, and at $t=20$s, $\hat{c}(p(t),t)\lra p(t)$.}
    \label{fig:indiv_traj_col_avoid}
\end{figure}

For the time varying case, we consider a set of $N=6$ agents. Similar to the time invariant case, we \blue{designate agents} $1$ and $4$ as leaders with $\{2,3\}$ and $\{5,6\}$ as \blue{associated} subordinate agents, respectively. The weights are set to $w_l=5$ and $w_f=1$. The domain is set as $\domain =[0,1]\times[0,1]$. Further, $\domain$, contains 4 obstacles indexed by $j\in[4]$, with centers $(o_1,\ldots,o_4) = \pmat{0.75& 0.5& 0.2& 0.1\\0.75 &0.5 &0.8 &0.1}$, and have a radius $(r_1,\dots,r_4) = [0.1, 0.1]$, the obstacle region is then defined by 
\vspace{0.5pt}
\begin{equation*}
    \mathcal{O}_j = \{q\in\domain\mid \norm{q-o_j}\leq r_j\}
\end{equation*}
\vspace{0.5pt}
the safe region is then defined by $$\domain' = \domain\setminus\left(\bigcup_{j\in[4]}\mathcal{O}_j\right).$$
The time-varying density function $\inform:\domain\times\Rpos$ is then chosen as 
\begin{equation}
 (q,t)\mapsto \inform(q,t) =\begin{cases}
     \inform_1(q,t)+\inform_2(q,t), &~q\in\domain'\\
     0,&~q\notin\domain,
 \end{cases}   
\end{equation}
where $$\inform_1(q,t) = \exp(-15\norm{q-\zeta_1(t)}^2),$$ with $$\zeta_1(t) = \pmat{0.5+0.4\sin(0.2\pi t)\\0.5+0.4\cos(0.2\pi t)},$$ and $$\inform_2(q,t) = \exp(-15\norm{q-\zeta_2(t)}^2),$$ with $$\zeta_2(t) = \pmat{0.5+0.4\sin(0.2\pi t+\pi)\\0.5+0.4\cos(0.2\pi t+\pi)}.$$The agents were initialized with a randomly chosen configuration. The nominal control input $u$ was chosen \blue{according} to \eqref{tvcbf-quad_dist}, with $\alpha(\norm{p_i-\hat c_i}^2) = 25\norm{p_i-\hat{c}_i}^2$ for each $i\in[N]$. For collision avoidance, we choose an interagent separation of 0.1 units, i.e., $\norm{p_i-p_j}\geq0.1$ for all time $t>0$. The simulation duration is 20 seconds. A snapshot of agents' positions and a contour plot of $\inform(\cdot,t)$ are shown in Figure \ref{fig:agent_traj_col_avoid}. The agents' positions aim to follow $\hat{c}$, as indicated by the small black triangles. This is further confirmed by Figure \ref{fig:centrack_tim_var}, where $\norm{p_i-\hat{c}_i}$ goes to zero (as feasible while maintaining safety constraints), and the optimal coverage is shown in Figure \ref{fig:coveragecost_colavoid}. One can see that, for certain $t$, the agents are able to come arbitrarily close to $\hat{c}_i$ and are in theory able to asymptotically reach $\hat {c}_i$ without control input $u$, going unbounded. 
Figure \ref{fig:colision_avoid} shows that agents maintain a safe minimum separation from the obstacles and among themselves. The modified control input \eqref{tvcbf-quad_safe} is shown in Figure \ref{fig:control_col_avoid}, which remains bounded and well defined for all $t\in[0,20]$. Figure \ref{fig:indiv_traj_col_avoid} shows the agents' trajectories; the agents are shown as circles and are numbered, the obstacles are shown with black circular boundaries, one can see the agents avoid the obstacles, and the centroids $\hat{c}$ at $t=20$s are shown using black triangles. 


\section{Conclusion}
\label{sec8}
In this article, we have addressed the problem of optimal coverage control using mobile robots in a generalized heterogeneous distributed setting. A key contribution of our work is the development of a framework in which sensing capabilities are distributed across multiple robots. Instead of associating a sensing capability with an individual robot, we introduce the notion of sensing units, where multiple robots collaborate to achieve higher-order sensing objectives. The proposed formulation allows sensing units of mixed order with heterogeneous sensing performance under suitable convexity and regularity assumptions. This general framework encompasses several existing coverage control formulations, including \cite{cortes2004coverage,li2024higher,lee2015multirobot}, as special cases. To overcome the limitations of Voronoi-based approaches in environments containing large regions with zero information density, we extend the ranking-function-based formulation of \cite{faghihi2025distributed} to higher-order coverage problems and further to time-varying scenarios. For the time-invariant setting, we propose a modified Lloyd-type descent algorithm based on the ranking-function approach and establish its convergence under suitable regularity and convexity conditions. To the best of the authors' knowledge, such a convergence analysis for a discrete-time implementation of the ranking-based method has not been systematically studied in the literature. We further consider the time-varying coverage problem, where the optimal configuration evolves with the changing information density. Inspired by \cite{lin2025disentangled}, we develop a control barrier function based approach that enables asymptotic tracking of locally optimal coverage configurations under appropriate assumptions. For safe implementation, we incorporate a standard control barrier function based safety layer to enforce obstacle and collision avoidance constraints.

Beyond the general heterogeneous formulation, we also present a specialized framework for agents with quadratic sensing performance, where sensing units are naturally represented using hypergraphs. For simulation, we consider a hierarchical leader/subordinate sensing architecture, where leader agents first divide the environment into coarse regions using an approximate Voronoi partition, and the corresponding regions are subsequently refined among subordinate sensing units. Such a sensing topology is particularly relevant in scenarios where different classes of agents possess different sensing resolutions. The simulation results demonstrate that, for time-invariant information densities, the agents converge towards generalized centroidal configurations, while for time-varying densities, the agents adapt their positions to asymptotically track the evolving generalized centroidal configuration induced by the changing information distribution, while satisfying the imposed safety constraints.

Although the proposed framework provides a sufficiently general formulation for heterogeneous higher-order coverage control, several interesting extensions remain open. Future work may investigate scenarios involving partial information, measurement uncertainty, and noisy observations. Extending the framework to more general robot dynamics, such as double-integrator and unicycle-type models, is another promising direction. Furthermore, coverage control with unknown density functions, adaptive estimation of information distributions, and privacy-preserving sensing architectures represent important challenges for future investigation.
\begin{ack}                              
The work was supported in part by the Netherlands Organization for Scientific Research (NWO-Vici-19902).
\end{ack}

\bibliographystyle{plain}       
\bibliography{autosam}           
\end{document}